\documentclass[aps,superscriptaddress,longbibliography,showpacs,twocolumn]{revtex4-2}

\usepackage{pdfpages}

\makeatletter
\AtBeginDocument{\let\LS@rot\@undefined}
\makeatother

\usepackage{soul}
\setstcolor{red}
\usepackage{comment}

\usepackage{lipsum}
\usepackage{caption}
\DeclareCaptionJustification{justified}{\leftskip=0pt \rightskip=0pt \parfillskip=0pt plus 1fil}

\usepackage{graphicx}% Include figure files
\usepackage{dcolumn}% Align table columns on decimal point
\usepackage{bm}% bold math
\usepackage{caption}
\usepackage{amsmath,amssymb,amsthm}
\usepackage{braket}
\usepackage{empheq}
\usepackage{subfig}
\usepackage{tikz}
\usepackage{url}
\usepackage{quantikz}
\usepackage{float}
\usepackage{booktabs}

\newtheorem{theorem}{Theorem}
\newtheorem*{theorem*}{Theorem}
\newtheorem{corollary}{Corollary}
\newtheorem{lemma}[theorem]{Lemma}
\newtheorem{proposition}[theorem]{Proposition}
\newtheorem{definition}{Definition}

\DeclareMathOperator{\tr}{tr}

\definecolor{darkblue}{RGB}{0,0,170}
\usepackage[dvipsnames]{xcolor}
\usepackage[colorlinks=true,citecolor=darkblue,linkcolor=darkblue,urlcolor=darkblue]{hyperref}

\usepackage{algorithm}
\usepackage[noend]{algpseudocode}

\algrenewcommand{\algorithmicrequire}{\textbf{Input:}}
\algrenewcommand{\algorithmicensure}{\textbf{Output:}}

\makeatother

\begin{document}
\title{Optimal learning of quantum spin chains at any temperature}
\author{Leeseok Kim}
\affiliation{Center for Quantum Information and Control, University of New Mexico, NM 87131, USA}

\author{Luis Pedro García-Pintos}
\affiliation{Quantum and Condensed Matter Physics Group (T-4), Theoretical Division, Los Alamos National Laboratory, NM 87545, USA}

\begin{abstract}
Learning the parameters of a many-body Hamiltonian from its Gibbs states is a fundamental task in quantum science. Despite substantial effort, whether optimal protocols exist across all temperature regimes has remained open even for one-dimensional (1D) systems. We close this gap by proposing a sample- and time-optimal protocol that learns unknown 1D finite-range Hamiltonians from their Gibbs states at any temperature $\beta^{-1}$, using only local Pauli measurements. Building on the framework of Anshu et al. [\href{https://www.nature.com/articles/s41567-021-01232-0}{Nature Physics \textbf{17}, 931-935 (2021)}], we achieve optimal sample complexity by exploiting the spatial locality of thermal correlations to bound the propagation of errors from local expectation values to Hamiltonian parameters independently of the system size. Optimal time complexity follows from a new classical algorithm that computes all required local expectation values of $n$-qubit 1D Gibbs states to accuracy $\zeta$ in time $\mathcal O(ne^{\mathcal O(\beta)}\zeta^{-p})$ for any fixed $p>0$. The same construction yields a classical algorithm for approximating the full Gibbs state in time $e^{\mathcal O(\beta)}\operatorname{poly}(n,1/\varepsilon)$, yielding, to our knowledge, the first polynomial-time guarantee for $\beta=\mathcal O(\log n)$.
\end{abstract}
\maketitle

Learning an unknown Hamiltonian $H$ is an important problem in quantum science, with applications ranging from quantum sensing and metrology~\cite{degen2017quantum,giovannetti2011advances},  quantum device benchmarking and validation~\cite{eisert2020quantum}, and quantum many-body physics~\cite{bloch2008many-body}. 
Hence, substantial effort has been devoted to this problem under various physical settings and resource assumptions, including learning from real-time evolution under $H$~\cite{shabani2011estimation,wiebe2014hamiltonian,li2020hamiltonian,huang2023learning,dutkiewicz2024the,franca2024efficient,bakshi2024structure,hangleiter2024robustly,zhao2025learning,hu2025ansatzfree,ma2026learning,shin2026heisenberglimited,abbas2026nearly,shin2026emergent}, as well as from copies of quantum states such as eigenstates~\cite{bairey2019learning,qi2019determining}, Gibbs states~\cite{anshu2021sampleefficient,bakshi2024learning,haah2024learning,garciapintos2024estimation,gu2024practical,artymowicz2024certified,rouze2024efficient,rouze2024learning,chen2025learning,narayanan2025improved,shukla2026operator,bergamaschi2026stationarity}, and metastable states~\cite{bergamaschi2026stationarity,wang2026efficient}. %The goal is to establish the fundamental limits on algorithmic performance in each setting and devise more efficient algorithms, ultimately aiming to achieve these limits.

In this work, we consider learning $H$ from copies of its Gibbs state $\rho_\beta$ at inverse temperature $\beta > 0$,
\begin{align}
\rho_\beta = \frac{e^{-\beta H}}{\tr(e^{-\beta H})}.
\end{align}
This setting is strongly motivated by quantum thermalization~\cite{alhambra2023quantum}. Systems weakly coupled to thermal baths can relax toward Gibbs states. Isolated systems can also exhibit local observables whose expectation values agree with those of a Gibbs state. For local Hamiltonians, these motivate learning interaction terms from local measurements and combining them to reconstruct the full Hamiltonian. This has led to significant interest in learning Hamiltonians from copies of Gibbs states~\cite{anshu2021sampleefficient,bakshi2024learning,haah2024learning,garciapintos2024estimation,gu2024practical,artymowicz2024certified,rouze2024efficient,rouze2024learning,chen2025learning,narayanan2025improved,shukla2026operator,bergamaschi2026stationarity}.

The two resources of interest are the sample complexity $N$, defined as the number of copies of $\rho_\beta$ used by the algorithm, and the time complexity $T$, defined as its total runtime. For ``low-intersection'' Hamiltonians (each term acts on $\mathcal O(1)$ qubits and overlaps with $\mathcal O(1)$ other terms), Ref.~\cite{haah2024learning} established lower bounds on both resources
\begin{align}
\label{eq:lower-bounds-main}
N = \Omega \left(\frac{e^{\beta}}{\beta^2\varepsilon^2} \log\frac{n}{\delta} \right), \qquad 
T = \Omega \left(\frac{n e^{\beta}}{\beta^2\varepsilon^2}\log\frac{n}{\delta}\right),
\end{align}
and an algorithm achieving optimal complexities in the high-temperature regime. Here, each single-qubit Pauli measurement is counted as a unit-time operation, so that measuring all $n$ qubits in each of the $N$ copies incurs a cost of $nN$. Extending these guarantees to lower temperatures is physically important for probing low-energy many-body physics. More recently, Ref.~\cite{chen2025learning} developed an algorithm for lattice Hamiltonians at any $\beta>0$, with nearly optimal dependence on $n$ and $\varepsilon$, but not on $\beta$. In particular, both $N$ and $T$ have an exponential factor $e^{\mathcal O(\beta^7)}$ even in one dimension. Achieving optimal dependence on all parameters, including $\beta$, remains open even for one-dimensional systems.

In this work, we present the first algorithm that learns finite-range 1D Hamiltonians from their Gibbs states with optimal sample and time complexity. We consider a Hamiltonian on a 1D chain of $n$ qubits,
\begin{align}
H_{\theta}=\sum_{a=1}^{m}\theta_a P_a,
\end{align}
where the $P_a$ are distinct nonidentity Pauli strings supported within intervals of at most $r=\mathcal O(1)$ consecutive sites, so that $m=\mathcal O(n)$. We denote the unknown true parameter vector by $\theta^\star\in\Theta=[-1,1]^m$. For simplicity, we assume that the $P_a$ are known. Otherwise, we can include all Pauli strings of the allowed range, with zero coefficients for absent terms, without changing this scaling. Our main result is the following.

\begin{figure*}[t!]
    \centering
    \includegraphics[width=1\linewidth]{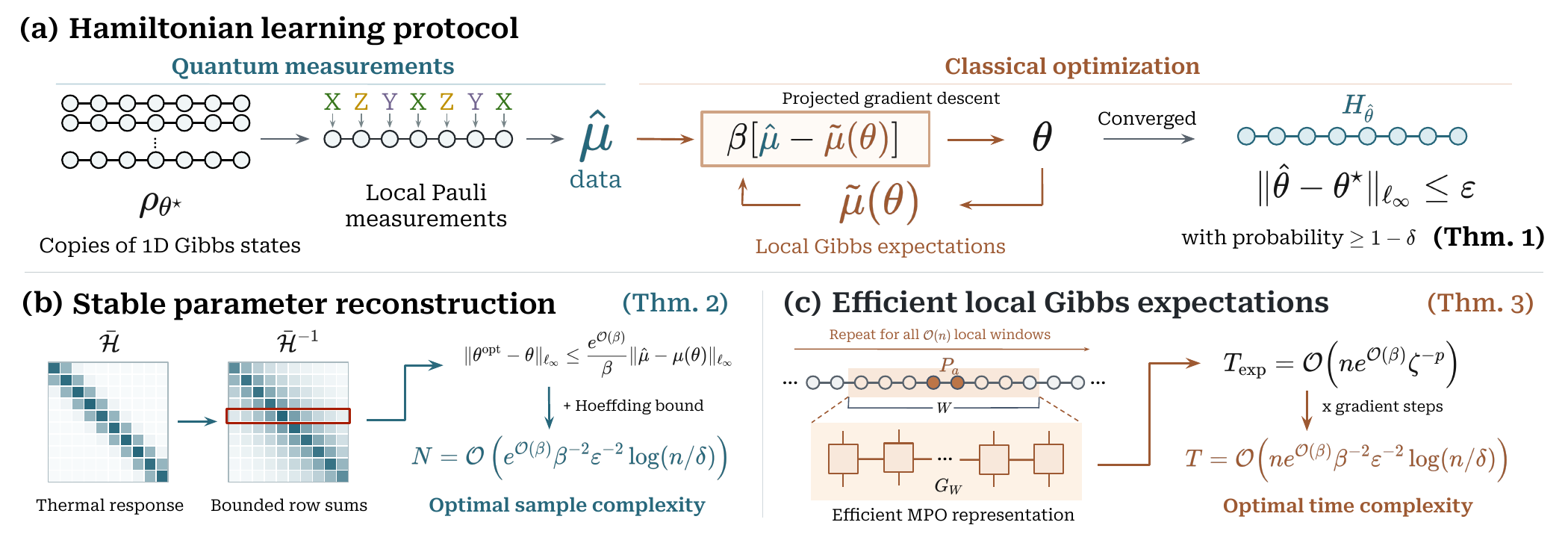}
\caption{Optimal learning of a 1D Hamiltonian from Gibbs states. (a) Local Pauli measurements on copies of $\rho_{\theta^\star}$ yield empirical expectations $\hat\mu$. The classical optimizer updates the candidate parameters to minimize the loss in Eq.~\eqref{eq:loss}, using approximate gradients $\beta[\hat\mu-\widetilde\mu(\theta)]$ and yielding an estimate $H_{\hat\theta}$ with the accuracy guarantee of Theorem~\ref{thm:main}. (b) The inverse averaged Hessian $\overline{\mathcal H}^{-1}$ relates differences in local expectations to differences in Hamiltonian parameters [Eq.~\eqref{eq:inverse-relation}]. Bounding its row sums independently of $n$ yields optimal sample complexity (Theorem~\ref{thm:parameter-stability}). (c) On each window $W$, we approximate $e^{-\beta H_{\theta,W}}$ of the restricted Hamiltonian by a matrix product operator $G_W$. Contracting these operators gives all local expectations to additive error $\zeta$ in time $T_{\mathrm{exp}}=\mathcal O(ne^{\mathcal O(\beta)}\zeta^{-p})$ for any fixed $p>0$ (Theorem~\ref{thm:local-expectations}). This enables efficient gradient estimation at each optimization step, yielding optimal total runtime.}
\label{fig:learning-overview}
\end{figure*}

\begin{theorem}
\label{thm:main}
For any $\beta>0$ and $\varepsilon,\delta\in(0,1)$, there exists a learning algorithm that, given copies of $\rho_\beta$ with unknown parameters $\theta^\star\in\Theta$, outputs an estimate $\hat\theta\in\Theta$ satisfying $\Pr\left[\max_{a\in[m]}|\hat\theta_a-\theta_a^\star| \leq\varepsilon \right]\geq 1-\delta$. The algorithm uses $N$ copies of $\rho_\beta$ and has total runtime $T$, where
\begin{align}
N &= \mathcal{O}\!\left(\frac{e^{\mathcal{O}(\beta)}}{\beta^2\varepsilon^2}\log\frac{n}{\delta}\right), \quad
T = \mathcal{O}\!\left(\frac{n e^{\mathcal{O}(\beta)}}{\beta^2\varepsilon^2}\log\frac{n}{\delta}\right).
\end{align}
\end{theorem}
Our algorithm matches both the sample- and time-complexity lower bounds in Eq.~\eqref{eq:lower-bounds-main} up to the constant multiplying $\beta$ in the exponent. Importantly, it requires only measurements of the local Pauli observables $\{P_a\}_{a=1}^m$. This simplifies experimental implementation compared with approaches requiring measurements on regions whose sizes depend on $\beta$ and $\varepsilon$~\cite{bakshi2024learning,chen2025learning,bergamaschi2026stationarity,wang2026efficient,yang2026near}. Finally, our algorithm also achieves optimal sample and time complexities for learning in the $\ell_2$ norm (see Supplemental Material (SM)).

\emph{Learning from local measurements.---}Our algorithm builds upon the maximum-entropy approach of Refs.~\cite{anshu2021sampleefficient,rouze2024learning}, as depicted in Fig.~\ref{fig:learning-overview}(a). For any parameter vector $\theta$, define the Gibbs state $\rho_\theta=e^{-\beta H_\theta}/Z(\theta)$, where $Z(\theta)=\tr(e^{-\beta H_\theta})$, and the local expectation values $\mu_a(\theta)=\tr(\rho_\theta P_a)$. 
For $x\in\mathbb R^m$, we denote $\|x\|_{\ell_\infty}:=\max_i|x_i|$ and $\|x\|_{\ell_2}:=(\sum_i|x_i|^2)^{1/2}$. The induced matrix norms are defined by $\|A\|_{\ell_p\to\ell_p}:=\sup_{\|x\|_{\ell_p}=1}\|Ax\|_{\ell_p}$.

We first estimate $\mu(\theta^\star)=(\mu_a(\theta^\star))_{a=1}^m$ from copies of $\rho_{\theta^\star}$. Since each $P_a$ is supported on at most $r$ consecutive sites, $3^r$ local Pauli measurement settings suffice. For each $P_a$, let $\hat\mu_a$ be the sample mean of the products of single-qubit outcomes on its support in a compatible setting, and let $\hat\mu=(\hat\mu_a)_{a=1}^m$. Hoeffding's inequality and a union bound give $\|\hat\mu-\mu(\theta^\star)\|_{\ell_\infty}\le\eta$ with probability at least $1-\delta$ using
\begin{align}
\label{eq:hoeffding}
\mathcal{O}\left(\frac{1}{\eta^2}\log\left(\frac{2m}{\delta}\right)\right)
\end{align}
copies (see End Matter).

We use these estimates to define the loss function
\begin{align}
\mathcal{L}(\theta) = \log Z(\theta) + \beta\sum_{a=1}^{m}\theta_a\hat{\mu}_a,
\label{eq:loss}
\end{align}
whose gradient is $\partial_{\theta_a}\mathcal{L}(\theta)=\beta(\hat{\mu}_a-\mu_a(\theta))$. Since the Hessian satisfies $\nabla^2\mathcal{L}(\theta)\succeq 0$, the loss is convex~\cite{anshu2021sampleefficient}. Thus, (projected) gradient descent with a proper step size converges to a global minimizer over $\Theta$. Evaluating the gradient at each iteration requires only the candidate expectations $\mu_a(\theta)$, which can be computed efficiently using classical methods. We analyze the runtime below.

\emph{Optimal sample complexity.---}The algorithm uses copies of the Gibbs state only to estimate $\hat \mu$. All subsequent steps are classical optimization. The sample complexity is therefore determined by the measurement precision required to achieve the target parameter accuracy. To quantify how errors in the measured expectation values propagate to the inferred parameters, we consider the Hessian of the loss
\begin{align}
[\nabla^2\mathcal{L}(\theta)]_{ab} = -\beta\frac{\partial\mu_a(\theta)}{\partial\theta_b},
\label{eq:loss-hessian}
\end{align}
which characterizes the thermal response of local observables to variations in the Hamiltonian parameters.

For two parameter vectors $\theta,\theta'$, differentiating $\mu(\theta+t(\theta'-\theta))$ with respect to $t$ and applying the fundamental theorem of calculus yields
\begin{align}
\label{eq:inverse-relation}
\theta'-\theta = -\beta\overline{\mathcal H}^{-1}_{\theta,\theta'}(\mu(\theta')-\mu(\theta)),
\end{align} 
where $\overline{\mathcal H}_{\theta,\theta'} =\int_0^1\nabla^2\mathcal L(\theta+t(\theta'-\theta))\,dt$ is the averaged Hessian. Thus, $\overline{\mathcal H}_{\theta,\theta'}^{-1}$ determines how differences in local expectation values translate into differences in Hamiltonian parameters.

By exploiting the spatial locality of the Hessian, we prove a bound on the $\|\overline{\mathcal H}^{-1}\|_{\ell_\infty\to\ell_\infty}$ that is independent of the system size $n$. This analysis allows us to establish the following stability guarantee for parameter reconstruction from empirical local expectation values.

\begin{theorem}
\label{thm:parameter-stability}
For 1D finite-range Hamiltonians, there exist constants $c_1,c_2>0$, independent of $n$ and $\beta$, such that for any $\beta>0$, $\theta\in\Theta$, and $\hat\mu\in\mathbb R^m$, the minimizer $\theta^{\rm opt}$ of Eq.~\eqref{eq:loss} over $\Theta$ satisfies
\begin{align}
\|\theta^{\rm opt}-\theta\|_{\ell_\infty}
\le \frac{c_1e^{c_2\beta}}{\beta} \|\hat\mu-\mu(\theta)\|_{\ell_\infty}.
\label{eq:parameter-stability}
\end{align}
\end{theorem}

%Applying Theorem~\ref{thm:parameter-stability} with $\theta=\theta^\star$, we obtain, on the event $\|\hat\mu-\mu(\theta^\star)\|_{\ell_\infty}\le\eta$, $\|\theta^{\rm opt}-\theta^\star\|_{\ell_\infty} \le {c_1e^{c_2\beta}}\eta/\beta$. Choosing $\eta=\beta\varepsilon/(2c_1e^{c_2\beta})$ ensures $\|\theta^{\rm opt}-\theta^\star\|_{\ell_\infty} \le\varepsilon/2$. Since $m=\mathcal O(n)$, the sample bound in Eq.~\eqref{eq:hoeffding} then gives the desired  $N = \mathcal{O}\left(e^{\mathcal{O}(\beta)} / (\beta^2 \varepsilon^2) \cdot \log(n/\delta)\right)$ in Theorem~\ref{thm:main}. The remaining error $\varepsilon/2$ is allocated to the optimization portion, which incurs no sample complexity.

Choose $\eta=\beta\varepsilon/(2c_1e^{c_2\beta})$. On the event $\|\hat\mu-\mu(\theta^\star)\|_{\ell_\infty}\le\eta$, Theorem~\ref{thm:parameter-stability} with $\theta=\theta^\star$ implies that $\|\theta^{\rm opt}-\theta^\star\|_{\ell_\infty} \le c_1e^{c_2\beta}\eta/\beta=\varepsilon/2$. Since $m=\mathcal O(n)$, Eq.~\eqref{eq:hoeffding} gives the sample complexity in Theorem~\ref{thm:main}. We reserve the remaining $\varepsilon/2$ for classical optimization, which requires no additional copies.

\emph{Proof idea of Theorem~\ref{thm:parameter-stability}.---}The key is to bound the largest absolute row sum of the inverse of the averaged Hessian in Eq.~\eqref{eq:inverse-relation}, $\|\overline{\mathcal H}_{\theta,\theta'}^{-1}\|_{\ell_\infty\to\ell_\infty}=\max_a\sum_b|[\overline{\mathcal H}_{\theta,\theta'}^{-1}]_{ab}|$. We obtain a system-size-independent bound by combining the spatial locality of the Hessian with a uniform lower bound on its smallest eigenvalue.

To build intuition, consider the simplest example, $H_\theta=\sum_{a=1}^n\theta_a Z_a$, whose Gibbs state factorizes across sites. Changing $\theta_b$ does not affect $\mu_a(\theta)$ when $a\ne b$, so Eq.~\eqref{eq:loss-hessian} implies that the Hessian is diagonal. A spectral lower bound $\nabla^2\mathcal L(\theta)\succeq\lambda I$ then immediately bounds every absolute row sum of its inverse by $1/\lambda$.

For general 1D systems, changing $\theta_b$ can affect $\mu_a(\theta)$ even when $P_a$ and $P_b$ have disjoint supports, so the Hessian is generally not diagonal. To relate the Hessian entries to spatial correlations
in the Gibbs state, we use the following identity
derived in the End Matter,
\begin{align}
[\nabla^2\mathcal L(\theta)]_{ab}
&=\beta^2\mathcal B_\theta(P_a,P_b),\nonumber\\
\mathcal B_\theta(P_a,P_b)
&:=\int_0^1\tr\left( \rho_\theta^{1-s}\widetilde P_a \rho_\theta^s\widetilde P_b \right)ds,
\label{eq:bkm-hessian-main}
\end{align}
where $\widetilde P_a=P_a-\mu_a(\theta)I$ and $\mathcal B_\theta$ denotes the Bogoliubov-Kubo-Mori (BKM) covariance~\cite{kubo1957statistical}.

For simplicity, assume $[H_\theta,P_a]=0$ for all $a$. The BKM covariance then reduces to the ordinary covariance, $\mathcal B_\theta(P_a,P_b)=\operatorname{Cov}_\theta(P_a,P_b) := \tr(\rho_\theta P_aP_b)-\mu_a(\theta)\mu_b(\theta)$. %, so the Hessian is $\beta^2$ times the covariance matrix. 
For observables with disjoint supports, the 1D clustering theorem~\cite[Theorem~1]{kimura2025clustering} gives
\begin{align}
|\operatorname{Cov}_\theta(P_a,P_b)| \le C e^{-c\sqrt{d(a,b)/\xi_\beta}},
\label{eq:clustering-main}
\end{align}
where $d(a,b)$ is the distance between their supports and $C,\xi_\beta\le e^{\mathcal O(\beta)}$ uniformly in $n$ and $\theta$.

For the general noncommuting case, we use a real-time representation of the BKM covariance~\cite{anshu2021sampleefficient}. Specifically, $\mathcal B_\theta(P_a,P_b)$ can be expressed as a weighted average of $\operatorname{Re}\operatorname{Cov}_\theta(P_a,P_b(t))$ over real times $t$, where $P_b(t)$ denotes the time evolution of $P_b$ under $H_\theta$. For $|t|\le T:=c\,d(a,b)$ with sufficiently small $c>0$, the Lieb--Robinson bound~\cite{bravyi2006liebrobinson} ensures that $P_b(t)$ remains approximately localized far from $P_a$, allowing us to apply the same clustering theorem. The total weight of longer times $|t|>T$ is bounded by $e^{-\pi T/\beta}$ (Lemma~\ref{lem:sm-bkm-real-time}). Combining these estimates with the bounded number of terms at each distance yields the spatial moment bound (Theorem~\ref{thm:sm-hessian-locality})
\begin{align}
\label{eq:spatial-moment-ub}\sup_a\sum_b(1+d(a,b))\left|[\nabla^2\mathcal L(\theta)]_{ab}\right|\le\beta^2M_\beta,
\end{align} 
where $M_\beta\le Ce^{C\beta}$ uniformly in $n$ and $\theta$.

Since Eq.~\eqref{eq:spatial-moment-ub} holds uniformly in $\theta$, it also holds for the averaged Hessian $\overline{\mathcal H}_{\theta,\theta'}$. At fixed $\beta$, the total contribution of distant entries to each absolute row sum can therefore be made arbitrarily small by choosing a distance cutoff independent of $n$. This gives rise to the approximately banded structure illustrated in Fig.~\ref{fig:learning-overview}(b). Even a strictly banded matrix, however, can have a dense inverse. A spectral lower bound controls the spectral norm of the inverse, but a direct conversion to the $\ell_\infty\to\ell_\infty$ norm introduces an unwanted factor of $\sqrt m$.

To see how locality of the Hessian avoids this loss, consider a symmetric matrix $A$ of bandwidth $\omega$ satisfying $\lambda I\preceq A\preceq\Lambda I$ with $\lambda>0$. Define $B=I-A/\Lambda$ and $q=1-\lambda/\Lambda$. Since $\|B\|_{\ell_2\to\ell_2}\le q<1$, taking $s\to\infty$ in $(I-B)\sum_{k=0}^s B^k=I-B^{s+1}$ gives the matrix geometric series (Neumann series) $A^{-1}=\Lambda^{-1}\sum_{k=0}^\infty B^k$. Each multiplication by $B$ increases the bandwidth by at most $\omega$. Thus each row of $B^k$ has at most $2k\omega +1$ nonzero entries and an $\ell_2$ norm at most $q^k$. Applying Cauchy--Schwarz first to each row and then to the sum over $k$ with weights $q^k$ gives 
\begin{align}
\label{eq:banded-inverse}\|A^{-1}\|_{\ell_\infty\to\ell_\infty}\le\frac{1}{\Lambda}\!\sum_{k\ge0}\!\sqrt{2k\omega+1}\,q^k\lesssim\frac{1}{\lambda}\sqrt{1+\tfrac{\omega\Lambda}{\lambda}}.
\end{align}
The exponential decay of $q^k$ therefore outweighs the linear growth of the support, yielding a bound independent of the matrix size for fixed $\omega$, $\lambda$, and $\Lambda$.

For Eq.~\eqref{eq:banded-inverse} to yield a system-size-independent bound, $\lambda$ must remain bounded away from zero as the chain grows. In an interacting spin chain, changes in different couplings can have opposing effects on the same local observable. By Eq.~\eqref{eq:loss-hessian}, the smallest eigenvalue of the Hessian characterizes the strength of the thermal response along the least sensitive direction in parameter space. For the general 1D Hamiltonians considered here, we establish a uniform spectral lower bound (Theorem~\ref{thm:sm-hessian-lb}),
\begin{align}
\label{eq:hessian-lb}\nabla^2\mathcal L(\theta)\succeq\beta^2\gamma_\beta I,\end{align} 
where $\gamma_\beta\ge ce^{-C\beta}$ uniformly in $n$ and $\theta$.

The averaged Hessian $\overline{\mathcal{H}}_{\theta,\theta'}$ inherits the bounds in Eqs.~\eqref{eq:spatial-moment-ub} and \eqref{eq:hessian-lb}. In the SM, we use the spatial moment bound to extend the preceding Neumann-series argument beyond strictly banded matrices. This yields (Lemma~\ref{lem:sm-weighted-inverse}) \begin{align}
\left\|\overline{\mathcal H}_{\theta,\theta'}^{-1}\right\|_{\ell_\infty\to\ell_\infty}\lesssim\frac{1}{\beta^2\gamma_\beta}\sqrt{1+\frac{M_\beta}{\gamma_\beta}}\le\frac{c_1e^{c_2\beta}}{\beta^2},
\end{align} 
where the last inequality follows from $M_\beta,\gamma_\beta^{-1}\le Ce^{C\beta}$. This bound is analogous to Eq.~\eqref{eq:banded-inverse}, with $M_\beta$ playing the role of $\omega\Lambda$ in controlling the spatial spread of successive matrix powers in the series. Combining this bound with Eq.~\eqref{eq:inverse-relation} and extending the argument to constrained minimizers, as detailed in the SM, proves Theorem~\ref{thm:parameter-stability}.

\emph{Optimal time complexity.---}By Eqs.~\eqref{eq:spatial-moment-ub} and~\eqref{eq:hessian-lb}, all eigenvalues of $\nabla^2\mathcal L(\theta)$ lie in $[\beta^2\gamma_\beta,\beta^2M_\beta]$ for every $\theta\in\Theta$. With exact gradients and step size $(\beta^2M_\beta)^{-1}$, projected gradient descent therefore produces an iterate $\theta_t$ satisfying $\|\theta_t-\theta^{\rm opt}\|_{\ell_\infty}\le\varepsilon/2$ within
\begin{align}
N_{\mathrm{GD}} =\mathcal O\left(\frac{M_\beta}{\gamma_\beta}\log\frac{n}{\varepsilon}\right) =e^{\mathcal O(\beta)}\mathcal O\left(\log\frac{n}{\varepsilon}\right).
\label{eq:gd-iterations}
\end{align}
iterations~\cite[Theorem~3.10]{bubeck2015convex}, using $M_\beta,\gamma_\beta^{-1}\le e^{\mathcal O(\beta)}$ and $m=\mathcal O(n)$.

At each iteration $t$, evaluating the gradient requires computing the local Gibbs expectations $\mu_a(\theta_t)=\tr(\rho_{\theta_t}P_a)$ for all $a\in[m]$. The key challenge is to compute all these expectations in time simultaneously linear in $n$ and singly exponential in $\beta$, while maintaining a sufficiently mild dependence on the target accuracy $\zeta$. To our knowledge, no existing algorithm for approximating 1D quantum Gibbs states~\cite{verstraete2004matrix,hastings2007quantum, kuwahara2018polynomial,dalzell2019local,alhambra2021locally, huang2021locally,kuwahara2021improved,scalet2024faster, bergamaschi2026fast,kim2026rapid,rouze2026rapid, pilatowskycameo2026onedimensional} achieves this joint scaling. Our next result establishes such a guarantee with an arbitrarily small polynomial dependence on $1/\zeta$.

\begin{theorem}
\label{thm:local-expectations}
For every fixed $p>0$, there exists a classical algorithm that, for any 1D finite-range Hamiltonian $H_\theta$ and any $\zeta\in(0,1/2)$, computes estimates $\widetilde\mu_a(\theta)$ satisfying $\max_{a\in[m]}|\widetilde\mu_a(\theta)-\mu_a(\theta)|\le\zeta$ in time $T_{\mathrm{exp}}=\mathcal O(ne^{\mathcal O(\beta)}\zeta^{-p})$.
\end{theorem}

The spatial locality of the Hessian also allows us to bound the error arising from approximate gradients independently of $n$ (Lemma~\ref{lem:sm-inexact-gd}). Consequently, choosing $\zeta=c\beta\varepsilon e^{-C\beta}$ for suitable constants $c,C>0$ ensures an optimization error of at most $\varepsilon/2$ within $N_{\mathrm{GD}}$ iterations as given in Eq.~\eqref{eq:gd-iterations}. For any fixed $p\in(0,2)$, Theorem~\ref{thm:local-expectations} then gives a total optimization time
\begin{align}
N_{\mathrm{GD}}T_{\mathrm{exp}} = \mathcal O\left(\frac{n e^{\mathcal O(\beta)}}{(\beta\varepsilon)^p} \log\frac{n}{\varepsilon}\right).
\label{eq:optimization-time}
\end{align}
Since $\varepsilon^{2-p}\log(1/\varepsilon)=\mathcal O(1)$ and $\beta^{2-p}$ can be absorbed into $e^{\mathcal O(\beta)}$, combining the optimization cost with the $\mathcal O(nN)$ cost of measurements and data processing gives the total runtime
\begin{align}
T = \mathcal O(nN) + N_{\mathrm{GD}}T_{\mathrm{exp}} = \mathcal O\left(\frac{n e^{\mathcal O(\beta)}}{\beta^2\varepsilon^2} \log\frac{n}{\delta}\right),
\label{eq:total-runtime}
\end{align}
matching the time-complexity lower bound in Eq.~\eqref{eq:lower-bounds-main}.

\emph{Proof idea of Theorem~\ref{thm:local-expectations}.---}We estimate each $\mu_a(\theta)$ by the ratio $\tr(P_aG_W)/\tr(G_W)$, where $G_W$ approximates the unnormalized Gibbs state on a window $W$ containing the support of $P_a$. We divide $W$ into blocks and represent $G_W$ as a matrix product operator (MPO). Each bond index records how the two neighboring blocks interact in imaginary time. Our algorithm proceeds in three steps.

\emph{(i) Reduction to local windows.} Let $H_{\theta,W}$ be the sum of Hamiltonian terms supported entirely in $W$, and $\mu_a^W(\theta)$ denote the expectation value of $P_a$ in the corresponding Gibbs state. By the spatial decay of the BKM covariance, cutting interactions far from $P_a$ has only a small effect on its expectation value. In fact, we show that a window of length $w:=|W|=\mathcal O(e^{\mathcal O(\beta)}\log^2(1/\zeta))$, independent of $n$, suffices to ensure $|\mu_a(\theta)-\mu_a^W(\theta)|\le\zeta/2$. By sharing windows among nearby observables, we keep their total length $\sum_W|W|=\mathcal O(n)$ (see End Matter).

\emph{(ii) A finite expansion for $G_W$.} The window length can still be exponential in $\beta$, so direct matrix exponentiation gives a runtime bound doubly exponential in $\beta$. We therefore express $H_{\theta,W}=H_0+\sum_i V_i$, where $H_0=\sum_j H_j$ is the sum of the block Hamiltonians and $V_i$ couples blocks $i$ and $i+1$, with $\|V_i\|=\mathcal O(1)$. For the uncoupled blocks, the imaginary-time propagator factorizes as $U(t):=e^{-tH_0}=\bigotimes_j e^{-tH_j}$. The Dyson expansion restores the couplings through insertions of $V_i$ at intermediate times,
\begin{align}
e^{-\beta H_{\theta,W}}\!=\!U(\beta)-\sum_i\int_0^\beta \! U(\beta-t)V_iU(t)dt+\cdots.
\label{eq:gibbs-operator-dyson}
\end{align}
Let $k_i$ be the number of insertions of $V_i$ and let their ordered times be $0\le t_{i,1}\le\cdots\le t_{i,k_i}\le\beta$. Merging these lists gives the chronological Dyson integrand $F_{\mathbf k}(\mathbf t)$, with propagation under $H_0$ between insertions. The integration domain $\Delta_{\mathbf k}$ is the product of the ordered time simplices at the individual boundaries.

To limit the number of histories on each bond, we keep at most $K$ insertions per boundary. To encode the continuous insertion times using discrete labels, we divide $[0,\beta]$ into $M$ bins and Taylor-expand $F_{\mathbf k}$ about the corresponding bin centers. Keeping terms of total degree at most $R$ in the insertion times at each boundary separately gives a piecewise polynomial $F_{\mathbf k}^{(M,R)}$ defined in the End Matter. Combining these truncations yields
\begin{align}
G_W:=\sum_{0\le k_i\le K}(-1)^{|\mathbf k|}\int_{\Delta_{\mathbf k}}F_{\mathbf k}^{(M,R)}(\mathbf t)\,d\mathbf t,
\label{eq:GW-main}
\end{align}
where $|\mathbf k|=\sum_i k_i$.

For example, when $K=M=1$ and $R=0$, every insertion is evaluated at $\beta/2$. As two insertion times approach $\beta/2$, the intervening propagator becomes the identity, leaving either $V_iV_j$ or $V_jV_i$ depending on their time ordering. For the integrand to be continuous, these two products must agree. We therefore choose the blocks wide enough that distinct $V_i$ have disjoint supports and hence commute. Summing over zero or one insertion per boundary gives $G_W=e^{-\beta H_0/2}\Bigl[\prod_i(I-\beta V_i)\Bigr]e^{-\beta H_0/2}$. Even for $K=1$, the product includes a term with one insertion at every boundary.

For general $R$, the derivatives must likewise agree across time orderings. The Taylor remainder requires derivatives of total order $R+1$ at each boundary. Differentiating with respect to an insertion time replaces $V_i$ by $[H_0,V_i]$. Since $H_0$ has finite range, each further commutator extends the support by at most a constant distance. Blocks of width $\mathcal O(R+1)$ thus ensure that the resulting nested commutators at distinct boundaries have disjoint supports and hence commute.

To bound the accumulated error, we write each boundary truncation as the identity plus a correction. Expanding the product gives the exact integrand plus one term for each nonempty set $S$ of boundaries carrying corrections. In each such term, the remaining boundaries retain their full Dyson series. Taking norms term by term would introduce a factor $\sum_{k_i\ge0}(\beta\|V_i\|)^{k_i}/k_i!=e^{\beta\|V_i\|}$ for each $i\notin S$. The product of these factors can grow exponentially in $w$. To avoid this growth, we resum these Dyson series before taking the trace norm, restoring propagation under $H_0+\sum_{i\notin S}V_i$. Crucially, the spatial separation of the nested commutators ensures that this resummation remains valid even after differentiation.

The resulting contribution from $S$ has relative trace norm at most $\prod_{i\in S} e_i$, where $e_i$ bounds the combined Dyson and Taylor errors at boundary $i$. Summing over all nonempty $S$ and applying the triangle inequality gives a total relative error of at most $\prod_i(1+e_i)-1\leq e^E-1$, where $E=\sum_i e_i$  (see End Matter).

Let $b=\max\{1,\beta\}$ and fix $c>0$. The Dyson tail decays factorially in $K$, contributing at most $e^{\mathcal O_c(b)}e^{-cK}$ to $e_i$. The Taylor remainder contributes at most $e^{\mathcal O(b)}(C\beta/M)^{R+1}$. Choosing $M=\lceil Ce^c\beta\rceil$ gives the same decay in $R$. For $E\le1$, summing these bounds over at most $w$ boundaries yields (see End Matter; Lemma~\ref{lem:sm-mpo-error})
\begin{align}
\label{eq:trunc-bound-gw}
\frac{\|G_W-e^{-\beta H_{\theta,W}}\|_1}{Z_W}\lesssim E\le w\,e^{C_cb}(e^{-cK}+e^{-cR}),
\end{align}
where $Z_W=\tr(e^{-\beta H_{\theta,W}})$. We can make the relative error at most $\zeta/8$ with $K,R\le C'_c b+c^{-1}\log(w/\zeta)$. Since $\|P_a\|=1$, each trace in the ratio changes by at most $\zeta Z_W/8$, and $|\tr(G_W)|\ge(1-\zeta/8)Z_W$. Thus
\begin{align}
\label{eq:GW-exp-values}
\left|\frac{\tr(P_a G_W)}{\tr(G_W)}-\mu_a^W(\theta)\right|\le \frac{\zeta}{2}.
\end{align}
Together with step \textit{(i)}, this gives the desired accuracy $\zeta$.

\emph{(iii) Efficient MPO representation of $G_W$.} Each $V_i$ is a sum of a constant number of tensor products across boundary $i$. Commuting a product with $H_0$ gives two terms, one for each side of the boundary. We record the insertion count, ordered bin labels, tensor-product labels, and left and right derivative orders in a history $\gamma_i$ shared by the two adjacent blocks.

Each Taylor term has a fixed operator coefficient evaluated at the bin centers. Its scalar integral factorizes over boundaries because $\Delta_{\mathbf k}$ is a product of simplices. $U(t)$ factorizes over blocks as well. On block $j$, insertions at nonadjacent boundaries act as the identity, so the intervening propagators combine. The block operator thus depends only on $\gamma_{j-1}$ and $\gamma_j$. Absorbing each boundary weight into the block on its left gives the MPO $G_W=\sum_{\{\gamma_i\}}\bigotimes_{j=1}^{N_{\mathrm B}} T_j(\gamma_{j-1},\gamma_j)$, where $N_{\mathrm B}$ is the number of blocks and $\gamma_0=\gamma_{N_{\mathrm B}}=\varnothing$ (Proposition~\ref{prop:sm-mpo-representation}).

For $k$ insertions at a boundary, there are $\binom{M+k-1}{k}$ nondecreasing sequences of bin labels and $\binom{R+2k}{2k}$ ways to distribute at most $R$ derivatives among the $2k$ left and right factors. With a constant number of product labels per insertion, summing over $k\le K$ gives bond dimension $D\le e^{\mathcal O(M+K+R)}$. Each block has dimension $q\le e^{\mathcal O(R+1)}$. The cutoffs in step~\textit{(ii)} thus give $Dq\le e^{C_c b}(w/\zeta)^{A/c}$, where $A$ depends only on $r$. Increasing $c$ reduces the exponent of $w/\zeta$ while preserving the single-exponential dependence on $\beta$.

Finally, for each window $W$, we construct a single MPO $G_W$ and contract it for all observables assigned to $W$ in time polynomial in $w,D,q,M,K,R$, with degree $d_*$ independent of $c$. For any fixed $p>0$, choosing $c$ such that $d_*A/c\le p/2$ gives $(Dq)^{d_*}\le e^{\mathcal O_c(b)}(w/\zeta)^{p/2}$. By steps~\textit{(i)} and~\textit{(ii)}, $w,M,K,R$ grow at most exponentially in $\beta$ and polylogarithmically in $1/\zeta$. Absorbing the remaining polylogarithmic factors into $\zeta^{-p/2}$ gives a cost of $\mathcal O(e^{\mathcal O(\beta)}\zeta^{-p})$ per window. Since there are at most $n$ windows, this proves Theorem~\ref{thm:local-expectations}.

\emph{Efficient 1D Gibbs-state preparation.---}The MPO construction underlying Theorem~\ref{thm:local-expectations} can be extended to approximate the full Gibbs state. 
\begin{theorem}
\label{thm:full-gibbs}
For any finite-range 1D Hamiltonian with bounded local strength, any $\beta>0$, and any $\varepsilon\in(0,1)$, there exists a classical algorithm that constructs an MPO $\hat\rho_\beta$ satisfying $\|\hat\rho_\beta - \rho_\beta\|_1\le\varepsilon$ in $e^{\mathcal O(\beta)}\operatorname{poly}(n,1/\varepsilon)$ time. 
\end{theorem}
To obtain this result, we apply the construction of $G_W$ to the full chain with imaginary-time parameter $\beta/2$ and extend the truncation bound in Eq.~\eqref{eq:trunc-bound-gw} to the Hilbert--Schmidt norm. The resulting MPO $A$ satisfies $\|A-e^{-\beta H/2}\|_2\le\mathcal O(\varepsilon)\|e^{-\beta H/2}\|_2$, yielding a positive and normalized approximation to the Gibbs state, $\hat{\rho}_\beta=AA^\dagger/\tr(AA^\dagger)$. Moreover, the normalized vectorization of $A$ gives an MPS approximation to the thermofield double state and a purification of $\hat{\rho}_\beta$.

In particular, the algorithm runs in polynomial time in $n$ and $1/\varepsilon$ throughout the regime $\beta=\mathcal O(\log n)$. For inverse-polynomial accuracy, the previously known runtime bound in this regime was quasi-polynomial, $n^{\mathcal O(\log\log n)}$~\cite{kuwahara2021improved}. To our knowledge, Theorem~\ref{thm:full-gibbs} gives the first polynomial-time classical algorithm with this guarantee for general finite-range quantum spin chains.

\emph{Conclusion and outlook.---}We have established the first sample- and time-optimal algorithm for learning finite-range quantum spin chains from Gibbs states at any finite temperature using only local Pauli measurements. Our approach combines the spatial locality of the Hessian, which allows us to control error propagation independently of the system size, with a new classical algorithm for efficiently computing local Gibbs expectations. The underlying MPO construction also yields the first polynomial-time classical algorithm for approximating 1D Gibbs states throughout the regime $\beta=\mathcal O(\log n)$.

A promising direction for future work is to implement and benchmark our algorithm on large-scale quantum spin chains, guided by a sharper analysis of the constants in our complexity bounds. A more fundamental question is whether our optimal learning guarantees extend to higher-dimensional systems~\cite{capel2025decay,adhikari2025uniform} or to spin chains with long-range interactions~\cite{kimura2025clustering,kim2025thermal,scandi2026statistical}, provided that thermal correlations decay sufficiently rapidly. Finally, motivated by the improved thermal area law~\cite{kuwahara2021improved}, it remains open whether MPO approximations of 1D Gibbs states can be constructed in $e^{o(\beta)}\operatorname{poly}(n,1/\varepsilon)$ time.

\emph{Acknowledgements.---}This work was supported by the U.S. Department of Energy (DOE), Office of Science, Accelerated Research in Quantum Computing, Fundamental Algorithmic Research toward Quantum Utility (FAR-Qu). 
L.P.G.P. also acknowledges support from the Quantum Science Center (QSC), a National Quantum Information Science Research Center of the U.S. DOE and the Beyond Moore’s Law project of the Advanced Simulation and Computing Program at LANL. 

\emph{AI statement.---} We acknowledge the use of ChatGPT for assistance in developing proof strategies, identifying errors in proofs and calculations, revising the manuscript, and helping prepare figures.

\emph{Note added.---}While we were finalizing this manuscript, Ref.~\cite{yang2026near} appeared, achieving near-optimal sample and time complexities on lattices of arbitrary fixed dimension. However, both bounds incur a polylogarithmic overhead in $1/\varepsilon$, and its measurement support size depends on $\beta$ and $\varepsilon$, whereas our approach uses only $\mathcal{O}(1)$-size measurements.

\addtocontents{toc}{\string\tocdepth@munge}

\bibliography{ref}

@article{huang2023learning,
  title = {Learning Many-Body Hamiltonians with Heisenberg-Limited Scaling},
  author = {Huang, Hsin-Yuan and Tong, Yu and Fang, Di and Su, Yuan},
  journal = {Phys. Rev. Lett.},
  volume = {130},
  issue = {20},
  pages = {200403},
  numpages = {7},
  year = {2023},
  month = {May},
  publisher = {American Physical Society},
  doi = {10.1103/PhysRevLett.130.200403},
  url = {https://link.aps.org/doi/10.1103/PhysRevLett.130.200403}
}

@article{qi2019determining,
  doi = {10.22331/q-2019-07-08-159},
  url = {https://doi.org/10.22331/q-2019-07-08-159},
  title = {Determining a local {H}amiltonian from a single eigenstate},
  author = {Qi, Xiao-Liang and Ranard, Daniel},
  journal = {{Quantum}},
  issn = {2521-327X},
  publisher = {{Verein zur F{\"{o}}rderung des Open Access Publizierens in den Quantenwissenschaften}},
  volume = {3},
  pages = {159},
  month = jul,
  year = {2019}
}

@article{wiebe2014hamiltonian,
  title = {Hamiltonian Learning and Certification Using Quantum Resources},
  author = {Wiebe, Nathan and Granade, Christopher and Ferrie, Christopher and Cory, D. G.},
  journal = {Phys. Rev. Lett.},
  volume = {112},
  issue = {19},
  pages = {190501},
  numpages = {5},
  year = {2014},
  month = {May},
  publisher = {American Physical Society},
  doi = {10.1103/PhysRevLett.112.190501},
  url = {https://link.aps.org/doi/10.1103/PhysRevLett.112.190501}
}

@article{gu2024practical,
	author = {Gu, Andi and Cincio, Lukasz and Coles, Patrick J.},
	da = {2024/01/08},
	doi = {10.1038/s41467-023-44008-1},
	id = {Gu2024},
	isbn = {2041-1723},
	journal = {Nature Communications},
	number = {1},
	pages = {312},
	title = {Practical Hamiltonian learning with unitary dynamics and Gibbs states},
	ty = {JOUR},
	url = {https://doi.org/10.1038/s41467-023-44008-1},
	volume = {15},
	year = {2024}}

@INPROCEEDINGS{bakshi2024structure,
  author={Bakshi, Ainesh and Liu, Allen and Moitra, Ankur and Tang, Ewin},
  booktitle={2024 IEEE 65th Annual Symposium on Foundations of Computer Science (FOCS)}, 
  title={Structure Learning of Hamiltonians from Real-Time Evolution}, 
  year={2024},
  volume={},
  number={},
  pages={1037-1050},
  doi={10.1109/FOCS61266.2024.00069}}

@article{rouze2024learning,
  doi = {10.22331/q-2024-04-30-1319},
  url = {https://doi.org/10.22331/q-2024-04-30-1319},
  title = {Learning quantum many-body systems from a few copies},
  author = {Rouz{\'{e}}, Cambyse and Stilck Fran{\c{c}}a, Daniel},
  journal = {{Quantum}},
  issn = {2521-327X},
  publisher = {{Verein zur F{\"{o}}rderung des Open Access Publizierens in den Quantenwissenschaften}},
  volume = {8},
  pages = {1319},
  month = apr,
  year = {2024}
}

@article{dutkiewicz2024the,
  doi = {10.22331/q-2024-11-26-1537},
  url = {https://doi.org/10.22331/q-2024-11-26-1537},
  title = {The advantage of quantum control in many-body {H}amiltonian learning},
  author = {Dutkiewicz, Alicja and O'Brien, Thomas E. and Schuster, Thomas},
  journal = {{Quantum}},
  issn = {2521-327X},
  publisher = {{Verein zur F{\"{o}}rderung des Open Access Publizierens in den Quantenwissenschaften}},
  volume = {8},
  pages = {1537},
  month = nov,
  year = {2024}
}

@article{bairey2019learning,
  title = {Learning a Local Hamiltonian from Local Measurements},
  author = {Bairey, Eyal and Arad, Itai and Lindner, Netanel H.},
  journal = {Phys. Rev. Lett.},
  volume = {122},
  issue = {2},
  pages = {020504},
  numpages = {5},
  year = {2019},
  month = {Jan},
  publisher = {American Physical Society},
  doi = {10.1103/PhysRevLett.122.020504},
  url = {https://link.aps.org/doi/10.1103/PhysRevLett.122.020504}
}

@article{hangleiter2024robustly,
  author  = {Hangleiter, Dominik and Roth, Ingo and Fuksa, Jon{\'a}{\v{s}}
             and Eisert, Jens and Roushan, Pedram},
  title   = {Robustly learning the {Hamiltonian} dynamics of a
             superconducting quantum processor},
  journal = {Nature Communications},
  volume  = {15},
  pages   = {9595},
  year    = {2024},
  doi     = {10.1038/s41467-024-52629-3}
}

@article{rouze2024efficient,
	author = {Rouz{\'e}, Cambyse and Stilck Fran{\c c}a, Daniel and Onorati, Emilio and Watson, James D.},
	da = {2024/09/05},
	doi = {10.1038/s41467-024-51439-x},
	id = {Rouz{\'e}2024},
	isbn = {2041-1723},
	journal = {Nature Communications},
	number = {1},
	pages = {7755},
	title = {Efficient learning of ground and thermal states within phases of matter},
	ty = {JOUR},
	url = {https://doi.org/10.1038/s41467-024-51439-x},
	volume = {15},
	year = {2024}}

@inproceedings{zhao2025learning,
author = {Zhao, Andrew},
title = {Learning the Structure of Any Hamiltonian from Minimal Assumptions},
year = {2025},
isbn = {9798400715105},
publisher = {Association for Computing Machinery},
address = {New York, NY, USA},
url = {https://doi.org/10.1145/3717823.3718115},
doi = {10.1145/3717823.3718115},
booktitle = {Proceedings of the 57th Annual ACM Symposium on Theory of Computing},
pages = {1201–1211},
numpages = {11},
location = {Prague, Czechia},
series = {STOC '25}
}

@article{shin2026heisenberglimited,
  title = {Heisenberg-Limited Hamiltonian Learning Without Short-Time Control},
  author = {Shin, Myeongjin and Lee, Junseo and Oh, Changhun},
  journal = {PRX Quantum},
  volume = {7},
  issue = {4},
  pages = {043011},
  numpages = {29},
  year = {2026},
  month = {Oct},
  publisher = {American Physical Society},
  doi = {10.1103/kjvf-jgqj},
  url = {https://link.aps.org/doi/10.1103/kjvf-jgqj}
}

@misc{abbas2026nearly,
      title={Nearly optimal algorithms to learn sparse quantum Hamiltonians in physically motivated distances}, 
      author={Amira Abbas and Nunzia Cerrato and Francisco Escudero Gutiérrez and Dmitry Grinko and Francesco Anna Mele and Pulkit Sinha},
      year={2026},
      eprint={2509.09813},
      archivePrefix={arXiv},
      primaryClass={quant-ph},
      url={https://arxiv.org/abs/2509.09813}, 
}

@misc{shin2026emergent,
      title={Emergent Prethermal Symmetries for Scalable Hamiltonian Learning}, 
      author={Myeongjin Shin and Junseo Lee and Iman Marvian and Yu Tong},
      year={2026},
      eprint={2609.27181},
      archivePrefix={arXiv},
      primaryClass={quant-ph},
      url={https://arxiv.org/abs/2609.27181}, 
}

@misc{bergamaschi2026stationarity,
      title={The stationarity test: a framework for learning quantum many-body systems from their thermal states}, 
      author={Thiago Bergamaschi},
      year={2026},
      eprint={2610.01074},
      archivePrefix={arXiv},
      primaryClass={quant-ph},
      url={https://arxiv.org/abs/2610.01074}, 
}

@misc{yang2026near,
      title={Near-Optimal Learning of Quantum Many-Body Systems from Gibbs and Thermal Metastable States via the Stationarity Test}, 
      author={Tai Hsuan Yang},
      year={2026},
      eprint={2611.01520},
      archivePrefix={arXiv},
      primaryClass={quant-ph},
      url={https://arxiv.org/abs/2611.01520}, 
}

@article{hu2025ansatzfree,
  title = {Ansatz-Free Hamiltonian Learning with Heisenberg-Limited Scaling},
  author = {Hu, Hong-Ye and Ma, Muzhou and Gong, Weiyuan and Ye, Qi and Tong, Yu and Flammia, Steven T. and Yelin, Susanne F.},
  journal = {PRX Quantum},
  volume = {6},
  issue = {4},
  pages = {040315},
  numpages = {30},
  year = {2025},
  month = {Oct},
  publisher = {American Physical Society},
  doi = {10.1103/j7b8-pb77},
  url = {https://link.aps.org/doi/10.1103/j7b8-pb77}
}

@ARTICLE{ma2026learning,
  author={Ma, Muzhou and Flammia, Steven T. and Preskill, John and Tong, Yu},
  journal={IEEE Transactions on Information Theory}, 
  title={Learning k-Body Hamiltonians via Compressed Sensing}, 
  year={2026},
  volume={72},
  number={10},
  pages={7553-7577},
  doi={10.1109/TIT.2026.3720996}}

@article{franca2024efficient,
  title = {Efficient and robust estimation of many-qubit Hamiltonians},
  author = {Stilck Fran{\c{c}}a, Daniel and Markovich, Liubov A. and Dobrovitski, V. V. and Werner, Albert H. and Borregaard, Johannes},
  journal = {Nature Communications},
  volume = {15},
  pages = {311},
  year = {2024},
  doi = {10.1038/s41467-023-44012-5}
}

@article{li2020hamiltonian,
  title = {Hamiltonian tomography via quantum quench},
  author = {Li, Zhi and Zou, Liujun and Hsieh, Timothy H.},
  journal = {Physical Review Letters},
  volume = {124},
  number = {16},
  pages = {160502},
  year = {2020},
  doi = {10.1103/PhysRevLett.124.160502}
}

@article{shabani2011estimation,
  title = {Estimation of many-body quantum Hamiltonians via compressive sensing},
  author = {Shabani, A. and Mohseni, M. and Lloyd, S. and Kosut, R. L. and Rabitz, H.},
  journal = {Physical Review A},
  volume = {84},
  number = {1},
  pages = {012107},
  year = {2011},
  doi = {10.1103/PhysRevA.84.012107}
}

@inproceedings{narayanan2025improved,
  title = {Improved algorithms for learning quantum Hamiltonians, via flat polynomials},
  author = {Narayanan, Shyam},
  booktitle = {Proceedings of the Thirty-Eighth Conference on Learning Theory},
  series = {Proceedings of Machine Learning Research},
  volume = {291},
  pages = {4360--4385},
  publisher = {PMLR},
  year = {2025},
  url = {https://proceedings.mlr.press/v291/narayanan25a.html}
}

@article{anshu2021sampleefficient,
	author = {Anshu, Anurag and Arunachalam, Srinivasan and Kuwahara, Tomotaka and Soleimanifar, Mehdi},
	da = {2021/08/01},
	doi = {10.1038/s41567-021-01232-0},
	id = {Anshu2021},
	isbn = {1745-2481},
	journal = {Nature Physics},
	number = {8},
	pages = {931--935},
	title = {Sample-efficient learning of interacting quantum systems},
	ty = {JOUR},
	url = {https://doi.org/10.1038/s41567-021-01232-0},
	volume = {17},
	year = {2021}}

@article{haah2024learning,
	author = {Haah, Jeongwan and Kothari, Robin and Tang, Ewin},
	da = {2024/06/01},
	doi = {10.1038/s41567-023-02376-x},
	id = {Haah2024},
	isbn = {1745-2481},
	journal = {Nature Physics},
	number = {6},
	pages = {1027--1031},
	title = {Learning quantum Hamiltonians from high-temperature Gibbs states and real-time evolutions},
	ty = {JOUR},
	url = {https://doi.org/10.1038/s41567-023-02376-x},
	volume = {20},
	year = {2024}}

@article{garciapintos2024estimation,
  title = {Estimation of Hamiltonian Parameters from Thermal States},
  author = {Garc{\'{\i}}a-Pintos, Luis Pedro and Bharti, Kishor and Bringewatt, Jacob and Dehghani, Hossein and Ehrenberg, Adam and Yunger Halpern, Nicole and Gorshkov, Alexey V.},
  journal = {Phys. Rev. Lett.},
  volume = {133},
  issue = {4},
  pages = {040802},
  numpages = {7},
  year = {2024},
  month = {Jul},
  publisher = {American Physical Society},
  doi = {10.1103/PhysRevLett.133.040802},
  url = {https://link.aps.org/doi/10.1103/PhysRevLett.133.040802}
}

@INPROCEEDINGS{chen2025learning,
  author={Chen, Chi-Fang and Anshu, Anurag and Nguyen, Quynh T.},
  booktitle={2025 IEEE 66th Annual Symposium on Foundations of Computer Science (FOCS)}, 
  title={Learning quantum Gibbs states locally and efficiently}, 
  year={2025},
  volume={},
  number={},
  pages={1458-1464},
  doi={10.1109/FOCS63196.2025.00076}}

@misc{artymowicz2024certified,
      title={Certified algorithms for quantum Hamiltonian learning via energy-entropy inequalities}, 
      author={Adam Artymowicz and Hamza Fawzi and Omar Fawzi and Samuel O. Scalet},
      year={2024},
      eprint={2410.23284},
      archivePrefix={arXiv},
      primaryClass={quant-ph},
      url={https://arxiv.org/abs/2410.23284}, 
}

@inproceedings{bakshi2024learning,
author = {Bakshi, Ainesh and Liu, Allen and Moitra, Ankur and Tang, Ewin},
title = {Learning Quantum Hamiltonians at Any Temperature in Polynomial Time},
year = {2024},
isbn = {9798400703836},
publisher = {Association for Computing Machinery},
address = {New York, NY, USA},
url = {https://doi.org/10.1145/3618260.3649619},
doi = {10.1145/3618260.3649619},
booktitle = {Proceedings of the 56th Annual ACM Symposium on Theory of Computing},
pages = {1470–1477},
numpages = {8},
location = {Vancouver, BC, Canada},
series = {STOC 2024}
}

@misc{wang2026efficient,
      title={Efficient learning of quantum interactions from thermal metastable states}, 
      author={Bingrun Wang and Qi Ye and Chi-Fang Chen},
      year={2026},
      eprint={2610.01538},
      archivePrefix={arXiv},
      primaryClass={quant-ph},
      url={https://arxiv.org/abs/2610.01538}, 
}

@misc{shukla2026operator,
      title={Operator Score Matching for Learning Quantum Hamiltonians}, 
      author={Shreya Shukla and Abhijith Jayakumar and Andrey Y. Lokhov},
      year={2026},
      eprint={2609.25246},
      archivePrefix={arXiv},
      primaryClass={quant-ph},
      url={https://arxiv.org/abs/2609.25246}, 
}

@article{kimura2025clustering,
  author  = {Kimura, Yusuke and Kuwahara, Tomotaka},
  title   = {Clustering Theorem in {1D} Long-Range Interacting Systems at Arbitrary Temperatures},
  journal = {Communications in Mathematical Physics},
  volume  = {406},
  pages   = {65},
  year    = {2025},
  doi     = {10.1007/s00220-025-05242-4}
}

@article{scalet2024faster,
  author = {Scalet, Samuel O.},
  title = {A faster algorithm for the free energy in one-dimensional quantum systems},
  journal = {Journal of Mathematical Physics},
  volume = {65},
  number = {8},
  pages = {081901},
  year = {2024},
  publisher = {AIP Publishing},
  doi = {10.1063/5.0218349},
  url = {https://doi.org/10.1063/5.0218349}
}

@article{kuwahara2021improved,
  title = {Improved Thermal Area Law and Quasilinear Time Algorithm for Quantum Gibbs States},
  author = {Kuwahara, Tomotaka and Alhambra, {\'A}lvaro M. and Anshu, Anurag},
  journal = {Phys. Rev. X},
  volume = {11},
  issue = {1},
  pages = {011047},
  numpages = {42},
  year = {2021},
  month = {Mar},
  publisher = {American Physical Society},
  doi = {10.1103/PhysRevX.11.011047},
  url = {https://link.aps.org/doi/10.1103/PhysRevX.11.011047}
}

@misc{pilatowskycameo2026onedimensional,
  title = {One-dimensional quantum Gibbs states in constant circuit depth},
  author = {Saúl Pilatowsky-Cameo and Georgios Styliaris and Ainesh Bakshi and Daniel Malz},
  year = {2026},
  eprint = {2609.35973},
  archivePrefix = {arXiv},
  primaryClass = {quant-ph},
  url = {https://arxiv.org/abs/2609.35973}
}

@inproceedings{bergamaschi2026fast,
author = {Bergamaschi, Thiago and Chen, Chi-Fang},
title = {Fast Mixing of Quantum Spin Chains at All Temperatures},
year = {2026},
isbn = {9798400725364},
publisher = {Association for Computing Machinery},
address = {New York, NY, USA},
url = {https://doi.org/10.1145/3798129.3800798},
doi = {10.1145/3798129.3800798},
booktitle = {Proceedings of the 58th Annual ACM Symposium on Theory of Computing},
pages = {835–844},
numpages = {10},
location = {Salt Lake City, UT, USA},
series = {STOC '26}
}

@misc{kim2026rapid,
  title = {Rapid mixing of quantum spin chains at any finite temperature},
  author = {Leeseok Kim},
  year = {2026},
  eprint = {2610.01190},
  archivePrefix = {arXiv},
  primaryClass = {quant-ph},
  url = {https://arxiv.org/abs/2610.01190}
}

@misc{rouze2026rapid,
  title = {Rapid mixing of Gibbs samplers via quantum Dobrushin--Shlosman conditions},
  author = {Cambyse Rouzé and Daniel Stilck França},
  year = {2026},
  eprint = {2610.03578},
  archivePrefix = {arXiv},
  primaryClass = {quant-ph},
  url = {https://arxiv.org/abs/2610.03578}
}

@article{verstraete2004matrix,
  title = {Matrix Product Density Operators: Simulation of Finite-Temperature and Dissipative Systems},
  author = {Verstraete, F. and Garc{\'{\i}}a-Ripoll, J. J. and Cirac, J. I.},
  journal = {Phys. Rev. Lett.},
  volume = {93},
  issue = {20},
  pages = {207204},
  numpages = {4},
  year = {2004},
  month = {Nov},
  publisher = {American Physical Society},
  doi = {10.1103/PhysRevLett.93.207204},
  url = {https://link.aps.org/doi/10.1103/PhysRevLett.93.207204}
}

@article{hastings2007quantum,
  title = {Quantum belief propagation: An algorithm for thermal quantum systems},
  author = {Hastings, M. B.},
  journal = {Phys. Rev. B},
  volume = {76},
  issue = {20},
  pages = {201102(R)},
  numpages = {4},
  year = {2007},
  month = {Nov},
  publisher = {American Physical Society},
  doi = {10.1103/PhysRevB.76.201102},
  url = {https://link.aps.org/doi/10.1103/PhysRevB.76.201102}
}

@misc{kuwahara2018polynomial,
      title={Polynomial-time Classical Simulation for One-dimensional Quantum Gibbs States}, 
      author={Tomotaka Kuwahara and Keiji Saito},
      year={2018},
      eprint={1807.08424},
      archivePrefix={arXiv},
      primaryClass={quant-ph},
      url={https://arxiv.org/abs/1807.08424}, 
}

@article{falk1969susceptibility,
  title = {Susceptibility and Fluctuation},
  author = {Falk, H. and Bruch, Ludwig W.},
  journal = {Phys. Rev.},
  volume = {180},
  issue = {2},
  pages = {442--444},
  numpages = {0},
  year = {1969},
  month = {Apr},
  publisher = {American Physical Society},
  doi = {10.1103/PhysRev.180.442},
  url = {https://link.aps.org/doi/10.1103/PhysRev.180.442}
}

@article{bravyi2006liebrobinson,
  title = {Lieb-Robinson Bounds and the Generation of Correlations and Topological Quantum Order},
  author = {Bravyi, S. and Hastings, M. B. and Verstraete, F.},
  journal = {Phys. Rev. Lett.},
  volume = {97},
  issue = {5},
  pages = {050401},
  numpages = {4},
  year = {2006},
  month = {Jul},
  publisher = {American Physical Society},
  doi = {10.1103/PhysRevLett.97.050401},
  url = {https://link.aps.org/doi/10.1103/PhysRevLett.97.050401}
}

@article{alhambra2021locally,
  title = {Locally Accurate Tensor Networks for Thermal States and Time Evolution},
  author = {Alhambra, {\'A}lvaro M. and Cirac, J. Ignacio},
  journal = {PRX Quantum},
  volume = {2},
  issue = {4},
  pages = {040331},
  numpages = {18},
  year = {2021},
  month = {Nov},
  publisher = {American Physical Society},
  doi = {10.1103/PRXQuantum.2.040331},
  url = {https://link.aps.org/doi/10.1103/PRXQuantum.2.040331}
}

@article{huang2021locally,
   title={Locally accurate matrix product approximation to thermal states},
   volume={66},
   ISSN={2095-9273},
   url={http://dx.doi.org/10.1016/j.scib.2021.08.011},
   DOI={10.1016/j.scib.2021.08.011},
   number={24},
   journal={Science Bulletin},
   publisher={Elsevier BV},
   author={Huang, Yichen},
   year={2021},
   month=Dec, pages={2456–2457} }

@article{dalzell2019local,
  doi = {10.22331/q-2019-09-23-187},
  url = {https://doi.org/10.22331/q-2019-09-23-187},
  title = {Locally accurate {MPS} approximations for ground states of one-dimensional gapped local {H}amiltonians},
  author = {Dalzell, Alexander M. and Brand{\~{a}}o, Fernando G. S. L.},
  journal = {{Quantum}},
  issn = {2521-327X},
  publisher = {{Verein zur F{\"{o}}rderung des Open Access Publizierens in den Quantenwissenschaften}},
  volume = {3},
  pages = {187},
  month = sep,
  year = {2019}
}

@article{alhambra2023quantum,
  title = {Quantum Many-Body Systems in Thermal Equilibrium},
  author = {Alhambra, {\'A}lvaro M.},
  journal = {PRX Quantum},
  volume = {4},
  issue = {4},
  pages = {040201},
  numpages = {35},
  year = {2023},
  month = {Nov},
  publisher = {American Physical Society},
  doi = {10.1103/PRXQuantum.4.040201},
  url = {https://link.aps.org/doi/10.1103/PRXQuantum.4.040201}
}

@article{kubo1957statistical,
  author  = {Kubo, Ryogo},
  title   = {Statistical-Mechanical Theory of Irreversible Processes. {I}.
             General Theory and Simple Applications to Magnetic and
             Conduction Problems},
  journal = {Journal of the Physical Society of Japan},
  volume  = {12},
  number  = {6},
  pages   = {570--586},
  year    = {1957},
  doi     = {10.1143/JPSJ.12.570},
  url     = {https://doi.org/10.1143/JPSJ.12.570}
}

@article{bubeck2015convex,
  author  = {Bubeck, S{\'e}bastien},
  title   = {Convex Optimization: Algorithms and Complexity},
  journal = {Foundations and Trends in Machine Learning},
  volume  = {8},
  number  = {3--4},
  pages   = {231--357},
  year    = {2015},
  doi     = {10.1561/2200000050}
}

@article{degen2017quantum,
  author  = {Degen, C. L. and Reinhard, F. and Cappellaro, P.},
  title   = {Quantum sensing},
  journal = {Rev. Mod. Phys.},
  volume  = {89},
  pages   = {035002},
  year    = {2017},
  doi     = {10.1103/RevModPhys.89.035002}
}

@article{giovannetti2011advances,
  author  = {Giovannetti, Vittorio and Lloyd, Seth and Maccone, Lorenzo},
  title   = {Advances in quantum metrology},
  journal = {Nat. Photonics},
  volume  = {5},
  pages   = {222--229},
  year    = {2011},
  doi     = {10.1038/nphoton.2011.35}
}

@article{eisert2020quantum,
  author  = {Eisert, Jens and Hangleiter, Dominik and Walk, Nathan
             and Roth, Ingo and Markham, Damian and Parekh, Rhea
             and Chabaud, Ulysse and Kashefi, Elham},
  title   = {Quantum certification and benchmarking},
  journal = {Nat. Rev. Phys.},
  volume  = {2},
  pages   = {382--390},
  year    = {2020},
  doi     = {10.1038/s42254-020-0186-4}
}

@article{bloch2008many-body,
  title = {Many-body physics with ultracold gases},
  author = {Bloch, Immanuel and Dalibard, Jean and Zwerger, Wilhelm},
  journal = {Rev. Mod. Phys.},
  volume = {80},
  issue = {3},
  pages = {885--964},
  numpages = {0},
  year = {2008},
  month = {Jul},
  publisher = {American Physical Society},
  doi = {10.1103/RevModPhys.80.885},
  url = {https://link.aps.org/doi/10.1103/RevModPhys.80.885}
}

@article{capel2025decay,
  author = {Capel, {\'A}ngela and Moscolari, Massimo and
            Teufel, Stefan and Wessel, Tom},
  title = {From Decay of Correlations to Locality and
           Stability of the {Gibbs} State},
  journal = {Communications in Mathematical Physics},
  volume = {406},
  pages = {43},
  year = {2025},
  doi = {10.1007/s00220-024-05198-x},
  eprint = {2310.09182},
  archivePrefix = {arXiv},
  primaryClass = {math-ph}
}

@misc{adhikari2025uniform,
  author = {Adhikari, Arka and Henheik, Joscha and
            Lemm, Marius and Wessel, Tom},
  title = {Uniform-in-temperature locality estimates
           for weakly interacting quantum systems},
  year = {2025},
  eprint = {2508.15907},
  archivePrefix = {arXiv},
  primaryClass = {math-ph},
  url = {https://arxiv.org/abs/2508.15907}
}

@misc{scandi2026statistical,
  author = {Scandi, Matteo and Alhambra, {\'A}lvaro M.},
  title = {Statistical Mechanics of One-Dimensional Long Range
           Quantum Systems: Complex Time Evolution and Transfer Operators},
  year = {2026},
  eprint = {2612.13803},
  archivePrefix = {arXiv},
  primaryClass = {quant-ph},
  url = {https://arxiv.org/abs/2612.13803}
}

@article{kim2025thermal,
  author = {Kim, Donghoon and Kuwahara, Tomotaka and Saito, Keiji},
  title = {Thermal Area Law in Long-Range Interacting Systems},
  journal = {Phys. Rev. Lett.},
  volume = {134},
  pages = {020402},
  year = {2025},
  doi = {10.1103/PhysRevLett.134.020402},
  eprint = {2404.04172},
  archivePrefix = {arXiv},
  primaryClass = {quant-ph}
}
\bibliographystyle{apsrev4-2}

\clearpage

\onecolumngrid
\begin{center}
\textbf{\large End Matter}
\end{center}
\twocolumngrid

\emph{Estimation of local expectation values.---}We repeat each pattern in $\{X,Y,Z\}^r$ along the chain. Sites in any interval of length at most $r$ have distinct residues modulo $r$, so every $P_a$ is compatible with at least one of these $3^r$ settings. We measure all qubits in parallel on $N_0$ independent copies of $\rho_{\theta^\star}$ per setting.

For each $P_a$, fix one compatible setting and average the products of outcomes on its support to obtain $\hat\mu_a$. These products take values in $\{-1,1\}$ and have mean $\mu_a(\theta^\star)$. Hoeffding's inequality and a union bound give
\begin{align}
\Pr\left[\|\hat\mu-\mu(\theta^\star)\|_{\ell_\infty}
>\eta\right]\le 2m e^{-N_0\eta^2/2}.
\end{align}
Independence across copies suffices for each $P_a$. The union bound allows correlated estimates. Taking $N_0=\lceil 2\eta^{-2}\log(2m/\delta)\rceil$ bounds the failure probability by $\delta$ using $N=3^rN_0=\mathcal O(\eta^{-2}\log(2m/\delta))$ copies.

\emph{BKM representation of the Hessian.---}Here we derive Eq.~\eqref{eq:bkm-hessian-main}. Recall that $\rho_\theta=e^{-\beta H_\theta}/Z(\theta)$, $Z(\theta)=\tr(e^{-\beta H_\theta})$, and $\mu_a(\theta)=\tr(\rho_\theta P_a)$. Denote $\widetilde P_a=P_a-\mu_a(\theta)I$ and $\partial_{\theta_b}:= \partial/\partial{\theta_b}$. 

Since $\partial_{\theta_b}H_\theta=P_b$, Duhamel's formula gives $\partial_{\theta_b}e^{-\beta H_\theta} = -\beta\int_0^1 e^{-\beta(1-s)H_\theta}P_b e^{-\beta sH_\theta}ds$. Taking the trace and using cyclicity, we obtain $\partial_{\theta_b}Z(\theta) = -\beta\tr(e^{-\beta H_\theta}P_b) = -\beta Z(\theta)\mu_b(\theta)$.  Differentiating the Gibbs state therefore yields
\begin{align}
\partial_{\theta_b}\rho_\theta &= \frac{\partial_{\theta_b}e^{-\beta H_\theta}}{Z(\theta)}
- \rho_\theta \frac{\partial_{\theta_b}Z(\theta)}{Z(\theta)} \nonumber\\
&= -\beta\int_0^1 \rho_\theta^{1-s}P_b\rho_\theta^s ds +\beta\mu_b(\theta)\rho_\theta \nonumber\\
&= -\beta\int_0^1 \rho_\theta^{1-s}\widetilde P_b \rho_\theta^s ds,
\end{align}
where the last equality follows from $\rho_\theta^{1-s}\rho_\theta^s=\rho_\theta$.

It follows that
\begin{align}
\partial_{\theta_b}\mu_a(\theta)
&= \tr\left(P_a\partial_{\theta_b}\rho_\theta\right) \nonumber\\
&= -\beta\int_0^1 \tr\left(P_a\rho_\theta^{1-s}\widetilde P_b\rho_\theta^s \right)ds \nonumber\\
&= -\beta\int_0^1 \tr\left(\rho_\theta^{1-s}\widetilde P_a
\rho_\theta^s\widetilde P_b \right)ds.
\end{align}
For the last step, we used cyclicity of the trace, changed the integration variable $s\mapsto1-s$, and replaced $P_a$ by $\widetilde P_a$. This replacement leaves the integral unchanged because $\tr\left( \rho_\theta^{1-s}I\rho_\theta^s\widetilde P_b \right) = \tr(\rho_\theta\widetilde P_b) = 0$. Combining this identity with Eq.~\eqref{eq:loss-hessian} proves Eq.~\eqref{eq:bkm-hessian-main}.

\begin{figure*}[t!]
    \centering
    \includegraphics[width=0.95\textwidth]{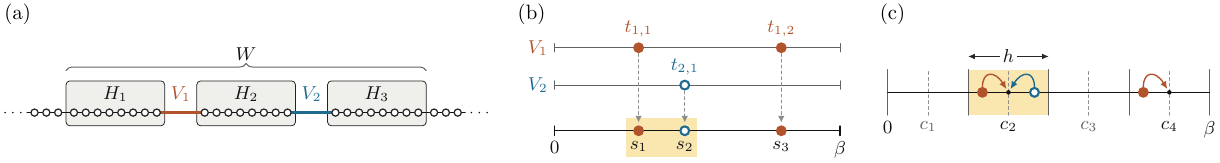}
    \caption{Construction of $G_W$. (a) Block Hamiltonians $H_j$ and interblock couplings $V_i$ in $W$. (b) Merging the insertion times of $V_1$ (filled circles) and $V_2$ (open circle) gives the chronological sequence $s_1<s_2<s_3$. (c) Arrows point to the bin centers used for Taylor expansion. The distinct times $s_1$ and $s_2$ in the shaded bin share the bin center $c_2$.}
    \label{fig:GW-construction}
\end{figure*}

\emph{Reduction to local windows.---}Let $V_{\partial W}$ be the sum of interactions crossing the boundaries of $W$ and set $H_{\theta(u)}=H_\theta-(1-u)V_{\partial W}$ for $u\in[0,1]$. At $u=0$, the Gibbs state factorizes between $W$ and its complement, so the expectation of $P_a$ is $\mu_a^W(\theta)$. At $u=1$, we recover $\mu_a(\theta)$. Integrating the response along this path using Eq.~\eqref{eq:bkm-hessian-main} gives
\begin{align}
\mu_a(\theta)-\mu_a^W(\theta)=-\beta\int_0^1\mathcal B_{\theta(u)}(P_a,V_{\partial W})\,du.
\end{align}

Only $\mathcal O(1)$ terms cross the ends of $W$. Their BKM covariances with $P_a$ exhibit stretched-exponential decay in distance, uniformly in $u$ [Eq.~\eqref{eq:sm-bkm-decay} in the SM]. A buffer of width $R_{\mathrm{win}}=\mathcal O(e^{\mathcal O(\beta)}\log^2(1/\zeta))$ between the support of $P_a$ and each cut therefore suffices to make the error at most $\zeta/2$.

To share windows, partition the chain into intervals of length $R_{\mathrm{win}}$, except possibly the last. Extend each interval by $R_{\mathrm{win}}+r$ sites on either side, stopping at the chain endpoints. Assign $P_a$ to the window whose original interval contains its leftmost support site. The extra $r$ sites ensure the required buffer even if $P_a$ extends beyond this interval. Each site belongs to only $\mathcal O(1)$ windows, so $\sum_W|W|=\mathcal O(n)$ (Lemma~\ref{lem:sm-mpo-windows}).

\emph{Construction of $G_W$.---}Within each window $W$, we group $r$ consecutive spins into a single effective site, yielding a nearest-neighbor chain with local dimension at most $2^r$. We then partition this chain into blocks of $2(R+2)$ to $4(R+2)$ effective sites, using a single block for shorter windows [Fig.~\ref{fig:GW-construction}(a)].

For each boundary $i$, let
$\mathbf t_i=(t_{i,1},\ldots,t_{i,k_i})$
list its insertion times in nondecreasing order. Merging these lists gives $s_1\le\cdots\le s_k$
with boundary labels $i_1,\ldots,i_k$, where
$k=|\mathbf k|$. For example, Fig.~\ref{fig:GW-construction}(b) gives $(i_1,i_2,i_3)=(1,2,1)$. With $U(t)=e^{-tH_0}$, the chronological integrand is
\begin{align}
F_{\mathbf k}(\mathbf t)=U(\beta-s_k)V_{i_k}U(s_k-s_{k-1})\cdots V_{i_1}U(s_1),
\end{align}
with $F_{\mathbf 0}=U(\beta)$. A boundary with $k_i=0$ contributes a factor of one to the time integral. Integrating over $\Delta_{\mathbf k}$ already accounts for all possible chronological orderings of the insertions. Thus, no additional combinatorial factor appears in the Dyson expansion,
\begin{align}
e^{-\beta H_{\theta,W}}=\sum_{\mathbf k\ge0}(-1)^{|\mathbf k|}\int_{\Delta_{\mathbf k}}F_{\mathbf k}(\mathbf t)\,d\mathbf t.
\label{eq:dyson-boundarywise}
\end{align}

To compute the Taylor coefficients, vary the insertion time $t$ of $V_i$ between fixed neighboring times $u$ and $v$. Only the adjacent propagators depend on $t$. Since $U'(\tau)=-H_0U(\tau)$,
\begin{align}
&\frac{d}{dt}\bigl[U(v-t)V_iU(t-u)\bigr] \nonumber\\
&\quad=U(v-t)(H_0V_i-V_iH_0)U(t-u) \nonumber\\
&\quad=U(v-t)[H_0,V_i]U(t-u).
\end{align}
Thus $a$ derivatives replace $V_i$ by the nested commutator $\operatorname{ad}_{H_0}^a(V_i)$, where $\operatorname{ad}_A(O)=[A,O]$.

Divide $[0,\beta]$ into $M$ bins of width $h=\beta/M$ centered at $c_m=(m-\tfrac12)h$. Replacing each time in $\mathbf t_i$ by its bin center gives a nondecreasing list $\mathbf c_i$ in the same simplex. On each cell of fixed bin labels, holding the remaining times $\mathbf t_{-i}$ fixed, define
\begin{align}
(\mathcal P_iF)(\mathbf t)=\sum_{|\alpha_i|\le R}\frac{(\mathbf t_i-\mathbf c_i)^{\alpha_i}}{\alpha_i!}\partial_i^{\alpha_i}F(\mathbf c_i,\mathbf t_{-i}),
\end{align}
where $|\alpha_i|=\sum_j\alpha_{i,j}$ and $\alpha_i!=\prod_j\alpha_{i,j}!$. For $k_i=0$, $\mathcal P_i=I$. Applying these operators in increasing boundary order gives $F_{\mathbf k}^{(M,R)}=(\prod_i\mathcal P_i)F_{\mathbf k}$ in Eq.~\eqref{eq:GW-main}.

When two insertions at distinct boundaries fall in the same time bin, both chronological orderings are possible within the same cell. In Fig.~\ref{fig:GW-construction}(c), for example, the insertion of $V_1$ can precede or follow that of $V_2$ within the shaded bin. For a single Taylor expansion to cover both orderings, the integrand and its required derivatives must agree at $s_1=s_2=c_2$. By nearest-neighbor locality, the support of $\operatorname{ad}_{H_0}^a(V_i)$ extends at most $a+1$ sites into either adjacent block. Thus, blocks of length at least $2(R+2)$ keep these supports disjoint through order $R+1$. The differentiated insertions therefore commute, and since $U(0)=I$, both orderings yield the same derivatives at coincident times (Lemma~\ref{lem:sm-mpo-resummation}).

\textit{Truncation error bound for $G_W$.}---For fixed insertion counts, let $\mathcal Q_i=\mathcal P_i$ if $k_i\le K$ and $\mathcal Q_i=0$ otherwise. Equation~\eqref{eq:GW-main} then applies $\prod_i\mathcal Q_i$ to the integrand in Eq.~\eqref{eq:dyson-boundarywise}. Expanding each $\mathcal Q_i=I+(\mathcal Q_i-I)$ gives the exact integrand plus one term for each nonempty set $S$ of boundaries at which we select $\mathcal Q_i-I$.

For example, take $S=\{1\}$ in Fig.~\ref{fig:GW-construction}(a) and fix the two $V_1$ insertion times shown in Fig.~\ref{fig:GW-construction}(b). These divide $[0,\beta]$ into three propagation intervals. Within each interval of length $\tau$, summing over all $V_2$ histories gives precisely the Dyson expansion of $e^{-\tau(H_0+V_2)}$ about $H_0$. In general, summing over all histories outside $S$ restores propagation under $B_S=H_0+\sum_{j\notin S}V_j$. By spatial separation, each restored coupling commutes with $\operatorname{ad}_{H_0}^a(V_i)$ for $i\in S$ and $a\le R+1$. Induction then gives $\operatorname{ad}_{B_S}^a(V_i)=\operatorname{ad}_{H_0}^a(V_i)$ through these orders, so resummation remains valid after differentiation (Lemma~\ref{lem:sm-mpo-resummation}).

For $i\in S$, $\mathcal Q_i-I$ vanishes if $k_i=0$ and equals $-I$ if $k_i>K$. For $1\le k_i\le K$, it equals $-(I-\mathcal P_i)$, where $I-\mathcal P_i$ gives the Taylor remainder. Set $s=R+1$. Applying the integral remainder formula at two boundaries yields mixed derivatives of total order $s$ in each list of insertion times. Each additional remainder contributes $s$ derivatives only at its own boundary. Since the integration weight $s(1-u)^{s-1}$ integrates to one over $u\in[0,1]$, it suffices to bound these mixed derivatives uniformly in the insertion times.

We bound the mixed derivatives by treating the differentiated insertions and the propagators separately. The support of $O=\operatorname{ad}_{B_S}^a(V_i)$ spans at most $2a+2$ effective sites. Only terms overlapping its support contribute to $[B_S,O]$, so $\|[B_S,O]\|\le C(a+1)\|O\|$, where $C$ depends only on $r$. Iterating this gives $\|\operatorname{ad}_{B_S}^a(V_i)\|\le\|V_i\|C^a a!$. The resulting factorials cancel the multiindex factorials in the Taylor remainder. There are $\binom{k_i+s-1}{s}$ ways to distribute $s$ derivatives among $k_i$ insertion times, each within $h/2$ of its bin center. Thus, each Taylor remainder contributes a factor $\binom{k_i+s-1}{s}(Ch/2)^s$ to the bound.

For a propagation interval of length $\tau$, set $p_\tau=\beta/\tau$ with $p_0=\infty$. Then $\|e^{-\tau B_S}\|_{p_\tau}=Z_{B_S}^{\tau/\beta}$, where $Z_{B_S}=\tr(e^{-\beta B_S})$. Since the durations sum to $\beta$, the propagators together contribute $Z_{B_S}$ in H\"older's inequality. Let $x_i=\beta\|V_i\|$. Interpolating between $B_S$ and $H_{\theta,W}$ gives $Z_{B_S}/Z_W\le\prod_{i\in S}e^{x_i}$.

Combining the simplex volume $\beta^{k_i}/k_i!$ with the insertion norms and the partition-function ratio gives a weight $e^{x_i}x_i^{k_i}/k_i!$ for each $i\in S$. Including the Taylor factor for $1\le k_i\le K$ and summing over $k_i\ge1$ gives the individual boundary error bound
\begin{align}
e_i=e^{x_i}\left[\sum_{k>K}\frac{x_i^k}{k!}+\left(\frac{Ch}{2}\right)^s\sum_{k=1}^{K}\binom{k+s-1}{s}\frac{x_i^k}{k!}\right].
\label{eq:individual-boundary-error}
\end{align}
Since the bound factorizes over boundaries, the relative trace norm of the contribution from $S$ is at most $\prod_{i\in S}e_i$. Summing over all nonempty $S$ yields (Lemma~\ref{lem:sm-mpo-error})
\begin{align}
\frac{\|G_W-e^{-\beta H_{\theta,W}}\|_1}{Z_W}\le\prod_i(1+e_i)-1\le e^E-1,
\label{eq:boundary-error-product}
\end{align}
where $E=\sum_i e_i$. For $E\le1$, $e^E-1\le(e-1)E$. Using $\binom{k_i+s-1}{s}\le 2^{k_i+s}$ bounds the Taylor contribution by $e^{3x_i}(Ch)^s$. For $c>0$, multiplying each term with $k_i>K$ by $e^{c(k_i-K-1)}\ge1$ bounds the Dyson tail by $e^{(1+e^c)x_i-c(K+1)}$. Choosing $M=\lceil Ce^c\beta\rceil$ gives $Ch\le e^{-c}$. Since $x_i=\mathcal O(\beta)$, summing over at most $w$ boundaries yields Eq.~\eqref{eq:trunc-bound-gw}.

%%%%%%%%%%%%%%%%%%%%%%%%%%%%%%%%%%%%%%%%%%%%%%%%%%%%%%%%%%%%%%%%%%%%%%%%%%%%%%%
% -------------  SUPPLEMENTAL MATERIAL  -------------
%%%%%%%%%%%%%%%%%%%%%%%%%%%%%%%%%%%%%%%%%%%%%%%%%%%%%%%%%%%%%%%%%%%%%%%%%%%%%%%

\clearpage
\onecolumngrid
\pagenumbering{arabic}

\begin{center}
\textbf{\large Supplemental Material}
\end{center}

\setcounter{section}{0}
\renewcommand{\thesection}{S\arabic{section}}

\setcounter{subsection}{0}
\renewcommand{\thesubsection}{\thesection.\arabic{subsection}}
\makeatletter
\renewcommand{\p@subsection}{}
\renewcommand{\p@subsubsection}{\thesubsection.}
\makeatother

\setcounter{table}{0}
\renewcommand{\thetable}{S\arabic{table}}

\setcounter{figure}{0}
\renewcommand{\thefigure}{S\arabic{figure}}

\setcounter{equation}{0}
\renewcommand{\theequation}{S\arabic{equation}}

\setcounter{secnumdepth}{3}

\setcounter{theorem}{0}
\renewcommand{\thetheorem}{S\arabic{theorem}}

\setcounter{definition}{0}
\renewcommand{\thedefinition}{S\arabic{definition}}

\setcounter{corollary}{0}
\renewcommand{\thecorollary}{S\arabic{corollary}}

\addtocontents{toc}{\string\tocdepth@restore}
\tableofcontents

\section{Preliminaries}
\subsection{Notation and Hamiltonian model}

For a vector $x\in\mathbb R^m$, we let $\|x\|_{\ell_2}=(\sum_a|x_a|^2)^{1/2}$ and $\|x\|_{\ell_\infty}=\max_a|x_a|$. For a matrix $M\in\mathbb R^{m\times m}$, the induced norms are
\begin{align}
\|M\|_{\ell_p\to\ell_p} := \sup_{\|x\|_{\ell_p}=1}\|Mx\|_{\ell_p},
\qquad p\in\{2,\infty\}.
\end{align}
For an operator $A$, $\|A\|$ denotes its operator norm and $\|A\|_1=\tr\sqrt{A^\dagger A}$ its trace norm.

We consider Hamiltonians on a chain of $n$ qubits of the form
\begin{align}
H_\theta=\sum_{a=1}^m\theta_aP_a,
\qquad \theta\in\Theta=[-1,1]^m,
\end{align}
where the $P_a$ are distinct nonidentity Pauli strings, each supported within an interval of at most $r=\mathcal O(1)$ consecutive sites. In particular, $m=\mathcal O(n)$. At inverse temperature $\beta>0$, we define
\begin{align}
\rho_\theta=\frac{e^{-\beta H_\theta}}{Z(\theta)}, \qquad Z(\theta)=\tr(e^{-\beta H_\theta}),
\end{align}
and let $\mu_a(\theta)=\tr(\rho_\theta P_a)$. The true parameter vector is denoted by $\theta^\star$.

For nonempty sets of sites $X,Y$, let $d(X,Y)=\min_{x\in X,y\in Y}|x-y|$, and abbreviate $d(a,b)=d(\operatorname{supp}(P_a),\operatorname{supp}(P_b))$. Unless stated otherwise, constants $c,C>0$ depend only on $r=\mathcal{O}(1)$ and may change between occurrences. Throughout the paper, we denote $b:= \max\{1,\beta\}$.

\subsection{Clustering theorem in 1D systems}

We frequently use the following clustering theorem, which bounds correlations between observables on separated intervals in 1D Gibbs states.

\begin{theorem}[1D clustering theorem~{\cite[Theorem~1]{kimura2025clustering}}]
\label{lem:sm-clustering}
For 1D finite-range Hamiltonians, there exist constants $C,\xi_\beta\le e^{\mathcal O(\beta)}$, independent of $n$ and $\theta$, such that for observables $A_X,B_Y$ supported on disjoint intervals,
\begin{align}
\left|\tr(\rho_\theta A_XB_Y) - \tr(\rho_\theta A_X)\tr(\rho_\theta B_Y) \right|\le C\|A_X\|\|B_Y\|
e^{-\sqrt{d(X,Y)/\xi_\beta}}.
\label{eq:sm-clustering}
\end{align}
\end{theorem}

\begin{figure}[t!]
\centering
\begingroup%
\definecolor{RoadTeal}{HTML}{557C87}%
\definecolor{RoadTealLight}{HTML}{F2F6F7}%
\definecolor{RoadOchre}{HTML}{9A6542}%
\definecolor{RoadOchreLight}{HTML}{FBF5EF}%
\definecolor{RoadGray}{HTML}{666666}%
\resizebox{0.98\linewidth}{!}{%
\begin{tikzpicture}[
  x=1cm,y=1cm,
  font=\small,
  >=Latex,
  box/.style={draw=RoadGray,fill=white,rounded corners=2pt,
    line width=.45pt,align=center,text=black,
    text width=3.52cm,inner xsep=2mm,inner ysep=2mm,
    minimum height=1.46cm},
  teal/.style={box,draw=RoadTeal,fill=RoadTealLight},
  ochre/.style={box,draw=RoadOchre,fill=RoadOchreLight},
  head/.style={font=\small\bfseries,text=black},
  note/.style={font=\footnotesize,text=black,align=center},
  flow/.style={-{Latex[length=1.8mm,width=1.25mm]},
    draw=RoadGray,line width=.65pt,rounded corners=2pt},
  sample/.style={flow,draw=RoadTeal},
  compute/.style={flow,draw=RoadOchre},
  plusnode/.style={circle,draw=RoadGray,fill=white,inner sep=0pt,
    minimum size=4.6mm,font=\normalsize,text=black,line width=.45pt}
]
% ---- Thermal response and learning (upper branch) -------------------
\node[teal] (cluster) at (0,-1.20) {
  \textbf{1D Gibbs clustering}\\[2pt]
  {\footnotesize (Thm.~\ref{lem:sm-clustering})}
};
\node[teal,minimum height=2.95cm] (hessian) at (4.43,-1.20) {
  \textbf{Hessian control}\\[4pt]
  Spectral lower bound\\[-1pt]
  {\footnotesize (Lem.~\ref{lem:sm-variance-lb}, Thm.~\ref{thm:sm-hessian-lb})}\\[2pt]
  $\nabla^2\mathcal L\succeq\beta^2\gamma_\beta I$\\[5pt]
  Spatial summability\\[-1pt]
  {\footnotesize (Thm.~\ref{thm:sm-hessian-locality})}\\[2pt]
  $\gamma_\beta^{-1},M_\beta\le e^{\mathcal O(\beta)}$
};
\node[teal,minimum height=1.55cm] (stable) at (8.86,0) {
  \textbf{Parameter stability}\\[2pt]
  {\footnotesize Thm.~\ref{thm:parameter-stability} (Lem.~\ref{lem:sm-weighted-inverse})}\\[3pt]
  $\|\Delta\theta\|_\infty\le
    \dfrac{e^{\mathcal O(\beta)}}{\beta}\|\Delta\mu\|_\infty$
};
\node[teal,minimum height=1.55cm] (gd) at (8.86,-2.40) {
  %\textbf{Inexact projected}\\[-1pt]
  \textbf{Gradient descent}\\[2pt]
  {\footnotesize (Prop.~\ref{prop:sm-gd-learning}, Lem.~\ref{lem:sm-inexact-gd})}\\[3pt]
  $N_{\rm GD}=e^{\mathcal O(\beta)}\mathcal O\!\left(\log\tfrac n\varepsilon\right)$
};

% ---- Main theorem: one auto-sized box, with separate entry points -----
\node[teal,minimum height=4.55cm,inner ysep=2.2mm]
  (learn) at (13.29,-1.25) {
  \textbf{Hamiltonian learning}\\[1pt]
  {\footnotesize Theorem~\ref{thm:main}}\\[6pt]
  \textbf{Sample complexity}\\[2pt]
  $\displaystyle N=\mathcal O\!\left(
    \frac{e^{\mathcal O(\beta)}}{\beta^2\varepsilon^2}
    \log\frac{n}{\delta}\right)$\\[5pt]
  {\color{RoadTeal!45}\rule{3.04cm}{.4pt}}\\[4pt]
  \textbf{Time complexity}\\[2pt]
  $T=\mathcal O(nN)+N_{\rm GD}T_{\rm exp}$\\[2pt]
  $\displaystyle\phantom{T}=\mathcal O\!\left(
    \frac{ne^{\mathcal O(\beta)}}{\beta^2\varepsilon^2}
    \log\frac{n}{\delta}\right)$
};
\coordinate (timelevel) at (0,-2.63);
\coordinate (timeentry) at (learn.west |- timelevel);

% ---- Constructive Gibbs algorithm (lower branch) --------------------
\node[ochre,minimum height=2.70cm] (dyson) at (0,-5.86) {
  \textbf{Dyson--Taylor}\\[-1pt]
  \textbf{expansion}\\[2pt]
  {\footnotesize (Def.~\ref{def:sm-mpo-finite})}\\[3pt]
  Finite Dyson truncation of Gibbs operator
};
\node[ochre,minimum height=2.70cm] (mpo) at (4.43,-5.86) {
  \textbf{MPO approximation}\\[2pt]
  {\footnotesize (Lem.~\ref{lem:sm-mpo-error}, Prop.~\ref{prop:sm-mpo-representation})}\\[3pt]
  Truncation error bound, \\
  MPO representation of local Gibbs operator
};
\node[ochre,minimum height=2.70cm] (local) at (8.86,-5.86) {
  \textbf{Local Gibbs\\expectations}\\[2pt]
  {\footnotesize Thm.~\ref{thm:local-expectations} (Lem.~\ref{lem:sm-mpo-windows})}\\[3pt]
  $T_{\rm exp}=\mathcal O(ne^{\mathcal O(\beta)}\zeta^{-p})$\\[-1pt]
  {\footnotesize for any fixed $p>0$}
};
\node[ochre,minimum height=2.70cm] (global) at (13.29,-5.86) {
  \textbf{Global Gibbs-state\\MPO}\\[2pt]
  {\footnotesize Thm.~\ref{thm:full-gibbs} (Lem.~\ref{lem:sm-mpo-error-hs})}\\[3pt]
  $e^{\mathcal O(\beta)}\operatorname{poly}(n,1/\varepsilon)$
};

% ---- Dependencies ---------------------------------------------------
\draw[sample] (cluster.east) -- (hessian.west);
\coordinate (fork) at ($(hessian.east)!.5!(stable.west |- hessian.east)$);
\draw[draw=RoadTeal,line width=.65pt] (hessian.east) -- (fork);
\fill[RoadTeal] (fork) circle (1pt);
\draw[sample] (fork) |- (stable.west);
\draw[sample] (fork) |- (gd.west);
\draw[sample] (stable.east) -- (learn.west |- stable.east);

\draw[compute] (dyson.east) -- (mpo.west);
\draw[compute] (mpo.east) -- (local.west);
% Spatial BKM decay also controls the local-window approximation.
\coordinate (bkmbend) at (4.43,-3.78);
\coordinate (bkmentry) at ([xshift=-13mm]local.north);
\draw[flow] (hessian.south) -- (bkmbend) -| (bkmentry);
%\node[note,fill=white,inner sep=1.3pt,anchor=south] at (6.0,-3.78) {BKM locality};

% Global Gibbs result follows directly from the MPO construction.
\coordinate (hslevel) at (0,-7.83);
\draw[compute] (mpo.south) -- (mpo.south |- hslevel) -| (global.south);
%\node[note,fill=white,inner sep=2pt] at (8.86,-7.83) {Schatten-2 extension at $\beta/2$};

% ---- Merge for time complexity --------------------------------------
% Place the junction inside the free space between the two input boxes.
\coordinate (gapmid) at ($(gd.south)!.5!(local.north)$);
\node[plusnode] (plus) at ([xshift=15mm]gapmid) {$+$};

% Enter the upper-left and lower-left of the circle on separate tracks.
% Green: down -> right. Ochre: up -> right.
\draw[sample] (gd.south) |- (plus.135);
\draw[compute] (local.north) |- (plus.225);

% Exit the circle to the right, rise through the inter-column gap,
% then turn right into the actual Time complexity portion of the box.
\coordinate (timebend) at ($(gd.east)!.5!(learn.west |- gd.east)$);
\draw[flow] (plus.east) -- (timebend |- plus.east)
  -- (timebend |- timeentry) -- (timeentry);
\end{tikzpicture}%
}
\endgroup
\caption{Proof structure of the main results.}
\label{fig:sm-proof-roadmap}
\end{figure}
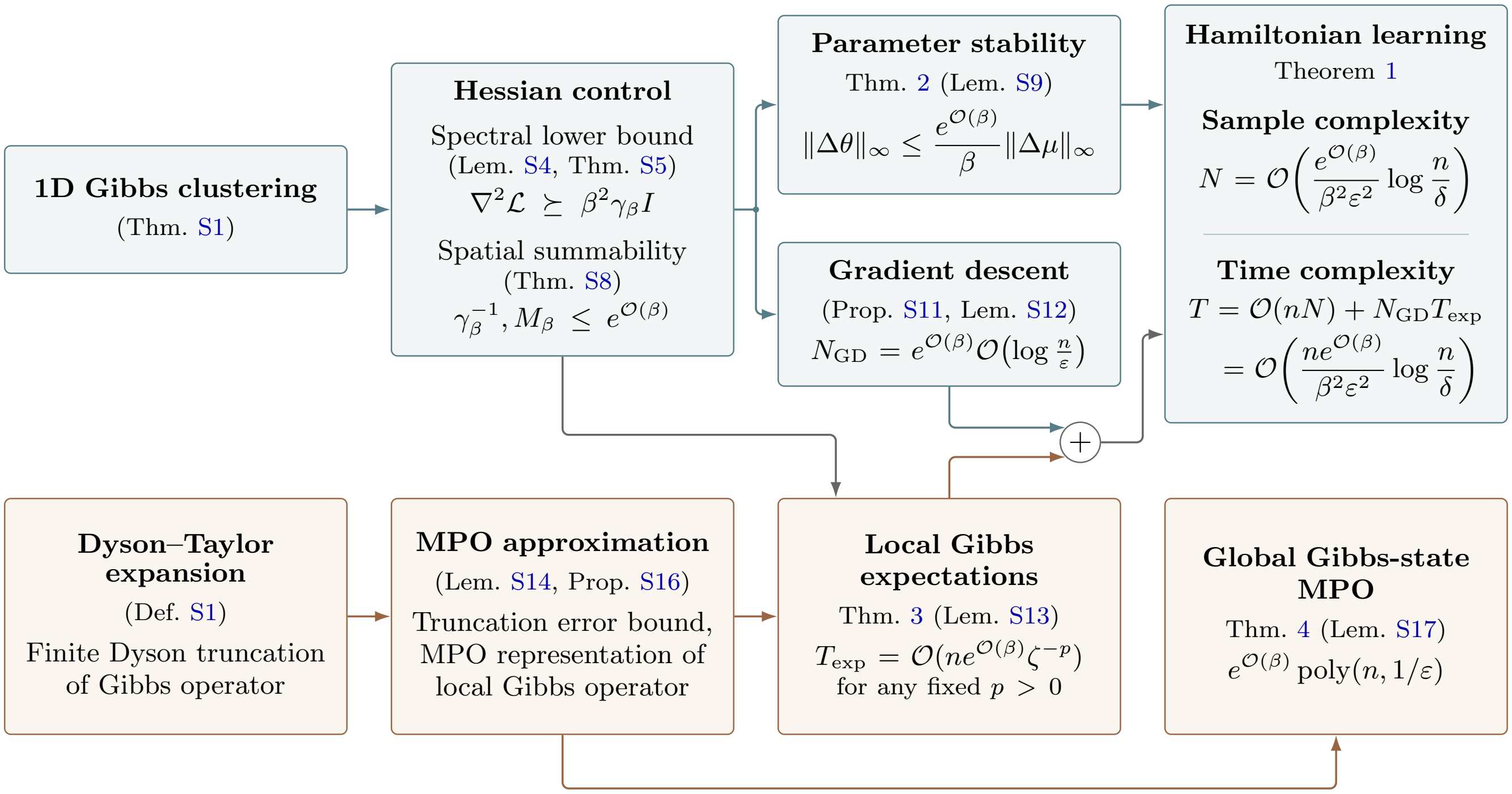

\subsection{Overview of the proofs}
\label{sec:sm-overview}

Figure~\ref{fig:sm-proof-roadmap} summarizes the overall structure of the proofs of our main results. In Sec.~\ref{sec:sm-sample}, we establish parameter stability (Theorem~\ref{thm:parameter-stability}) by exploiting the spectral and spatial properties of the Hessian, yielding the optimal sample complexity. In Sec.~\ref{sec:sm-time}, we combine the stability of inexact gradient descent with an efficient classical algorithm for computing local Gibbs expectations (Theorem~\ref{thm:local-expectations}), yielding the optimal time complexity in Theorem~\ref{thm:main}. Finally, in Sec.~\ref{sec:sm-full-gibbs-proof}, we extend the MPO construction to obtain an efficient classical algorithm for constructing global Gibbs states (Theorem~\ref{thm:full-gibbs}).

\section{Optimal sample complexity}
\label{sec:sm-sample}

Here we prove Theorem~\ref{thm:parameter-stability} by combining the spectral lower bound $\nabla^2\mathcal L(\theta)\succeq\beta^2\gamma_\beta I$ in Eq.~\eqref{eq:hessian-lb} with the spatial moment bound $\sup_a\sum_b(1+d(a,b)) |[\nabla^2\mathcal L(\theta)]_{ab}|\le\beta^2M_\beta$ in Eq.~\eqref{eq:spatial-moment-ub}, where $\gamma_\beta^{-1},M_\beta\le Ce^{C\beta}$. Both estimates extend to the averaged Hessian. A quantitative inverse-matrix bound, together with the first-order optimality condition for the constrained minimizer, then yields the desired result. 

\subsection{Lower bound on $\nabla^2\mathcal L(\theta)$}
\label{sec:sm-hessian-lb}

We first prove Eq.~\eqref{eq:hessian-lb} with $\gamma_\beta\ge c e^{-C\beta}$, uniformly in $n$ and $\theta$. %Throughout, the Pauli strings $P_a$ are distinct and the parameter domain is $\Theta=[-1,1]^m$. All constants below depend only on the interaction range $r$.
For Hermitian operators $A,B$, let $\widetilde A=A-\tr(\rho_\theta A)I$ and define the Bogoliubov-Kubo-Mori (BKM) covariance~\cite{kubo1957statistical} by
\begin{align}
\mathcal B_\theta(A,B) := \int_0^1 \tr\left(\rho_\theta^{1-s}\widetilde A \rho_\theta^s\widetilde B\right) ds.
\label{eq:sm-bkm}
\end{align}
When $A$ and $B$ commute with $\rho_\theta$, it reduces to the ordinary covariance, $\mathcal B_\theta(A,B) = \tr(\rho_\theta AB) - \tr(\rho_\theta A)\tr(\rho_\theta B)$.

For $v\in\mathbb R^m$, let $W_v=\sum_a v_aP_a$ and $V_\theta(v)=\tr(\rho_\theta\widetilde W_v^2)$. As derived in the End Matter, the Hessian then satisfies
\begin{align}
[\nabla^2\mathcal L(\theta)]_{ab} = \beta^2\mathcal B_\theta(P_a,P_b).
\end{align}
The corresponding identity follows immediately by bilinearity
\begin{align}
v^\top\nabla^2\mathcal L(\theta)v=\beta^2\mathcal B_\theta(W_v,W_v).
\end{align}

Hence, Eq.~\eqref{eq:hessian-lb} is equivalent to $\mathcal B_\theta(W_v,W_v) \ge \gamma_\beta\|v\|_{\ell_2}^2$ for every $v\in\mathbb R^m$. We first invoke the existing result that lower bounds the BKM covariance in terms of the ordinary variance and a double-commutator expectation. 

\begin{lemma}[Falk-Bruch inequality~{\cite{falk1969susceptibility}}]
\label{lem:sm-falk-bruch}
For Hermitian $W$, let $V=\tr(\rho_\theta\widetilde W^2)$ and $D=\tr(\rho_\theta[W,[H_\theta,W]])$. Then $D\ge0$ and, if $V>0$,
\begin{align}
\mathcal B_\theta(W,W) \ge V f \left(\frac{\beta D}{4V}\right),
\label{eq:sm-falk-bruch}
\end{align}
where $f:[0,\infty)\to(0,1]$ is the decreasing function determined by $f(u\tanh u)=\tanh(u)/u$ for $u>0$, with $f(0)=1$. It satisfies $f(x)\ge(1+x)^{-1}$. If $V=0$, both $\mathcal B_\theta(W,W)$ and $D$ vanish.
\end{lemma}

We therefore need a lower bound on $V_\theta(v)$ and an upper bound on $D$. We begin with the variance.

\begin{proposition}[Local second-moment bound~{\cite[Corollary~2.14]{bakshi2024learning}}]
\label{prop:sm-local-second-moment}
Let $K$ be a local Pauli Hamiltonian with coefficients bounded in absolute value by one, and let $A=\sum_a u_aR_a$, with $u_a\in\mathbb R$, be a sum of distinct nonidentity local Pauli strings. Suppose both sums have bounded locality and support-intersection degree. For $\sigma_\beta=e^{-\beta K}/\tr(e^{-\beta K})$,
\begin{align}
\tr(\sigma_\beta A^2) \ge c_0e^{-c_1\beta}\max_a|u_a|^2,
\label{eq:sm-local-second-moment}
\end{align}
where $c_0,c_1>0$ depend only on the locality and overlap bounds.
\end{proposition}

\begin{lemma}[Lower bound on $V_\theta(v)$]
\label{lem:sm-variance-lb}
There exists $\ell_\beta\ge c e^{-C\beta}$, independent of $n$ and $\theta$, such that $V_\theta(v)\ge\ell_\beta\|v\|_{\ell_2}^2$ for every $v\in\mathbb R^m$.
\end{lemma}

\begin{figure}[t!]
    \centering
    \includegraphics[width=0.8\linewidth]{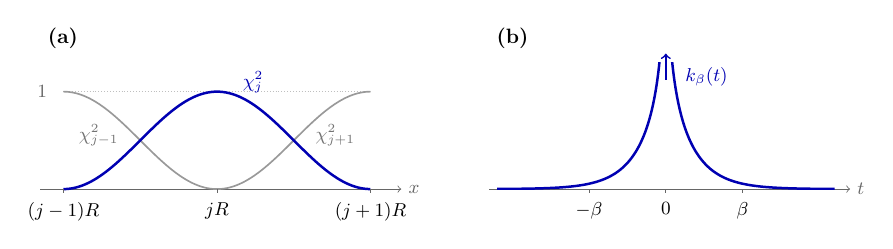}
    \caption{(a) Squared localization windows $\chi^2_j(x)$ defined in Eq.~\eqref{eq:sm-chi}. (b) Kernel $k_\beta(t)$ appearing in the real-time representation of the BKM covariance, Eq.~\eqref{eq:sm-bkm-real-time}.}
    \label{fig:sm-localization}
\end{figure}

\begin{proof}
Apply Proposition~\ref{prop:sm-local-second-moment} to $K=H_\theta\otimes I+I\otimes H_\theta$ and $A=W_v\otimes I-I\otimes W_v$. The Gibbs state of $K$ is $\rho_\theta\otimes\rho_\theta$, and the locality and overlap bounds are preserved. Thus, for some $a_\beta\in(0,1]$ with $a_\beta\ge c e^{-C\beta}$,
\begin{align}
2V_\theta(v) = \tr\left[(\rho_\theta\otimes\rho_\theta)A^2\right] \ge 2a_\beta\|v\|_{\ell_\infty}^2.
\label{eq:sm-variance-coeff}
\end{align}

A direct norm conversion $\|v\|_{\ell_2}\le\sqrt{m}\|v\|_{\ell_\infty}$ would introduce an unwanted system-size dependence in the lower bound. We avoid this loss by exploiting the spatial locality of thermal correlations. The idea is to decompose $v$ into overlapping windows of size $\mathcal O(R)$ and apply Eq.~\eqref{eq:sm-variance-coeff} to each window. Since each window contains only $\mathcal O(R)$ coefficients, the local $\ell_\infty$ bound can be converted into an $\ell_2$ bound with a loss independent of $n$. Theorem~\ref{lem:sm-clustering} ensures that the error introduced by this decomposition decays as $R^{-2}$, faster than the $R^{-1}$ scaling of the resulting lower bound. Choosing $R$ appropriately then yields a uniform lower bound on $V_\theta(v)$.

To make this precise, let $x_a=\min\operatorname{supp}(P_a)$ and choose $\nu=\mathcal O(1)$, depending only on $r$, such that $\max_x\#\{a:x_a=x\}\le\nu$. Define the real symmetric covariance matrix $\Sigma_{ab}(\theta) =\tfrac12\tr(\rho_\theta\{\widetilde P_a,\widetilde P_b\})$, so that $V_\theta(v)=v^\top\Sigma(\theta)v$. By Cauchy-Schwarz, $|\Sigma_{ab}(\theta)|\le1$. For $|x_a-x_b|\ge2r$, the clustering bound in Theorem~\ref{lem:sm-clustering} gives $|\Sigma_{ab}(\theta)| \le C e^{-c\sqrt{|x_a-x_b|/\xi_\beta}}$. Since at most $2\nu$ terms occur at each positive anchor distance, we may choose $S_\beta$, independent of $n$, such that
\begin{align}
\sup_{\theta\in\Theta}\sup_a \sum_b|\Sigma_{ab}(\theta)||x_a-x_b|^2 \le S_\beta \le C\left(1+\sum_{k\ge1}k^2e^{-c\sqrt{k/\xi_\beta}}
\right)\le C(1+\xi_\beta^3) \le C e^{C\beta}.
\label{eq:sm-covariance-moment}
\end{align}

Now fix an integer $R\ge1$ and define [Fig.~\ref{fig:sm-localization}(a)]
\begin{align}
\label{eq:sm-chi}
\chi_j(x) = \begin{cases}
\displaystyle \cos\left[\frac{\pi(x-jR)}{2R}\right],
& |x-jR|\le R,\\
0, & \text{otherwise},
\end{cases}
\qquad j\in\mathbb Z.
\end{align}
These windows satisfy $\sum_j\chi_j(x)^2=1$. 
Moreover, assuming $x\ge y$ without loss of generality,
\begin{align}
\sum_j[\chi_j(x)-\chi_j(y)]^2
&= \sum_j\left[\int_y^x\chi_j'(t)\,dt\right]^2 \nonumber\\
&\le |x-y|\int_y^x\sum_j|\chi_j'(t)|^2\,dt
&& \text{(Cauchy--Schwarz)} \nonumber\\
&= \frac{\pi^2|x-y|^2}{4R^2},
&& \text{($\|(\chi_j'(t))_j\|_{\ell_2}=\pi/(2R)$ a.e.)}
\label{eq:sm-chi-diff}
\end{align}

Set $v_a^{(j)}=\chi_j(x_a)v_a$. Each $v^{(j)}$ has at most $\nu(2R+1)\le3\nu R$ nonzero entries, and Eq.~\eqref{eq:sm-variance-coeff} gives
\begin{align}
\sum_jV_\theta(v^{(j)}) \ge a_\beta\sum_j\|v^{(j)}\|_{\ell_\infty}^2
\ge\frac{a_\beta}{3\nu R} \sum_j\|v^{(j)}\|_{\ell_2}^2 = \frac{a_\beta}{3\nu R}\|v\|_{\ell_2}^2. 
\end{align}
Here the second inequality follows by bounding each of the at most $3\nu R$ nonzero squared entries of $v^{(j)}$ by $\|v^{(j)}\|_{\ell_\infty}^2$. The final equality uses $\sum_j\chi_j(x_a)^2=1$. Then, the error between this localized variance and the actual variance is
\begin{align}
\left|V_\theta(v) - \sum_jV_\theta(v^{(j)})\right|
&=\frac12\left| \sum_{a,b}\Sigma_{ab}(\theta)v_av_b
\sum_j[\chi_j(x_a)-\chi_j(x_b)]^2 \right| \nonumber\\
&\le\frac{\pi^2}{8R^2} \sum_{a,b} |\Sigma_{ab}(\theta)| |v_av_b| |x_a-x_b|^2
&& \text{(Eq.~\eqref{eq:sm-chi-diff})} \nonumber\\
&\le\frac{\pi^2S_\beta}{8R^2}\|v\|_{\ell_2}^2,
&& \text{(Symmetry and $2|v_av_b|\le v_a^2+v_b^2$)}
\label{eq:sm-variance-localization}
\end{align} 
Choosing $R=\max\{1,\lceil3\pi^2\nu S_\beta/(4a_\beta)\rceil\}$ yields
\begin{align}
V_\theta(v) \ge \left( \frac{a_\beta}{3\nu R} -\frac{\pi^2S_\beta}{8R^2} \right)\|v\|_{\ell_2}^2 \ge\frac{a_\beta}{6\nu R}\|v\|_{\ell_2}^2.
\end{align}
Hence $\ell_\beta=a_\beta/(6\nu R)\ge c e^{-C\beta}$,
since $R\le C e^{C\beta}$.
\end{proof}

We now prove the lower bound on the Hessian.

\begin{theorem}[Lower bound on $\nabla^2\mathcal{L}(\theta)$]
\label{thm:sm-hessian-lb}
For every $\theta\in\Theta$ and $\beta>0$,
$\nabla^2\mathcal L(\theta)\succeq\beta^2\gamma_\beta I$,
where $\gamma_\beta\ge c e^{-C\beta}$ is independent of
$n$ and $\theta$.
\end{theorem}

\begin{proof}
Let $\mathcal N(a)= \{b:\operatorname{supp}(P_a)\cap \operatorname{supp}(P_b)\ne\varnothing\}$ and choose $q=\mathcal O(1)$, depending only on $r$, such that $\max_a|\mathcal N(a)|\le q$. In the expansion of $[W_v,[H_\theta,W_v]]$, a nonzero term $v_b\theta_cv_a[P_b,[P_c,P_a]]$ requires $c\in\mathcal N(a)$ and $b\in\mathcal N(a)\cup\mathcal N(c)$. Denote this set of triples by $\mathcal T$. For fixed $a$, and likewise for fixed $b$, there are at most $2q^2$ such triples. Using $|\theta_c|\le1$ and $\|[P_b,[P_c,P_a]]\|\le4$, we obtain
\begin{align}
0\le D_\theta(v)
&:=\tr\left(\rho_\theta[W_v,[H_\theta,W_v]]\right)
\le\|[W_v,[H_\theta,W_v]]\|
\nonumber\\
&\le4\sum_{(a,b,c)\in\mathcal T}|v_av_b|
\le2\sum_{(a,b,c)\in\mathcal T}(v_a^2+v_b^2)
\nonumber\\
&\le8q^2\|v\|_{\ell_2}^2 =D_0\|v\|_{\ell_2}^2,
\end{align}
with $D_0=8q^2$. For $v\ne0$, we have
\begin{align}
v^\top\nabla^2\mathcal L(\theta)v
&=\beta^2\mathcal B_\theta(W_v,W_v) \nonumber\\
&\ge\beta^2 V_\theta(v)
f\left(\frac{\beta D_\theta(v)}{4V_\theta(v)}\right)
&& \text{(Lemma~\ref{lem:sm-falk-bruch})} \nonumber\\
&\ge\beta^2\ell_\beta
f\left(\frac{\beta D_0}{4\ell_\beta}\right)
\|v\|_{\ell_2}^2.
&& \text{(Lemma~\ref{lem:sm-variance-lb} and monotonicity of $f$)}
\end{align}
Using $f(x)\ge(1+x)^{-1}$ and $\ell_\beta\le1$, we may take
\begin{align}
\gamma_\beta=\ell_\beta f\left(\frac{\beta D_0}{4\ell_\beta}\right)
\ge\frac{\ell_\beta^2}{\ell_\beta+\beta D_0/4}
\ge\frac{c^2e^{-2C\beta}}{b(1+D_0/4)}
\ge c'e^{-C'\beta}.
\label{eq:sm-gamma}
\end{align}
which proves the claim.
\end{proof}

\subsection{Spatial locality of $\nabla^2\mathcal L(\theta)$}
\label{sec:sm-hessian-locality}

Here we prove the spatial moment bound Eq.~\eqref{eq:spatial-moment-ub} by combining Gibbs clustering with a real-time representation of the BKM covariance. Denote $\operatorname{Cov}_\theta(A,B) =\tr(\rho_\theta AB)-\tr(\rho_\theta A)\tr(\rho_\theta B)$.

\begin{lemma}[Real-time representation of the BKM covariance~{\cite[Proposition~20 and Appendix~B]{anshu2021sampleefficient}}]
\label{lem:sm-bkm-real-time}
For Hermitian $A,B$, let $B(t)=e^{-itH_\theta}Be^{itH_\theta}$. Then
\begin{align}
\mathcal B_\theta(A,B) =\int_{\mathbb R}k_\beta(t) \operatorname{Re}\operatorname{Cov}_\theta(A,B(t))\,dt, \qquad k_\beta(t)=\frac{2}{\pi\beta}\log\coth\left(\frac{\pi|t|}{2\beta}\right).
\label{eq:sm-bkm-real-time}
\end{align}
%where $k_\beta(t)=\frac{2}{\pi\beta}\log\coth\bigl(\frac{\pi|t|}{2\beta}\bigr)$ for $t\ne0$.
This even, nonnegative kernel [Fig.~\ref{fig:sm-localization}(b)] satisfies $\int_{\mathbb R}k_\beta(t)\,dt=1$. Its tail obeys $\int_{|t|>T}k_\beta(t)\,dt\le e^{-\pi T/\beta}$ for every $T\ge0$.
\end{lemma}

Indeed, $k_\beta(t)=\frac{4}{\pi\beta} \sum_{j=1,3,\ldots}j^{-1}e^{-j\pi|t|/\beta}$ for $t\ne0$. Termwise integration gives the kernel bounds, since $\sum_{j=1,3,\ldots}j^{-2}=\pi^2/8$.

\begin{lemma}[Local approximation from the Lieb-Robinson bound~{\cite{bravyi2006liebrobinson}}]
\label{lem:sm-real-time-locality}
Let $I_b$ be the smallest interval containing $\operatorname{supp}(P_b)$, and let $I_b^{(\ell)}=\{x:d(x,I_b)\le\ell\}$. For every $t\in\mathbb R$ and integer $\ell\ge0$, there exists a Hermitian observable $P_{b,\ell}(t)$ supported on $I_b^{(\ell)}$, with $\|P_{b,\ell}(t)\|\le1$, such that
\begin{align}
\|P_b(t)-P_{b,\ell}(t)\| \le C_{\mathrm{LR}} e^{-\mu_{\mathrm{LR}}(\ell-v_{\mathrm{LR}}|t|)}.
\label{eq:sm-real-time-locality}
\end{align}
Here $C_{\mathrm{LR}},\mu_{\mathrm{LR}},v_{\mathrm{LR}}>0$ depend only on $r$.
\end{lemma}

Combining Lemmas~\ref{lem:sm-bkm-real-time} and~\ref{lem:sm-real-time-locality} with 1D clustering in Theorem~\ref{lem:sm-clustering}, we split the real-time integral into short- and long-time contributions. At short times, Lieb-Robinson locality keeps the evolved observables approximately localized, allowing us to apply the clustering theorem. At long times, the exponential decay of the kernel suppresses the remaining contribution. Together, these estimates yield the following spatial bounds.

\begin{theorem}[Spatial summability of the Hessian]
\label{thm:sm-hessian-locality}
Let $x_a=\min\operatorname{supp}(P_a)$. Uniformly in $n$ and $\theta$,
\begin{align}
|\mathcal B_\theta(P_a,P_b)| \le C\left(e^{-c\sqrt{|x_a-x_b|/\xi_\beta}} + e^{-c|x_a-x_b|/b} \right).
\label{eq:sm-bkm-decay}
\end{align}
Consequently, there exists $M_\beta\le Ce^{C\beta}$,
independent of $n$ and $\theta$, such that
\begin{align}
\sup_a\sum_b(1+d(a,b))
\left|[\nabla^2\mathcal L(\theta)]_{ab}\right|
&\le\beta^2M_\beta.
\label{eq:sm-hessian-moment}
\end{align}
\end{theorem}

\begin{proof}
For $s:=|x_a-x_b|\ge8r$, set $\ell=\lfloor s/4\rfloor$ and $T=\ell/(2v_{\mathrm{LR}})$. Then $\ell\ge s/8$ and $d(I_a,I_b^{(\ell)})\ge s/2$. For $|t|\le T$, Lemma~\ref{lem:sm-real-time-locality} gives $\|P_b(t)-P_{b,\ell}(t)\|\le Ce^{-cs}$. Thus,
\begin{align}
|\operatorname{Cov}_\theta(P_a,P_b(t))|
&\le |\operatorname{Cov}_\theta(P_a,P_{b,\ell}(t))| + 2\|P_b(t)-P_{b,\ell}(t)\| \nonumber\\
&\le Ce^{-c\sqrt{s/\xi_\beta}}+Ce^{-cs}
&& \text{(Theorem~\ref{lem:sm-clustering} and Lemma~\ref{lem:sm-real-time-locality})}.
\label{eq:sm-cov-lieb}
\end{align}
Using $|\operatorname{Cov}_\theta(P_a,P_b(t))|\le2$, we obtain
\begin{align}
|\mathcal B_\theta(P_a,P_b)|
&\le \int_{|t|\le T}k_\beta(t)
|\operatorname{Cov}_\theta(P_a,P_b(t))|\,dt
+2\int_{|t|>T}k_\beta(t)\,dt
&& \text{(Eq.~\eqref{eq:sm-bkm-real-time} in Lemma~\ref{lem:sm-bkm-real-time})} \nonumber\\
&\le Ce^{-c\sqrt{s/\xi_\beta}}+Ce^{-cs}+2\int_{|t|>T}k_\beta(t)\,dt
&& \text{(Eq.~\eqref{eq:sm-cov-lieb})} \nonumber\\
&\le Ce^{-c\sqrt{s/\xi_\beta}}+Ce^{-cs}+2e^{-\pi T/\beta}
&& \text{(Bounds on $k_\beta(t)$ in Lemma~\ref{lem:sm-bkm-real-time})} \nonumber\\
&\le C\left(e^{-c\sqrt{s/\xi_\beta}}+e^{-cs/b}\right).
\end{align}
For $s<8r$, Eq.~\eqref{eq:sm-bkm-real-time} gives $|\mathcal B_\theta(P_a,P_b)|\le2$, so Eq.~\eqref{eq:sm-bkm-decay} follows by enlarging $C$.

Recall that at most $\nu=\mathcal O(1)$ terms have the same anchor $x_a$. Since $d(a,b)\le |x_a-x_b|$, the above equation implies
\begin{align}
\sup_a\sum_b(1+d(a,b))
\left|[\nabla^2\mathcal L(\theta)]_{ab}\right|
&\le C\beta^2\left[1+\sum_{k\ge1}(1+k)
\left(e^{-c\sqrt{k/\xi_\beta}}+e^{-ck/b}\right)\right]\nonumber\\
&\le C\beta^2\bigl[1+\xi_\beta^2+b^2\bigr]\nonumber\\
&\le C\beta^2e^{C\beta},\nonumber
\end{align}
where the second inequality follows by integral comparison. This proves Eq.~\eqref{eq:sm-hessian-moment}.
\end{proof}

\subsection{Proof of Theorem~\ref{thm:parameter-stability}}
\label{sec:sm-inverse-hessian}

Here we prove Theorem~\ref{thm:parameter-stability}. The proof relies on a bound on the inverse averaged Hessian that remains valid for its principal submatrices with nonnegative diagonal perturbations. We first establish the following weighted estimate for positive-definite matrices.

\begin{lemma}[Weighted inverse estimate]
\label{lem:sm-weighted-inverse}
Let $A=(A_{ab})_{a,b\in\mathcal I}$ be a real symmetric matrix indexed by a finite set $\mathcal I$. Associate to each index $a\in\mathcal I$ an integer position $x_a\in\mathbb Z$, and suppose that $\#\{a\in\mathcal I:x_a=x\}\le\nu$ for every $x\in\mathbb Z$. Suppose $A\succeq\alpha I$ for some $\alpha>0$ and $\sup_a\sum_b|A_{ab}| |x_a-x_b|\le M$. Then, with $R=\max\{1,2M/\alpha\}$,
\begin{align}
\|A^{-1}\|_{\ell_\infty\to\ell_\infty} \le\frac{2\sqrt{3\nu R}}{\alpha}.
\label{eq:sm-weighted-inverse}
\end{align}
\end{lemma}

\begin{proof}
Let $X=\operatorname{diag}(x_a)$ and $L=\|A\|_{\ell_2\to\ell_2}$. Setting $B=I-A/L$ and $q=1-\alpha/L<1$, we have
\begin{align}
A^{-1} = \frac1L\sum_{k=0}^\infty B^k,
\qquad
\|B\|_{\ell_2\to\ell_2}\le q.
\end{align}
Since $[X,A]_{ab}=(x_a-x_b)A_{ab}$, the spatial moment bound and symmetry of $A$ give $\|[X,A]\|_{\ell_2\to\ell_2}\le M$. Consequently,
\begin{align}
\|[X,B^k]\|_{\ell_2\to\ell_2} \le\sum_{j=0}^{k-1} \|B^j[X,B]B^{k-1-j}\|_{\ell_2\to\ell_2} \le\frac{kM}{L}q^{k-1}.
\end{align}
Summing the Neumann series yields
\begin{align}
\|[X,A^{-1}]\|_{\ell_2\to\ell_2} \le\frac{M}{L^2} \sum_{k=1}^\infty kq^{k-1} = \frac{M}{\alpha^2}.
\label{eq:sm-inverse-commutator}
\end{align}

Fix $a\in\mathcal I$ and let $u=A^{-1}e_a$. Since $(X-x_aI)e_a=0$, Eq.~\eqref{eq:sm-inverse-commutator} gives $\|u\|_{\ell_2}\le\frac1\alpha$,  $\|(X-x_aI)u\|_{\ell_2} \le\frac{M}{\alpha^2}$. Set $w_b=1+|x_b-x_a|/R$ and $D_w=\operatorname{diag}(w_b)$. Then
\begin{align}
\label{eq:Dw-bound}
\|D_wu\|_{\ell_2} &\le\frac1\alpha+\frac{M}{R\alpha^2} \le \frac2\alpha.
\end{align}
There are at most $\nu$ indices at $x_a$ and at most $2\nu$ at each positive integer distance from $x_a$. Hence,
\begin{align}
\label{eq:nu-bound}
\sum_b w_b^{-2}
\le \nu\left[1+2\sum_{k=1}^{\infty}(1+k/R)^{-2}\right]
\le \nu(1+2R)
\le 3\nu R,
\end{align}
where the sum is bounded by
$\int_0^\infty (1+x/R)^{-2}\,dx=R$, and $R\ge1$.
Since $u=A^{-1}e_a$, we obtain
\begin{align}
\sum_b |(A^{-1})_{ba}|
&= \sum_b w_b^{-1}|(D_wu)_b| \nonumber\\
&\le \sqrt{\sum_b w_b^{-2}} \cdot \|D_wu\|_{\ell_2}
&& \text{(Cauchy--Schwarz)} \nonumber\\
&\le \frac{2\sqrt{3\nu R}}{\alpha}.
&& \text{(Eqs.~\eqref{eq:Dw-bound} and \eqref{eq:nu-bound})}
\end{align}
Since $A^{-1}$ is symmetric, the same bound holds for its absolute row sums.
\end{proof}

We now prove Theorem~\ref{thm:parameter-stability} by combining the above estimate with Eqs.~\eqref{eq:hessian-lb} and~\eqref{eq:spatial-moment-ub}.

\begin{proof}[Proof of Theorem~\ref{thm:parameter-stability}]
%We first establish an inverse-matrix bound for the averaged Hessian that also accommodates the box constraints.

For any $\theta,\theta'\in\Theta$, let $A=\beta^{-2}\overline{\mathcal H}_{\theta,\theta'}$ and $\theta_t=\theta+t(\theta'-\theta)$. Since $\nabla^2\mathcal L(\theta_t)$ is real symmetric, so is $A$. Theorem~\ref{thm:sm-hessian-lb} then gives
\begin{align}
A=\beta^{-2}\int_0^1\nabla^2\mathcal L(\theta_t)\,dt \succeq\gamma_\beta I.
\end{align}
The finite-range support condition implies $|x_a-x_b|\le d(a,b)+r-1\le r(1+d(a,b))$, so Theorem~\ref{thm:sm-hessian-locality} yields
\begin{align}
\sup_a\sum_b|A_{ab}|\,|x_a-x_b| \le \frac{r}{\beta^2}\int_0^1 \sup_a\sum_b(1+d(a,b))\left|[\nabla^2\mathcal L(\theta_t)]_{ab}\right|\,dt \le rM_\beta.
\end{align}
Lemma~\ref{lem:sm-weighted-inverse} then directly gives $\|A^{-1}\|_{\ell_\infty\to\ell_\infty} \le e^{\mathcal O(\beta)}$. This bound would suffice if the minimizer satisfied $\nabla\mathcal L(\theta^{\rm opt})=0$. However, the constrained minimizer may lie on the boundary of $\Theta$, where the gradient need not vanish. To accommodate this case, we extend the inverse bound to principal submatrices with nonnegative diagonal perturbations.

Let $S\subseteq[m]$ be any nonempty index set, let $A_{SS}$ denote the corresponding principal submatrix of $A$, and let $D\succeq0$ be any diagonal matrix indexed by $S$. Since $D$ is nonnegative and diagonal,
\begin{align}
A_{SS}+D &\succeq\gamma_\beta I,\\
\sup_{a\in S}\sum_{b\in S}|(A_{SS}+D)_{ab}|\,|x_a-x_b| &\le rM_\beta.
\end{align}
Moreover, the density bound $\nu$ remains valid upon restriction to $S$. Applying Lemma~\ref{lem:sm-weighted-inverse} with $R_\beta=\max\{1,2rM_\beta/\gamma_\beta\}$ gives
\begin{align}
\|(A_{SS}+D)^{-1}\|_{\ell_\infty\to\ell_\infty} \le\frac{2\sqrt{3\nu R_\beta}}{\gamma_\beta} \le c_1e^{c_2\beta},
\end{align}
where the last inequality uses $\gamma_\beta^{-1},M_\beta\le Ce^{C\beta}$. In particular, taking $S=[m]$ and $D=0$ yields
\begin{align}
\left\|\overline{\mathcal H}_{\theta,\theta'}^{-1}\right\|_{\ell_\infty\to\ell_\infty} =\beta^{-2}\|A^{-1}\|_{\ell_\infty\to\ell_\infty} \le\frac{c_1e^{c_2\beta}}{\beta^2}.
\end{align}
Combined with Eq.~\eqref{eq:inverse-relation}, which was $\theta'-\theta = -\beta\overline{\mathcal H}^{-1}_{\theta,\theta'}(\mu(\theta')-\mu(\theta))$, this bound immediately establishes Eq.~\eqref{eq:parameter-stability} if $\theta^{\rm opt}$ lies in the interior of $\Theta$, since then $\mu(\theta^{\rm opt})=\hat\mu$. We now address the general case in which the minimizer may lie on the boundary of $\Theta$.

We now apply the above estimate to parameter reconstruction. Fix $\theta\in\Theta$ and $\hat\mu\in\mathbb R^m$, and let $\theta^{\rm opt}$ minimize $\mathcal L$ over $\Theta$. Define
\begin{align}
\Delta=\theta^{\rm opt}-\theta,\qquad e=\hat\mu-\mu(\theta),\qquad g=\nabla\mathcal L(\theta^{\rm opt}),
\end{align}
and take $A=\beta^{-2}\overline{\mathcal H}_{\theta,\theta^{\rm opt}}$. By the fundamental theorem of calculus and $\nabla\mathcal L(\theta)=\beta e$, we have
\begin{align}
g=\beta^2A\Delta+\beta e.
\end{align}

The first-order optimality condition ~\cite[Proposition~1.3]{bubeck2015convex} for $\theta^{\rm opt}$ gives $g^\top(z-\theta^{\rm opt})\ge0$ for every $z\in\Theta$. Since $\Theta$ is a box, choosing $z$ to agree with $\theta^{\rm opt}$ except at coordinate $a$, where $z_a=\theta_a$, yields $g_a\Delta_a\le0$ for every $a$.

Let $S=\{a:\Delta_a\ne0\}$. If $S=\varnothing$, the claim is immediate. Otherwise, define a diagonal matrix $D$ indexed by $S$ with entries
\begin{align}
D_{aa}=-\frac{g_a}{\beta^2\Delta_a}\ge0.
\end{align}
Restricting the gradient identity to $S$ and using $\Delta_{S^c}=0$, we obtain
\begin{align}
(A_{SS}+D)\Delta_S=-\beta^{-1}e_S.
\end{align}
Since $D\succeq0$, the inverse-matrix estimate established above applies to $A_{SS}+D$. Consequently,
\begin{align}
\|\theta^{\rm opt}-\theta\|_{\ell_\infty} &=\|\Delta_S\|_{\ell_\infty}\nonumber\\
&\le\beta^{-1}\|(A_{SS}+D)^{-1}\|_{\ell_\infty\to\ell_\infty}\|e_S\|_{\ell_\infty}\nonumber\\
&\le\frac{c_1e^{c_2\beta}}{\beta}\|\hat\mu-\mu(\theta)\|_{\ell_\infty},
\end{align}
which proves Theorem~\ref{thm:parameter-stability}.
\end{proof}

\section{Optimal time complexity}
\label{sec:sm-time}

In this section, we establish the optimal time complexity in Theorem~\ref{thm:main}. The total runtime consists of the cost of measurements and data processing, $\mathcal O(nN)$, and the cost of classical optimization. The latter depends on the number of projected gradient-descent iterations and the cost of evaluating the gradient at each iteration. We first bound the number of iterations and then develop an efficient classical algorithm for computing the local Gibbs expectations required for gradient evaluation. We show that the total optimization cost satisfies the same asymptotic upper bound as the measurement cost, yielding the optimal runtime in Theorem~\ref{thm:main}.

\subsection{Number of iterations of gradient descent}

We first recall a standard convergence guarantee for projected gradient descent. For a twice continuously differentiable function $f$ on $\Theta$, $\alpha$-strong convexity and $L$-smoothness together are equivalent to $\alpha I\preceq\nabla^2 f(\theta)\preceq LI$ for all $\theta\in\Theta$.

\begin{proposition}[Projected gradient descent~{\cite[Theorem~3.10]{bubeck2015convex}}]
\label{prop:sm-gd}
Let $f$ be $\alpha$-strongly convex and $L$-smooth on a closed convex set $\mathcal C$, and let $x^\star$ be its minimizer. Starting from $x_0\in\mathcal C$, the iterates
\begin{align}
x_{t+1} = \Pi_{\mathcal C}\left(x_t-\frac{1}{L}\nabla f(x_t)\right)
\end{align}
satisfy
\begin{align}
\|x_t-x^\star\|_{\ell_2}^2 \le e^{-\alpha t/L}\|x_0-x^\star\|_{\ell_2}^2,
\end{align}
where $\Pi_{\mathcal C}$ denotes Euclidean projection onto $\mathcal C$.
\end{proposition}

We now apply Proposition~\ref{prop:sm-gd} to  our loss function in Eq.~\eqref{eq:loss}.

\begin{proposition}[Number of iterations until convergence]
\label{prop:sm-gd-learning}
Let $\theta^{\rm opt}$ minimize $\mathcal L$ over $\Theta$. For any $\theta_0\in\Theta$ and $\varepsilon\in(0,1)$, projected gradient descent with exact gradients and step size $(\beta^2M_\beta)^{-1}$ achieves 
\begin{align}
\|\theta_{N_{\rm GD}}-\theta^{\rm opt}\|_{\ell_\infty} \le\varepsilon/2
\end{align}
within
\begin{align}
N_{\rm GD} =\mathcal O\left(\frac{M_\beta}{\gamma_\beta} \log\frac{2m}{\varepsilon} \right) =e^{\mathcal O(\beta)} \mathcal O\left(\log\frac{n}{\varepsilon}\right)
\end{align}
iterations, where $\gamma_\beta$ and $M_\beta$ are given by Theorems~\ref{thm:sm-hessian-lb} and~\ref{thm:sm-hessian-locality}.
\end{proposition}

\begin{proof}
Theorem~\ref{thm:sm-hessian-lb} gives $\nabla^2\mathcal L(\theta)\succeq\beta^2\gamma_\beta I$. Moreover, the symmetry of the Hessian and Theorem~\ref{thm:sm-hessian-locality} imply
\begin{align}
\|\nabla^2\mathcal L(\theta)\|_{\ell_2\to\ell_2}
\le\max_a\sum_b
\left|[\nabla^2\mathcal L(\theta)]_{ab}\right|
\le\beta^2M_\beta.
\end{align}
Thus $\mathcal L$ is $\beta^2\gamma_\beta$-strongly convex and $\beta^2M_\beta$-smooth on $\Theta$. Proposition~\ref{prop:sm-gd} therefore yields
\begin{align}
\|\theta_t-\theta^{\rm opt}\|_{\ell_\infty}^2 \le \|\theta_t-\theta^{\rm opt}\|_{\ell_2}^2 \le e^{-t\gamma_\beta/M_\beta} \|\theta_0-\theta^{\rm opt}\|_{\ell_2}^2 \le4me^{-t\gamma_\beta/M_\beta},
\end{align}
where the last inequality uses $\theta_0,\theta^{\rm opt}\in[-1,1]^m$. Choosing
\begin{align}
N_{\rm GD} =\left\lceil \frac{M_\beta}{\gamma_\beta} \log\frac{16m}{\varepsilon^2} \right\rceil
\end{align}
makes this bound at most $\varepsilon^2/4$. The stated iteration complexity follows from $m=\mathcal O(n)$ and $M_\beta,\gamma_\beta^{-1}\le Ce^{C\beta}$.
\end{proof}

%Each gradient evaluation requires the local expectations $\mu_a(\theta)=\tr(\rho_\theta P_a)$ for all $a\in[m]$. We now give a classical algorithm for computing these quantities and prove Theorem~\ref{thm:local-expectations}. The effect of numerical errors in the gradient evaluations is addressed separately below.

%Fix $\theta\in\Theta$ and $\zeta\in(0,1/2)$, and set $\tau=\zeta/32$ as the internal approximation tolerance.

Each gradient evaluation requires to calculate the local expectations $\mu_a(\theta)=\tr(\rho_\theta P_a)$ for all $a\in[m]$. In practice, these expectations will be computed approximately. We first show that the resulting gradient errors do not accumulate over the iterations, and hence the required number of iterations remains unchanged. The key is to combine the contraction of projected gradient descent with the spatial locality of the Hessian.

\begin{lemma}[Stability of approximate projected gradient descent]
\label{lem:sm-inexact-gd}
Let $\theta^{\rm opt}$ minimize $\mathcal L$ over $\Theta$, and let $\theta_t$ be the iterates of projected gradient descent with step size $(\beta^2M_\beta)^{-1}$, using approximate gradients $\widetilde g_t=\beta(\hat\mu-\widetilde\mu(\theta_t))$ satisfying $\|\widetilde\mu(\theta_t)-\mu(\theta_t)\|_{\ell_\infty}\le\zeta$ at every iteration. Then, for all $t\ge0$,
\begin{align}
\|\theta_t-\theta^{\rm opt}\|_{\ell_\infty}
\le 2\sqrt m\,e^{-t\gamma_\beta/(2M_\beta)}
+\frac{C\sqrt{M_\beta}}{\beta\gamma_\beta^{3/2}}\zeta,
\label{eq:sm-inexact-gd}
\end{align}
where $C>0$ depends only on the interaction range $r$. In particular, choosing $\zeta=c\beta\varepsilon e^{-C'\beta}$ for suitable constants $c,C'>0$ ensures $\|\theta_t-\theta^{\rm opt}\|_{\ell_\infty}\le\varepsilon/2$ within $t=\mathcal O((M_\beta/\gamma_\beta)\log(n/\varepsilon))$ iterations.
\end{lemma}

\begin{proof}
Let $\theta_t^{\rm exact}$ denote the exact-gradient iterates starting from $\theta_0^{\rm exact}=\theta_0$, and set $\alpha=(\beta^2M_\beta)^{-1}$ and $q_\beta=1-\gamma_\beta/M_\beta<1$. Let $e_t=\widetilde g_t-\nabla\mathcal L(\theta_t)$, so that $\|e_t\|_{\ell_\infty}\le\beta\zeta$. Since projection onto $\Theta=[-1,1]^m$ acts coordinatewise, we have $[\Pi_\Theta(x)]_a=\pi(x_a)$, where $\pi(z)=\min\{1,\max\{-1,z\}\}$. The function $\pi$ is nondecreasing and $1$-Lipschitz, so for any $x_a\ne y_a$,
\begin{align}
0\le\frac{\pi(x_a)-\pi(y_a)}{x_a-y_a}\le1.
\end{align}
Consequently, for any $x,y\in\mathbb R^m$, defining $D_{aa}=[\pi(x_a)-\pi(y_a)]/(x_a-y_a)$ when $x_a\ne y_a$ and $D_{aa}=0$ otherwise gives a diagonal matrix $D$ with entries in $[0,1]$ such that $\Pi_\Theta(x)-\Pi_\Theta(y)=D(x-y)$.

Applying this identity to the exact and approximate gradient descent updates, we obtain
\begin{align}
\theta_{t+1}-\theta_{t+1}^{\rm exact}
&=\Pi_\Theta\left(\theta_t-\alpha\nabla\mathcal L(\theta_t)-\alpha e_t\right)
-\Pi_\Theta\left(\theta_t^{\rm exact}-\alpha\nabla\mathcal L(\theta_t^{\rm exact})\right)
\nonumber\\
&=D_t\left[\theta_t-\theta_t^{\rm exact}
-\alpha\left(\nabla\mathcal L(\theta_t)-\nabla\mathcal L(\theta_t^{\rm exact})\right)
-\alpha e_t\right],
\end{align}
where $D_t$ is diagonal with entries in $[0,1]$. By the fundamental theorem of calculus,
\begin{align}
\nabla\mathcal L(\theta_t)-\nabla\mathcal L(\theta_t^{\rm exact})
&=H_t(\theta_t-\theta_t^{\rm exact}),\\
H_t&=\int_0^1\nabla^2\mathcal L(\theta_t^{\rm exact}+s(\theta_t-\theta_t^{\rm exact}))\,ds.
\end{align}
Substituting this identity into the preceding expression gives
\begin{align}
\theta_{t+1}-\theta_{t+1}^{\rm exact}
&=G_t(\theta_t-\theta_t^{\rm exact})-\alpha D_te_t,
\qquad
G_t=D_t(I-\alpha H_t).
\label{eq:sm-inexact-recursion}
\end{align}
By Eqs.~\eqref{eq:hessian-lb} and~\eqref{eq:spatial-moment-ub}, the eigenvalues of $H_t$ lie in $[\beta^2\gamma_\beta,\beta^2M_\beta]$, and hence $\|G_t\|_{\ell_2\to\ell_2}\le q_\beta$.

To control the accumulated errors in the $\ell_\infty$ norm, we also use the spatial moment bound. Let $x_a=\min\operatorname{supp}(P_a)$ and $X=\operatorname{diag}(x_a)$. Since $|x_a-x_b|\le r(1+d(a,b))$, Eq.~\eqref{eq:spatial-moment-ub} gives $\|[X,H_t]\|_{\ell_2\to\ell_2}\le r\beta^2M_\beta$. As $D_t$ commutes with $X$, we obtain $\|[X,G_t]\|_{\ell_2\to\ell_2}\le r$.

Let $F_k$ be any product of $k\ge1$ consecutive matrices $G_t$. The preceding bounds imply $\|F_k\|_{\ell_2\to\ell_2}\le q_\beta^k$ and, by the product rule for commutators, $\|[X,F_k]\|_{\ell_2\to\ell_2}\le rkq_\beta^{k-1}$. Applying the weighted Cauchy--Schwarz argument from the proof of Lemma~\ref{lem:sm-weighted-inverse}, with $R_k=\max\{1,rk\}$, gives
\begin{align}
\|F_k\|_{\ell_\infty\to\ell_\infty}
\le 2\sqrt{3\nu R_k}\,q_\beta^{k-1},
\label{eq:sm-inexact-product}
\end{align}
where $\nu=\mathcal O(1)$ bounds the number of terms at each position. Indeed, for each row $a$, the weights $w_b=1+|x_b-x_a|/R_k$ satisfy $\sum_bw_b^{-2}\le3\nu R_k$, while $\|\operatorname{diag}(w)F_k^\top e_a\|_{\ell_2}\le q_\beta^k+(rk/R_k)q_\beta^{k-1}\le2q_\beta^{k-1}$, where $e_a$ denotes the $a$th standard basis vector.

Iterating Eq.~\eqref{eq:sm-inexact-recursion} from $\theta_0=\theta_0^{\rm exact}$, we obtain
\begin{align}
\|\theta_t-\theta_t^{\rm exact}\|_{\ell_\infty}
&\le\alpha\beta\zeta\left(1+\sum_{k=1}^{t-1}\|F_k\|_{\ell_\infty\to\ell_\infty}\right)
&&\text{($\|D_te_t\|_{\ell_\infty}\le\beta\zeta$)}\nonumber\\
&\le\alpha\beta\zeta\left(1+C\sum_{k\ge1}\sqrt{1+rk}\,q_\beta^{k-1}\right)
&&\text{(Eq.~\eqref{eq:sm-inexact-product})}\nonumber\\
&\le C\alpha\beta\zeta(1-q_\beta)^{-3/2}
&&\text{(Cauchy--Schwarz)}\nonumber\\
&=\frac{C\sqrt{M_\beta}}{\beta\gamma_\beta^{3/2}}\zeta,
\label{eq:sm-inexact-stability}
\end{align}
where the first inequality holds for $t\ge1$, and we used $\sum_{k\ge1}\sqrt{k}\,q^{k-1}\le(\sum_{k\ge1}kq^{k-1})^{1/2}(\sum_{k\ge1}q^{k-1})^{1/2}=(1-q)^{-3/2}$ for $0\le q<1$. The resulting bound is uniform in the number of iterations and independent of $n$. Finally,
\begin{align}
\|\theta_t-\theta^{\rm opt}\|_{\ell_\infty}
&\le\|\theta_t-\theta_t^{\rm exact}\|_{\ell_\infty}
+\|\theta_t^{\rm exact}-\theta^{\rm opt}\|_{\ell_\infty} \nonumber\\
&\le\frac{C\sqrt{M_\beta}}{\beta\gamma_\beta^{3/2}}\zeta
+2\sqrt m\,e^{-t\gamma_\beta/(2M_\beta)}
&&\text{(Eq.~\eqref{eq:sm-inexact-stability} and Prop.~\ref{prop:sm-gd-learning})},
\end{align}
which proves Eq.~\eqref{eq:sm-inexact-gd}. The stated accuracy follows from $m=\mathcal O(n)$ and $M_\beta,\gamma_\beta^{-1}\le e^{\mathcal O(\beta)}$.
\end{proof}

It remains to compute the local expectation values with the accuracy required by Lemma~\ref{lem:sm-inexact-gd}. We now develop an efficient classical algorithm for this task and prove Theorem~\ref{thm:local-expectations}.

\subsection{Efficient classical algorithm for estimating expectation values}

Here we prove Theorem~\ref{thm:local-expectations}. Given a fixed $\theta\in\Theta$ and $\zeta\in(0,1/2)$, our goal is to compute estimates $\widetilde\mu_a(\theta)$ of all local expectations $\mu_a(\theta)=\tr(\rho_\theta P_a)$ satisfying $\max_{a\in[m]}|\widetilde\mu_a(\theta)-\mu_a(\theta)|\le\zeta$ in time $T_{\mathrm{exp}}=\mathcal O(ne^{\mathcal O(\beta)}\zeta^{-p})$ for any fixed $p>0$. By Lemma~\ref{lem:sm-inexact-gd}, choosing $\zeta=c\beta\varepsilon e^{-C\beta}$ ensures that the resulting approximate gradients achieve the required optimization accuracy within $N_{\mathrm{GD}}=e^{\mathcal O(\beta)}\mathcal O(\log(n/\varepsilon))$ iterations. For any fixed $p\in(0,2)$, the total optimization cost is therefore $N_{\mathrm{GD}}T_{\mathrm{exp}}=\mathcal O(ne^{\mathcal O(\beta)}(\beta\varepsilon)^{-p}\log(n/\varepsilon))$, as claimed in Eq.~\eqref{eq:optimization-time}.

Our algorithm uses the matrix product operator (MPO) construction. We first reduce the computation to local windows, then construct an MPO approximation to the Gibbs operator on each window and evaluate the required expectations by tensor contractions. We set $\tau=\zeta/32$ as the internal approximation tolerance. Throughout this proof, $p>0$ is fixed. Note that all constants may depend on $p$ and the interaction range $r$, but not on $n$, $\beta$, or $\zeta$.

\subsubsection{Reduction to local windows}
\label{sec:sm-mpo-windows}

We first reduce the computation of all local expectation values to Gibbs-state calculations on local windows whose sizes depend only on $\beta$ and $\zeta$, not in $n$. By sharing windows among nearby observables, their total length remains $\mathcal O(n)$.

For an interval $W$, let $H_{\theta,W}$ contain the terms supported entirely in $W$, and define $\mu_a^W(\theta)=\tr(P_ae^{-\beta H_{\theta,W}})/Z_W$, where $Z_W=\tr(e^{-\beta H_{\theta,W}})$. Through the section, we also define $b=\max\{1,\beta\}$ and $L=\log(2/\zeta)$.

\begin{lemma}[Reduction to local windows]
\label{lem:sm-mpo-windows}
There exists a family of intervals $W$, with each observable $P_a$ assigned to one interval containing its support, such that $|\mu_a(\theta)-\mu_a^W(\theta)|\le\zeta/2$ for every assigned pair. Moreover, there exists a constant $C$ independent of $n, \beta$ such that
\begin{align}
\sum_W|W|\le Cn,
\qquad
\max_W|W|\le Ce^{C\beta}(b+L)^2.
\label{eq:sm-mpo-window-sizes}
\end{align}
\end{lemma}

\begin{figure}[t]
\centering
\includegraphics[width=1\linewidth]{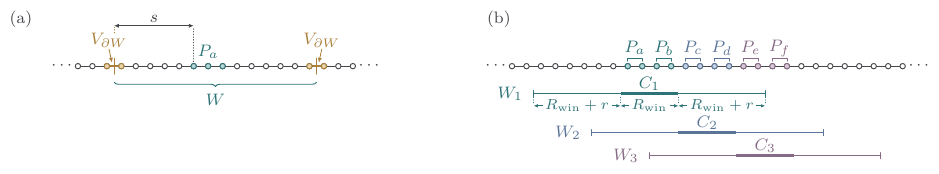}
\caption{Reduction to local windows. (a) The support of $P_a$ lies at distance $s$ from the nearest cut boundary of $W$, and $V_{\partial W}$ contains the boundary-crossing terms. (b) Each core $C_j$ (thick segment) has length at most $R_{\mathrm{win}}$ and is padded by $R_{\mathrm{win}}+r$ sites on either side to form $W_j$.}
\label{fig:local-windows}
\end{figure}

\begin{proof}
Let $V_{\partial W}$ contain the terms crossing the boundaries of $W$, as illustrated in Fig.~\ref{fig:local-windows}(a). Consider $H(u)=H_\theta-(1-u)V_{\partial W}$ for $u\in[0,1]$, with coefficient vector $\theta(u)\in\Theta$ and Gibbs state $\rho_u$. Differentiation gives
\begin{align}
\frac{d}{du}\tr(\rho_u P_a)
&= \tr\left(\frac{d\rho_u}{du}P_a\right) \nonumber\\
&= -\beta\int_0^1 \tr\left(\rho_u^{1-s}P_a\rho_u^s V_{\partial W}\right) ds + \beta\tr(\rho_uP_a)\tr(\rho_uV_{\partial W}) \nonumber\\
&= -\beta\mathcal B_{\theta(u)}(P_a,V_{\partial W}).
\label{eq:sm-mpo-interpolation-derivative}
\end{align}

Since $\rho_0$ factorizes between $W$ and its complement, $\tr(\rho_0P_a)=\mu_a^W(\theta)$, while $\tr(\rho_1P_a)=\mu_a(\theta)$. Integrating Eq.~\eqref{eq:sm-mpo-interpolation-derivative} over $u\in[0,1]$ and expressing $V_{\partial W}=\sum_{b\in\partial W}\theta_bP_b$, we obtain
\begin{align}
|\mu_a(\theta)-\mu_a^W(\theta)| &= \beta\left|\int_0^1 \mathcal B_{\theta(u)}(P_a,V_{\partial W}) du\right| \nonumber\\
&\le \beta\sum_{b\in\partial W}|\theta_b|\int_0^1 \left|\mathcal B_{\theta(u)}(P_a,P_b)\right|du \nonumber\\
&\le C\beta e^{C\beta}\left(e^{-c\sqrt{s/\xi_\beta}}+e^{-cs/b}\right).
\label{eq:sm-mpo-boundary}
\end{align}
The last inequality follows from the uniform BKM decay bound in Theorem~\ref{thm:sm-hessian-locality}, since there are only $\mathcal O(1)$ crossing terms and $|\theta_b|\le1$. Here $s$ is the distance from $\operatorname{supp}(P_a)$ to the boundaries of $W$ that cut interaction terms, as shown in the figure, with finite-range corrections absorbed into the constants. A boundary coinciding with a physical endpoint of the chain contributes no crossing terms.

Since $\log(1+C\beta e^{C\beta})\le C'b$, the right-hand side of Eq.~\eqref{eq:sm-mpo-boundary} is at most $\zeta/2$ whenever $s\ge C\max\{\xi_\beta(b+L)^2,b(b+L)\}$ for a sufficiently large constant $C$. Using $\xi_\beta\le Ce^{C\beta}$ and $b\le b+L$, we therefore choose
\begin{align}
R_{\mathrm{win}} = \left\lceil Ce^{C\beta}(b+L)^2+r\right\rceil,
\end{align}
with $C$ sufficiently large.

Partition the chain into consecutive cores $C_j$ of length $R_{\mathrm{win}}$, except possibly the last, and form $W_j$ by padding each core by $R_{\mathrm{win}}+r$ sites on either side, truncating the padding at the chain endpoints; see Fig.~\ref{fig:local-windows}(b). Assign each $P_a$ to the window whose core contains its leftmost support site. Since each $P_a$ is supported within at most $r$ consecutive sites, its support lies entirely within the assigned window and is at distance at least $R_{\mathrm{win}}$ from every cut boundary. Equation~\eqref{eq:sm-mpo-boundary} therefore gives an error of at most $\zeta/2$, with zero error when there are no crossing terms.

Each window satisfies $|W_j|\le |C_j|+2(R_{\mathrm{win}}+r)\le3R_{\mathrm{win}}+2r\le5R_{\mathrm{win}}$, where the last inequality uses $R_{\mathrm{win}}\ge r$. Consequently, $\max_j|W_j|\le Ce^{C\beta}(b+L)^2$. If $R_{\mathrm{win}}\ge n$, there is a single full-chain window of length $n$. Otherwise, the number of windows is $\lceil n/R_{\mathrm{win}}\rceil\le2n/R_{\mathrm{win}}$, so $\sum_j|W_j|\le5R_{\mathrm{win}}\lceil n/R_{\mathrm{win}}\rceil\le10n$. This proves Eq.~\eqref{eq:sm-mpo-window-sizes}.
\end{proof}

\subsubsection{Finite imaginary-time expansion of the Gibbs operator}
\label{sec:sm-mpo-expansion}

Lemma~\ref{lem:sm-mpo-windows} reduces the problem to computing local expectation values on windows whose lengths are bounded independently of $n$. We will show that, for every fixed $p>0$, the required expectation values within a window $W$ can be computed in time $\mathcal O(|W|e^{\mathcal O(\beta)}\zeta^{-p})$. Since the total window length is $\sum_W|W|=\mathcal O(n)$, this gives the desired total runtime $\mathcal O(ne^{\mathcal O(\beta)}\zeta^{-p})$. Direct dense-matrix computations, however, have a cost exponential in the window length, yielding a runtime bound of $\exp[e^{\mathcal O(\beta)}(b+L)^2]$. To obtain the desired dependence on $\beta$ and $\zeta$, we construct a finite imaginary-time expansion of $e^{-\beta H_{\theta,W}}$ organized around spatial blocks and their boundary couplings.

To compute a local expectation value within $W$, we approximate $\tr(Pe^{-\beta H_{\theta,W}})$ and $\tr(e^{-\beta H_{\theta,W}})$ and take their ratio. For this purpose, we construct an operator $G_W$ that approximates $e^{-\beta H_{\theta,W}}$ by truncating its Dyson expansion and approximating the retained integrands by piecewise Taylor polynomials. In the subsequent subsections, we bound the approximation error, develop an MPO representation of $G_W$, and show how to evaluate both traces efficiently.

We first group $r$ consecutive sites into a single effective site (except possibly for the last group), so that $H_{\theta,W}=\sum_X h_X$ is a nearest-neighbor Hamiltonian with local dimension at most $d=2^r=\mathcal O(1)$ and local interaction strength $\sup_x\sum_{X\ni x}\|h_X\|\le J_0$, where $J_0\ge1$ depends only on $r$. Let $w$ denote the number of grouped sites. This grouping changes lengths by at most a constant factor and leaves $\beta$ unchanged.

\begin{figure}[H]
    \centering
    \includegraphics[width=0.8\linewidth]{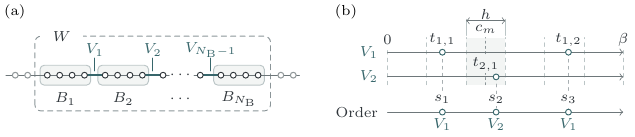}
    \caption{(a) Spatial blocks $B_j$ and interblock couplings $V_i$ within $W$ in Eq.~\eqref{eq:sm-H0-Vi}. (b) Boundarywise insertions for $k_1=2$ and $k_2=1$, merged in chronological order. The shaded bin has width $h$ and center $c_m$.}
    \label{fig:sm-mpo-setup}
\end{figure}

We next partition the window $W$ into consecutive spatial blocks $B_j$. Let $R\ge0$ be the integer Taylor truncation order used below, and set $\ell=2(R+2)$. This choice ensures that nested commutators up to order $R+1$ associated with distinct block boundaries have disjoint supports, a property crucial for the error analysis later in Lemma~\ref{lem:sm-mpo-error}; see the proof of Lemma~\ref{lem:sm-mpo-resummation}. If $w<\ell$, we use a single block. Otherwise, we set $N_{\mathrm B}=\lfloor w/\ell\rfloor$ and distribute the $w$ sites as evenly as possible among $N_{\mathrm B}$ consecutive blocks, each of length between $\ell$ and $2\ell$. We decompose
\begin{align}
\label{eq:sm-H0-Vi}
H_{\theta,W}=H_0+\sum_{i\in\mathcal I}V_i,\qquad H_0=\sum_{j=1}^{N_{\mathrm B}}H_j,
\end{align}
where $H_j$ contains the terms supported entirely within $B_j$, $V_i$ contains the interactions crossing the boundary between $B_i$ and $B_{i+1}$, and $\mathcal I=\{1,\ldots,N_{\mathrm B}-1\}$; see Fig.~\ref{fig:sm-mpo-setup}(a). In particular, $\|V_i\|\le J_0$.

Since the terms $H_j$ act on disjoint blocks, $V_i = 0$ for all $i$ yields $e^{-\beta H_0} = \bigotimes_{j=1}^{N_{\mathrm B}}e^{-\beta H_j}$. The Dyson expansion restores the boundary couplings by inserting the operators $V_i$ at imaginary times in $[0,\beta]$. Its first two terms are
\begin{align}
\label{eq:sm-mpo-dyson}
e^{-\beta H_{\theta,W}} = e^{-\beta H_0} - \sum_{i\in\mathcal I}\int_0^\beta e^{-(\beta-t)H_0}V_i e^{-tH_0} dt + \sum_{i,j\in\mathcal I} \int_0^\beta\int_0^{t_2}
e^{-(\beta-t_2)H_0}V_j e^{-(t_2-t_1)H_0}V_i e^{-t_1H_0} dt_1 dt_2 + \cdots.
\end{align}
Higher-order terms contain multiple insertions of $V_i$, separated by propagation under $H_0$.

To describe these terms, let $\Delta_k(\beta)=\{(t_1,\ldots,t_k):0\le t_1\le\cdots\le t_k\le\beta\}$ denote the ordered time simplex, with $\Delta_0(\beta)$ understood as a singleton of unit measure. We organize the insertions separately at each boundary. For a set of boundaries $S\subseteq\mathcal I$, let $k_i$ be the number of insertions of $V_i$, with ordered times $\mathbf t_i\in\Delta_{k_i}(\beta)$. Interleave all these times chronologically, obtaining $s_1\le\cdots\le s_k$ and corresponding boundary labels $i_1,\ldots,i_k$, where $k=\sum_{i\in S}k_i$. For example, Fig.~\ref{fig:sm-mpo-setup}(b) shows $S=\{1,2\}$, $k_1=2$, and $k_2=1$, with $t_{1,1}<t_{2,1}<t_{1,2}$. Thus, $(s_1,s_2,s_3)=(t_{1,1},t_{2,1},t_{1,2})$ and $(i_1,i_2,i_3)=(1,2,1)$. The corresponding integrand is $e^{-(\beta-s_3)H_0}V_1e^{-(s_3-s_2)H_0}V_2e^{-(s_2-s_1)H_0}V_1e^{-s_1H_0}$.

For later use in the error analysis, we define the chronological integrand with respect to a general background Hamiltonian $B$ by
\begin{align}
F_{B,S,\mathbf k}(\mathbf t) = e^{-(\beta-s_k)B}V_{i_k} e^{-(s_k-s_{k-1})B}\cdots V_{i_1}e^{-s_1B}.
\label{eq:sm-mpo-chronological}
\end{align}
The integrand $F_{\mathbf k}(\mathbf t)$ introduced in the main text and the End Matter corresponds to $F_{H_0,\mathcal I,\mathbf k}(\mathbf t)$ in this notation.

The zero-insertion term is $e^{-\beta B}$. With this notation, the exact Dyson expansion is
\begin{align}
e^{-\beta(B+\sum_{i\in S}V_i)} = \sum_{\mathbf k\ge0}(-1)^{\sum_i k_i} \int_{\prod_{i\in S}\Delta_{k_i}(\beta)} F_{B,S,\mathbf k}(\mathbf t) d\mathbf t.
\end{align}
No additional combinatorial factor is needed, since the possible chronological orderings partition the product of the per-boundary simplices up to sets of measure zero. The construction of $G_W$ uses $B=H_0$ and $S=\mathcal I$, while other choices of the background Hamiltonian $B$ will arise in the error analysis. 

We now construct $G_W$ by making two approximations from Eq.~\eqref{eq:sm-mpo-dyson}.

\medskip
\noindent
{\textbf{(1) Per-boundary Dyson truncation.}} We first truncate the expansion in Eq.~\eqref{eq:sm-mpo-dyson} by keeping only histories in which each boundary interaction $V_i$ appears $0\le k_i\le K$ times, for every $i\in\mathcal I$ and an integer $K\ge0$. This bounds the number of insertions separately on each boundary, rather than their total number across the window.

\medskip
\noindent
{\textbf{(2) Piecewise Taylor truncation in time.}} We next approximate the integrands of the retained Dyson terms. Divide $[0,\beta]$ into $M\ge1$ equal bins of width $h=\beta/M$ and centers $c_m=(m-\tfrac12)h$. For each boundary $i\in\mathcal I$, a cell is specified by the nondecreasing bin labels of its $k_i$ insertion times. Let $\mathbf c_i$ be the vector of the corresponding bin centers. Within each cell, we approximate the dependence on $\mathbf t_i$ by a Taylor polynomial of total degree at most $R$, holding the remaining insertion times $\mathbf t_{-i}$ fixed:
\begin{align}
\mathcal P_iF(\mathbf t) = \sum_{|\alpha_i|\le R}\frac{(\mathbf t_i-\mathbf c_i)^{\alpha_i}}{\alpha_i!}\partial_i^{\alpha_i}F(\mathbf c_i,\mathbf t_{-i}).
\label{eq:sm-mpo-projection}
\end{align}
Here $\alpha_i=(\alpha_{i,1},\ldots,\alpha_{i,k_i})$ is a multiindex, $|\alpha_i|=\sum_{\nu=1}^{k_i}\alpha_{i,\nu}$, and $\alpha_i!=\prod_{\nu=1}^{k_i}\alpha_{i,\nu}!$. If $k_i=0$, $\mathcal P_i$ acts as the identity. At coincident insertion times within a boundary, derivatives are understood as continuous extensions from the interior of the ordered simplex. The existence and continuity of the required derivatives across chronological crossings between distinct boundaries are established in Lemma~\ref{lem:sm-mpo-resummation}.

\begin{definition}[Finite imaginary-time approximation $G_W$]
\label{def:sm-mpo-finite}
For integers $K,R\ge0$ and $M\ge1$, define
\begin{align}
G_W := \sum_{0\le k_i\le K}(-1)^{\sum_i k_i} \int_{\prod_{i\in\mathcal I}\Delta_{k_i}(\beta)} \left(\prod_{i\in\mathcal I}\mathcal P_i\right) F_{H_0,\mathcal I,\mathbf k}(\mathbf t)d\mathbf t.
\label{eq:sm-mpo-finite}
\end{align}
The Taylor operators are applied cellwise in increasing
boundary order.
\end{definition}

For clarity, we illustrate this construction with a simple example. Consider three blocks with two boundary interactions $V_1,V_2$, and choose $K=M=1$ and $R=2$. There is a single time bin with center $c:=c_1=\beta/2$. For the history $(k_1,k_2)=(1,1)$, let $t_i:=t_{i,1}$ for $i=1,2$. Each Taylor operator retains terms of degree at most two in its own insertion time. Writing $\operatorname{ad}_{H_0}(A)=[H_0,A]$ and $\operatorname{ad}_{H_0}^{0}(A)=A$, we obtain
\begin{align}
(\mathcal P_1\mathcal P_2) F_{H_0,\mathcal I,(1,1)}(t_1,t_2) = e^{-\beta H_0/2} \left[\sum_{a=0}^{2}\frac{(t_1-c)^a}{a!}\operatorname{ad}_{H_0}^{a}(V_1)\right]
\left[\sum_{b=0}^{2}\frac{(t_2-c)^b}{b!}\operatorname{ad}_{H_0}^{b}(V_2)\right]
e^{-\beta H_0/2}.
\end{align}
The integration domain for this history is $[0,\beta]^2$. Using $\int_0^\beta dt=\beta$, $\int_0^\beta(t-c) dt=0$, and $\int_0^\beta (t-c)^2/2 dt=\beta^3/24$, and including the zero- and single-insertion histories, we obtain
\begin{align}
G_W &= e^{-\beta H_0} - \beta e^{-\beta H_0/2}
\left[V_1+V_2+\frac{\beta^2}{24}
\left(\operatorname{ad}_{H_0}^{2}(V_1) +\operatorname{ad}_{H_0}^{2}(V_2) \right) \right]
e^{-\beta H_0/2} \nonumber \\ 
& \qquad + \beta^2 e^{-\beta H_0/2} \left[V_1+\frac{\beta^2}{24}\operatorname{ad}_{H_0}^{2}(V_1)\right] \left[V_2+\frac{\beta^2}{24}\operatorname{ad}_{H_0}^{2}(V_2)\right] e^{-\beta H_0/2}.
\end{align}

\subsubsection{Truncation error of $G_W$}

At each block boundary, the construction of $G_W$ involves two approximations described earlier. %: the Dyson cutoff discards histories with more than $K$ insertions, while the Taylor cutoff approximates the time dependence of the retained histories by piecewise polynomials of total degree at most $R$. 
We now show that the resulting errors accumulate at most linearly in the number of boundaries in the small-error regime. The key is to organize the approximation error according to the boundaries at which truncation errors occur, while treating all remaining boundary interactions exactly.

\begin{lemma}[Truncation error of $G_W$]
\label{lem:sm-mpo-error}
Unless the window consists of a single block, assume that each spatial block has length at least $2(R+2)$. Recall that the local interaction strength satisfies $\sup_x\sum_{X\ni x}\|h_X\|\le J_0$. Set $h=\beta/M$, $s=R+1$, and $C_0=4J_0$. For each boundary $i\in\mathcal I$, let $v_i=\|V_i\|$ and $x_i=\beta v_i$. Define
\begin{align}
\mathsf T_K(x)
&:= \sum_{k=K+1}^{\infty}\frac{x^k}{k!},
\qquad
\mathsf S_{s,K}(x)
:= \sum_{k=1}^{K}
\binom{k+s-1}{s}\frac{x^k}{k!}.
\label{eq:sm-mpo-finite-count}
\end{align}
Then the operator $G_W$ in Definition~\ref{def:sm-mpo-finite} satisfies
\begin{align}
\frac{\|G_W-e^{-\beta H_{\theta,W}}\|_1}{Z_W}
&\le \prod_{i\in\mathcal I}(1+e_i)-1,
\label{eq:sm-mpo-error}
\end{align}
where $Z_W=\tr(e^{-\beta H_{\theta,W}})$ and 
\begin{align}
e_i = e^{x_i}\left[\mathsf T_K(x_i) + \left(\frac{C_0h}{2}\right)^s \mathsf S_{s,K}(x_i) \right].
\end{align}
\end{lemma}

The two terms in $e_i$ correspond to the Dyson and Taylor truncation errors at boundary $i$, respectively. In both terms, the weight $x_i^k/k!$ combines the norms of $k$ insertions of $V_i$ with the volume $\beta^k/k!$ of their ordered time domain. The Taylor contribution additionally contains the factor $(C_0h/2)^s$, arising from the $s$th-order remainder, and the binomial coefficient $\binom{k+s-1}{s}$, counting the distributions of $s$ derivatives among the $k$ insertion times.

To explain how these individual errors combine, consider first a window with only two boundaries. For fixed insertion counts $(k_1,k_2)$, let $F=F_{H_0,\{1,2\},(k_1,k_2)}$ for the exact chronological integrand in Eq.~\eqref{eq:sm-mpo-chronological}. At each boundary $i$, define
\begin{align}
\mathcal Q_i^{(k_i)} :=
\begin{cases}
I, & k_i=0,\\
\mathcal P_i, & 1\le k_i\le K,\\
0, & k_i>K.
\end{cases}
\label{eq:sm-mpo-Q}
\end{align}
Thus, the two truncations defining $G_W$ are jointly represented by replacing $F$ with $\mathcal Q_1^{(k_1)}\mathcal Q_2^{(k_2)}F$ in the exact Dyson expansion. Denoting $D_i=\mathcal Q_i^{(k_i)}-I$ at fixed counts, this difference is
\begin{align}
\mathcal Q_1^{(k_1)}\mathcal Q_2^{(k_2)}F-F = D_1F+D_2F+D_1D_2F.
\label{eq:q1q2-sm}
\end{align}
We will show that, after integration and summation, these three contributions have relative trace norms bounded by $e_1$, $e_2$, and $e_1e_2$, respectively, yielding $(1+e_1)(1+e_2)-1$.

Consider the contribution from $D_1F$. Although only boundary 1 carries an error operator, the integrand still contains insertions on boundary 2. Bounding the norm of each integrand before summing over the insertion histories at boundary 2 would introduce a factor $\sum_{k_2\ge0}x_2^{k_2}/k_2!=e^{x_2}$. On a longer chain, repeating this estimate at every boundary without an error operator would produce a prefactor that can grow exponentially in the number of such boundaries. Avoiding this prefactor is essential for obtaining truncation orders logarithmic in the window length and inverse error tolerance and, consequently, an MPO bond dimension polynomial in these quantities at fixed $\beta$.

Instead, we sum over all insertion histories on boundaries without error operators before taking the trace norm. For example, fixing a single insertion of $V_1$ at time $t$ and summing over all insertion histories of $V_2$ gives
\begin{align}
\sum_{k_2\ge0}(-1)^{k_2}
\int_{\Delta_{k_2}(\beta)}
F(t,\mathbf t_2)\,d\mathbf t_2 =
e^{-(\beta-t)(H_0+V_2)}
V_1e^{-t(H_0+V_2)},
\end{align}
where $F=F_{H_0,\{1,2\},(1,k_2)}$. In the Taylor-error contribution, however, the Taylor operator acts before this resummation. We must therefore justify interchanging the time derivatives required by the Taylor approximation with the summation and integration over the complementary boundary. This interchange is nontrivial because the chronological ordering can change as the insertion times vary. To illustrate this difficulty, suppose $H_0=0$ and consider one insertion at each boundary, at times $t$ and $u$, without assuming spatial separation. Then $F(t,u)=V_2V_1$ for $t<u$ and $F(t,u)=V_1V_2$ for $t>u$. Although $\partial_t F(t,u)=0$ for $t\ne u$, we have $\partial_t\int_0^\beta F(t,u)\,du=[V_1,V_2]$, which need not vanish. The spatial separation between block boundaries eliminates such crossing contributions, including those arising from higher-order derivatives, as established in the following lemma.

\begin{figure}[H]
    \centering
    \includegraphics[width=0.9\linewidth]{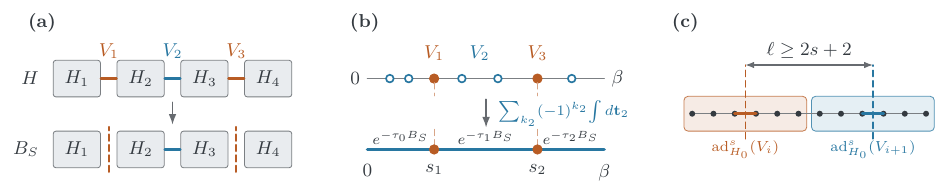}
    \caption{Dyson resummation over complementary boundaries. (a) For an error subset $S=\{1,3\}$, the complementary interaction $V_2$ is absorbed into the background Hamiltonian $B_S=H_0+V_2$ (Eq.~\eqref{eq:bs-def-sm}). (b) Summing all insertion histories on $S^c$ restores propagation under $B_S$ between the fixed insertions on $S$. (c) The block-size condition $\ell\ge 2(R+2)$ ensures that the nested commutators associated with distinct boundaries have disjoint supports through order $s=R+1$ (illustrated for $s=2$).}
\label{fig:sm-mpo-resummation}
\end{figure}

\begin{lemma}[Dyson resummation over complementary boundaries]
\label{lem:sm-mpo-resummation}
Under the block-size assumption of Lemma~\ref{lem:sm-mpo-error}, fix $S\subseteq\mathcal I$ and let $S^c=\mathcal I\setminus S$. Define
\begin{align}
\label{eq:bs-def-sm}
B_S =H_0+\sum_{j\in S^c}V_j
=H_{\theta,W}-\sum_{i\in S}V_i
\end{align}
as illustrated in Fig.~\ref{fig:sm-mpo-resummation}(a).

Fix the insertion counts $\mathbf k_S$ and times $\mathbf t_S$ on $S$. Summing all insertions on $S^c$ gives the chronological integrand $F_{B_S,S,\mathbf k_S}(\mathbf t_S)$ of Eq.~\eqref{eq:sm-mpo-chronological}. The same identity holds after taking mixed time derivatives of total order at most $s$ at each boundary in $S$.

More precisely, let $|\mathbf k_U|=\sum_{i\in U}k_i$ and $\Delta_{\mathbf k_U}(\beta)=\prod_{i\in U}\Delta_{k_i}(\beta)$ for $U\subseteq\mathcal I$. For $\partial_S^\alpha=\prod_{i\in S}\partial_i^{\alpha_i}$ with $|\alpha_i|\le s$ at every $i\in S$, we have
\begin{align}
\partial_S^\alpha F_{B_S,S,\mathbf k_S}(\mathbf t_S)
&=
\sum_{\mathbf k_{S^c}\ge0}
(-1)^{|\mathbf k_{S^c}|}
\int_{\Delta_{\mathbf k_{S^c}}(\beta)}
\partial_S^\alpha
F_{H_0,\mathcal I,\mathbf k}(\mathbf t)
\,d\mathbf t_{S^c}.
\label{eq:sm-mpo-resummation}
\end{align}
\end{lemma}

\begin{proof}
First take $\alpha=0$. To illustrate the resummation, consider again the two-boundary case with $S=\{1\}$ and a single fixed insertion of $V_1$ at time $t$. Let $L_m(\tau)$ denote the $m$th-order Dyson term of $e^{-\tau(H_0+V_2)}$ expanded about $H_0$, including the sign $(-1)^m$. At fixed $k_2$, we can partition the integration domain according to the number $m$ of insertions of $V_2$ before $t$, with the remaining $n=k_2-m$ insertions occurring after $t$. We then obtain
\begin{align}
\sum_{k_2\ge0}(-1)^{k_2}
\int_{\Delta_{k_2}(\beta)}
F_{H_0,\{1,2\},(1,k_2)}(t,\mathbf t_2)\,d\mathbf t_2 & =
\sum_{k_2\ge0}\sum_{m+n=k_2}
L_n(\beta-t)V_1L_m(t) \nonumber \\
&=
\left[\sum_{n\ge0}L_n(\beta-t)\right]
V_1
\left[\sum_{m\ge0}L_m(t)\right] \nonumber  \\
&=
e^{-(\beta-t)(H_0+V_2)}
V_1e^{-t(H_0+V_2)}.
\end{align}
The general case follows by the same argument. The fixed insertion times on $S$ divide $[0,\beta]$ into propagation intervals, and each history on $S^c$ is uniquely specified by its restriction to these intervals, up to coincidences at interval endpoints of measure zero. Summing all complementary histories independently within each interval of length $\tau$ restores the propagator $e^{-\tau B_S}$, giving $F_{B_S,S,\mathbf k_S}(\mathbf t_S)$, as illustrated in Fig.~\ref{fig:sm-mpo-resummation}(b). The rearrangement of the Dyson series is justified by absolute convergence, as established below.

To include derivatives, observe that within a region of fixed chronological ordering, the time of an insertion appears only in its two adjacent propagators. Differentiating this time $a$ times therefore replaces the insertion $V_i$ by $\operatorname{ad}_B^a(V_i)$, where $\operatorname{ad}_B(A)=[B,A]$ and $\operatorname{ad}_B^0(A)=A$. For example,
\begin{align}
\frac{d^a}{dt^a} \left(e^{-(\beta-t)B}V_ie^{-tB}\right) = e^{-(\beta-t)B} \operatorname{ad}_B^a(V_i)e^{-tB}.
\end{align}
Mixed time derivatives are obtained by making the corresponding replacement at each differentiated insertion.

Suppose boundary $i$ is the cut between sites $c$ and $c+1$. Since $H_0$ is nearest-neighbor on the grouped chain, each commutator with $H_0$ enlarges the support by at most one site on either side. Hence $\operatorname{ad}_{H_0}^a(V_i)$ is supported in $[c-a,c+1+a]$. Consecutive cuts are separated by at least $2(R+2)=2s+2$ sites, so the support intervals associated with distinct cuts are disjoint through order $s$; see Fig.~\ref{fig:sm-mpo-resummation}(c). In particular, for $0\le a,a'\le s$,
\begin{align}
\bigl[
\operatorname{ad}_{H_0}^a(V_i),
\operatorname{ad}_{H_0}^{a'}(V_j)
\bigr]
&=0
\qquad (i\ne j),
\label{eq:sm-mpo-jets1}\\
\operatorname{ad}_{B_S}^a(V_i)
&=\operatorname{ad}_{H_0}^a(V_i)
\qquad (i\in S).
\label{eq:sm-mpo-jets2}
\end{align}
The second identity follows by induction on $a$, since every term in $B_S-H_0=\sum_{j\in S^c}V_j$ commutes with $\operatorname{ad}_{H_0}^a(V_i)$ for $i\in S$ and $a<s$. Importantly, although the total mixed derivative order may grow with the number of boundaries, each individual insertion is differentiated at most $s$ times. The required support separation thus depends only on $s$.

Equation~\eqref{eq:sm-mpo-jets1} ensures that the chronological derivatives agree across changes of time ordering. Indeed, when two insertion times on distinct boundaries coincide, the propagator between them becomes the identity. The differentiated products obtained from the two orderings then differ only in the order of the corresponding differentiated insertions, which commute due to \eqref{eq:sm-mpo-jets1}. At a multiple coincidence, the same argument applies by exchanging adjacent insertions from distinct boundaries while preserving the prescribed order within each boundary. %Consequently, the piecewise analytic chronological integrands have matching mixed derivatives through the required orders across all such crossings. This follows successively for each derivative by applying the fundamental theorem of calculus across the finitely many ordering regions. At coincident times within the same boundary, derivatives are understood as continuous extensions from the interior of its ordered simplex.
Thus, although the expression for the chronological integrand changes when insertion times on distinct boundaries cross, the integrand and all its required derivatives agree at the crossing. Applying the fundamental theorem of calculus successively along each time variable shows that these derivatives exist and remain continuous across the crossings. For insertions on the same boundary, we never change their prescribed order; derivatives at coincident times are obtained by taking limits from within the ordered simplex.

We may now resum the differentiated chronological products exactly as in the case $\alpha=0$. The differentiated insertions on $S$ remain fixed, while the insertions on $S^c$ restore propagation under $B_S$. By Eq.~\eqref{eq:sm-mpo-jets2}, the resulting differentiated insertions are precisely those obtained by differentiating $F_{B_S,S,\mathbf k_S}$. The same identities ensure matching derivatives at chronological crossings for this resummed integrand.

Finally, the regrouping is justified by absolute convergence. For fixed $\mathbf k_S$ and $\alpha$, the norms of the differentiated insertions are bounded uniformly in their times, and the product of the propagation norms is at most $e^{\beta\|H_0\|}$. After integration over the times on $S^c$, the sum of norms is therefore bounded by a finite constant times $\prod_{j\in S^c} \sum_{k_j\ge0}{x_j^{k_j}}/{k_j!} = \exp(\sum_{j\in S^c}x_j)$, which is finite. This establishes Eq.~\eqref{eq:sm-mpo-resummation}.
\end{proof}

We now prove Lemma~\ref{lem:sm-mpo-error} by decomposing the error into contributions indexed by nonempty subsets of boundaries and applying Lemma~\ref{lem:sm-mpo-resummation} to each contribution. The remaining estimates use locality to bound the differentiated insertions and H\"older's inequality to control the propagation factors relative to the partition function.

\begin{proof}[Proof of Lemma~\ref{lem:sm-mpo-error}]
If $\mathcal I$ is empty, then $G_W=e^{-\beta H_{\theta,W}}$ and both sides of Eq.~\eqref{eq:sm-mpo-error} are zero.

\medskip
\noindent
\emph{Decomposition into boundary errors.---}
Fix the insertion counts $\mathbf k$. Generalizing Eq.~\eqref{eq:q1q2-sm}, we expand each $\mathcal Q_i^{(k_i)}=I+(\mathcal Q_i^{(k_i)}-I)$ in the boundary order of Definition~\ref{def:sm-mpo-finite}, obtaining
\begin{align}
\prod_{i\in\mathcal I}\mathcal Q_i^{(k_i)}-I
= \sum_{\varnothing\ne S\subseteq\mathcal I}
\prod_{i\in S}(\mathcal Q_i^{(k_i)}-I).
\end{align}
In the contribution indexed by $S$, all boundaries on $S^c$ retain their exact Dyson expansions. On a fixed cell, a product of Taylor operators on $S$ involves only mixed derivatives of order at most $R$ at each boundary, evaluated at the corresponding bin centers. Lemma~\ref{lem:sm-mpo-resummation} therefore allows us to sum all insertions on $S^c$ before applying the error operators on $S$. It then follows from above that $G_W-e^{-\beta H_{\theta,W}} =\sum_{\varnothing\ne S\subseteq\mathcal I}\mathcal R_S$, where
\begin{align}
\mathcal R_S = \sum_{\mathbf k_S\ge0}
(-1)^{|\mathbf k_S|} \int_{\Delta_{\mathbf k_S}(\beta)}
\left[\prod_{i\in S}(\mathcal Q_i^{(k_i)}-I)\right]
F_{B_S,S,\mathbf k_S}(\mathbf t_S) \,d\mathbf t_S.
\label{eq:sm-mpo-error-set}
\end{align}
We will establish $\|\mathcal R_S\|_1/Z_W\le\prod_{i\in S}e_i$ for each nonempty $S$. In contrast to a direct estimate of the original Dyson expansion, Eq.~\eqref{eq:sm-mpo-error-set} contains explicit insertions only on the boundaries carrying error operators.

\medskip
\noindent
\emph{Bounds on differentiated integrands.---}
Fix a nonempty $S$ and let $B=B_S$ and $F=F_{B,S,\mathbf k_S}$. The local interaction strength of $B$ is at most $J_0$, since $B$ is obtained by omitting interaction terms from $H_{\theta,W}$. For $O=\operatorname{ad}_B^a(V_i)$, nearest-neighbor locality implies that its support contains at most $2a+2$ sites. Only interaction terms meeting this support contribute to $[B,O]$, so
\begin{align}
\|[B,O]\|
\le
2J_0|\operatorname{supp}(O)|\|O\|
\le 4J_0(a+1)\|O\|.
\end{align}
Starting from $\|V_i\|=v_i$ and iterating gives
\begin{align}
\label{eq:sm-mpo-commutator-bound}
\|\operatorname{ad}_B^a(V_i)\|
\le v_iC_0^aa!.
\end{align}

Let $k=|\mathbf k_S|$ and let $\tau_0,\ldots,\tau_k\ge0$ be the propagation intervals of the chronological product, so that $\sum_{\ell=0}^k\tau_\ell=\beta$. Assign the Schatten exponent $p_\ell=\beta/\tau_\ell$ to the $\ell$th propagator, with $p_\ell=\infty$ if $\tau_\ell=0$. These exponents satisfy $\sum_\ell1/p_\ell=1$, and, denoting $Z_B=\tr(e^{-\beta B})$, we have
\begin{align}
\label{eq:sm-z-holder}
\|e^{-\tau_\ell B}\|_{p_\ell}
=Z_B^{\tau_\ell/\beta},
\qquad
\prod_{\ell=0}^k
\|e^{-\tau_\ell B}\|_{p_\ell}
=Z_B.
\end{align}
Thus all propagation factors together contribute exactly the partition function of the resummed background Hamiltonian.

For a mixed derivative $\partial^\alpha=\prod_{i\in S}\partial_i^{\alpha_i}$, with $|\alpha_i|\le s$ at every boundary, let $a_1,\ldots,a_k$ denote the derivative orders of the chronologically ordered insertions. Applying H\"older's inequality with the exponents above for the propagators and the operator norm for the differentiated insertions gives
\begin{align}
\|\partial^\alpha F(\mathbf t_S)\|_1
&=
\left\|e^{-\tau_k B}
\operatorname{ad}_B^{a_k}(V_{i_k})
e^{-\tau_{k-1}B}
\cdots
\operatorname{ad}_B^{a_1}(V_{i_1})
e^{-\tau_0B}
\right\|_1
\nonumber\\
&\le
\left(
\prod_{\ell=0}^k
\|e^{-\tau_\ell B}\|_{p_\ell}
\right)
\prod_{i\in S}\prod_{\nu=1}^{k_i}
\|\operatorname{ad}_B^{\alpha_{i,\nu}}(V_i)\|
&& \text{(H\"older's inequality)}
\nonumber\\
&\le
Z_B C_0^{|\alpha|}
\prod_{i\in S}v_i^{k_i}
\prod_{i\in S}\alpha_i!,
&& \text{(Eqs.~\eqref{eq:sm-z-holder}, \eqref{eq:sm-mpo-commutator-bound})}
\label{eq:sm-mpo-derivatives}
\end{align}
where $|\alpha|=\sum_{i\in S}|\alpha_i|$ and $\alpha_i!=\prod_{\nu=1}^{k_i}\alpha_{i,\nu}!$. This estimate is uniform in the insertion times, including their coincidences by the derivative matching established above.

\medskip
\noindent
\emph{Mixed Taylor remainder estimate.---}
If $k_i=0$ for any $i\in S$, then $\mathcal Q_i^{(0)}-I=0$ and the corresponding contribution in Eq.~\eqref{eq:sm-mpo-error-set} vanishes. For the remaining counts, define
$T=\{i\in S:1\le k_i\le K\}$.
At each $i\in S\setminus T$, the error operator is $-I$, since that history was discarded by the Dyson cutoff. At each $i\in T$, it is $-(I-\mathcal P_i)$, so we must control a Taylor remainder in the insertion times on that boundary.

For $i\in T$, let $\mathbf c_i$ be the vector of bin centers on the assigned cell and set $\boldsymbol\delta_i=\mathbf t_i-\mathbf c_i$. The segment $\mathbf c_i+\lambda_i\boldsymbol\delta_i$, $0\le\lambda_i\le1$, stays in the assigned bins and preserves the ordering within boundary $i$, since both $\mathbf c_i$ and $\mathbf t_i$ have nondecreasing entries. The Taylor polynomial of the function
\begin{align}
\lambda_i\mapsto
F(\mathbf c_i+\lambda_i\boldsymbol\delta_i,\mathbf t_{-i})
\end{align}
about $\lambda_i=0$, evaluated at $\lambda_i=1$, is precisely $\mathcal P_iF$. By the one-variable integral Taylor remainder formula and the multinomial expansion of the $s$th directional derivative, we obtain
\begin{align}
(I-\mathcal P_i)F(\mathbf t_S)
&=
\sum_{|\alpha_i|=s}
\frac{\boldsymbol\delta_i^{\alpha_i}}{\alpha_i!}
\int_0^1
s(1-\lambda_i)^{s-1}
\partial_i^{\alpha_i}
F(\mathbf c_i+\lambda_i\boldsymbol\delta_i,\mathbf t_{-i})
\,d\lambda_i.
\end{align}
Here and below, the matching of chronological derivatives allows the Taylor segments to pass through changes of ordering between distinct boundaries. At coincident times within a boundary, the formula follows by continuous extension from its ordered simplex.

Applying this identity successively at the boundaries in $T$ gives
\begin{align}
\left[\prod_{i\in T}(I-\mathcal P_i)\right]F(\mathbf t_S)
=
\sum_{\substack{|\alpha_i|=s\\i\in T}}
\left(
\prod_{i\in T}
\frac{\boldsymbol\delta_i^{\alpha_i}}{\alpha_i!}
\right)
\int_{[0,1]^T}
\left(
\prod_{i\in T}s(1-\lambda_i)^{s-1}
\right) 
\left(\prod_{i\in T}\partial_i^{\alpha_i}\right)
F(\mathbf t_S(\boldsymbol\lambda))
\,d\boldsymbol\lambda,
\end{align}
where $\mathbf t_S(\boldsymbol\lambda)$ is obtained by replacing $\mathbf t_i$ with $\mathbf c_i+\lambda_i\boldsymbol\delta_i$ for every $i\in T$ and holding the other times fixed. The Taylor coefficients and evaluation points at each boundary depend only on the time variables at that boundary, and the mixed derivatives required by this formula exist by the argument in Lemma~\ref{lem:sm-mpo-resummation}.

Each integration weight $s(1-\lambda_i)^{s-1}$ has total mass one. Hence, using Eq.~\eqref{eq:sm-mpo-derivatives},
\begin{align}
\left\|
\left[\prod_{i\in T}(I-\mathcal P_i)\right]
F(\mathbf t_S)
\right\|_1
&\le
\sum_{\substack{|\alpha_i|=s\\i\in T}}
\left(
\prod_{i\in T}
\frac{|\boldsymbol\delta_i^{\alpha_i}|}{\alpha_i!}
\right)
\sup_{\boldsymbol\lambda\in[0,1]^T}
\left\|
\left(\prod_{i\in T}\partial_i^{\alpha_i}\right)
F(\mathbf t_S(\boldsymbol\lambda))
\right\|_1
\nonumber\\
&\le
Z_{B_S}
\left(\prod_{i\in S}v_i^{k_i}\right)
\prod_{i\in T}
\left[
\binom{k_i+s-1}{s}
\left(\frac{C_0h}{2}\right)^s
\right].
\label{eq:sm-mpo-mixed-remainder}
\end{align}
In the last inequality, the factorial $\alpha_i!$ from the differentiated-integrand bound cancels the Taylor denominator at each boundary. Moreover, each insertion time differs from its bin center by at most $h/2$, and there are $\binom{k_i+s-1}{s}$ multiindices of total degree $s$ in $k_i$ variables. When $T$ is empty, Eq.~\eqref{eq:sm-mpo-mixed-remainder} reduces to the undifferentiated estimate $\|F(\mathbf t_S)\|_1\le Z_{B_S}\prod_{i\in S}v_i^{k_i}$.

The important feature of Eq.~\eqref{eq:sm-mpo-mixed-remainder} is that each boundary carrying a Taylor remainder contributes its own small factor, rather than merely contributing to a sum of individual remainder bounds.

\medskip
\noindent
\emph{Summation and normalization.---}
We now integrate over the insertion times and sum over the counts in Eq.~\eqref{eq:sm-mpo-error-set}. At each boundary $i\in S$, the volume of $\Delta_{k_i}(\beta)$ is $\beta^{k_i}/k_i!$, so integrating the factor $v_i^{k_i}$ gives $x_i^{k_i}/k_i!$. For discarded histories with $k_i>K$, summing these weights gives $\mathsf T_K(x_i)$. For retained histories with $1\le k_i\le K$, each weight also carries the Taylor factor in Eq.~\eqref{eq:sm-mpo-mixed-remainder}, giving
$(C_0h/2)^s\mathsf S_{s,K}(x_i)$.
Since both the integration domain and the bound factor over the boundaries, the count sums can be taken independently at each boundary. Consequently,
\begin{align}
\|\mathcal R_S\|_1
&\le
Z_{B_S}
\prod_{i\in S}
\left[
\mathsf T_K(x_i)
+\left(\frac{C_0h}{2}\right)^s
\mathsf S_{s,K}(x_i)
\right].
\end{align}

It remains to compare $Z_{B_S}$ with $Z_W$. Put $V_S=\sum_{i\in S}V_i$ and interpolate from $B_S$ to $H_{\theta,W}=B_S+V_S$. Denoting $\rho_u$ for the Gibbs state of $B_S+uV_S$, Duhamel's formula and cyclicity of the trace give
\begin{align}
\left|\frac{d}{du}\log\tr(e^{-\beta(B_S+uV_S)})\right|=\beta|\tr(\rho_u V_S)|\le\beta\|V_S\|.
\end{align}
Integrating over $u\in[0,1]$ yields
\begin{align}
\frac{Z_{B_S}}{Z_W}
\le e^{\beta\|V_S\|}
\le \prod_{i\in S}e^{x_i}.
\end{align}
In particular, this partition-function comparison incurs a factor only at the boundaries carrying error operators. Combining the last two estimates gives
\begin{align}
\frac{\|\mathcal R_S\|_1}{Z_W}
&\le
\prod_{i\in S}
e^{x_i}\left[
\mathsf T_K(x_i)
+\left(\frac{C_0h}{2}\right)^s
\mathsf S_{s,K}(x_i)
\right]
=
\prod_{i\in S}e_i.
\end{align}
Finally, summing over all nonempty error subsets,
\begin{align}
\frac{\|G_W-e^{-\beta H_{\theta,W}}\|_1}{Z_W}
\le
\sum_{\varnothing\ne S\subseteq\mathcal I}
\frac{\|\mathcal R_S\|_1}{Z_W}
\le
\sum_{\varnothing\ne S\subseteq\mathcal I}
\prod_{i\in S}e_i = \prod_{i\in\mathcal I}(1+e_i)-1.
\end{align}
\end{proof}

The essential consequence of Eq.~\eqref{eq:sm-mpo-error} is that the individual boundary errors accumulate at most linearly in the small-error regime. Indeed, denoting $E=\sum_{i\in\mathcal I}e_i$, we have
\begin{align}
\prod_{i\in\mathcal I}(1+e_i)-1
\le e^E-1
\le (e-1)E,
\qquad E\le1.
\end{align}
Thus, to achieve a prescribed relative error, it suffices to make each boundary error proportional to the target tolerance divided by the number of boundaries. As we show next, both contributions to $e_i$ decay exponentially with their respective truncation orders for a sufficiently small bin width $h$. This allows $K$ and $R$ to grow only logarithmically with the window size and the inverse error tolerance, which will be crucial for the efficient MPO representation of $G_W$.

\subsubsection{Choice of truncation parameters}
\label{sec:sm-mpo-cutoffs}

Fix $p>0$. Choose a constant $t_0>1$ depending only on $p$ and the interaction range $r$, with its value specified in the runtime analysis below. Recall that $b=\max\{1,\beta\}$, $L=\log(2/\zeta)$, and $\tau=\zeta/32$. For each window, put $Q=\log(16w/\tau)$ and choose
\begin{align}
M=\max\{1,\lceil C_0t_0\beta\rceil\},\qquad K=\left\lceil\frac{(t_0+1)J_0b+Q}{\log t_0}\right\rceil,\qquad R=\left\lceil\frac{3J_0b+Q}{\log t_0}\right\rceil.
\label{eq:sm-mpo-cutoffs}
\end{align}
The spatial blocks are chosen with $\ell=2(R+2)$ as above.

These choices give $C_0h\le t_0^{-1}$. For $s=R+1$, the estimate $\binom{k+s-1}{s}\le2^{k+s}$ implies $(C_0h/2)^s\mathsf S_{s,K}(x)\le(C_0h)^s e^{2x}$. Consequently, the errors in Lemma~\ref{lem:sm-mpo-error} satisfy
\begin{align}
e_i\le e^{x_i}\mathsf T_K(x_i)+e^{3x_i}(C_0h)^{R+1}.
\end{align}
For the Dyson tail, $t_0>1$ gives
\begin{align}
e^x\mathsf T_K(x)\le t_0^{-(K+1)}e^x\sum_{k=K+1}^{\infty}\frac{(t_0x)^k}{k!}\le e^{(t_0+1)x}t_0^{-(K+1)}.
\end{align}
Since $x_i\le J_0b$, each of the two contributions to $e_i$ is at most $e^{-Q}$. Thus $e_i\le2e^{-Q}=\tau/(8w)$. There are at most $w$ interblock boundaries, so Lemma~\ref{lem:sm-mpo-error} gives
\begin{align}
\frac{\|G_W-e^{-\beta H_{\theta,W}}\|_1}{Z_W}\le\exp\!\left(\sum_{i\in\mathcal I}e_i\right)-1\le e^{\tau/8}-1\le\frac{\tau}{4}.
\label{eq:sm-mpo-truncation-budget}
\end{align}

To summarize, for fixed $p$ and $r$, we have $M=\mathcal O(b)$ and $K,R=\mathcal O(b+\log(w/\tau))$. Importantly, the coefficient of $\log(w/\tau)$ in both $K$ and $R$ can be made arbitrarily small by increasing $t_0$, at the expense of larger constants in the terms proportional to $b$. This freedom will be essential for obtaining the desired accuracy dependence in the runtime bound.

\subsubsection{MPO representation and contractions}
\label{sec:sm-mpo-representation}

We now show that $G_W$ can be represented as a (block) matrix product operator (MPO), with each bond index encoding a finite interaction history at the corresponding boundary.

\begin{proposition}[MPO representation of $G_W$]
\label{prop:sm-mpo-representation}
The operator $G_W$ in Definition~\ref{def:sm-mpo-finite} admits a block-MPO representation
\begin{align}
G_W=\sum_{\gamma_1,\ldots,\gamma_{N_{\mathrm B}-1}}\bigotimes_{j=1}^{N_{\mathrm B}}T_j(\gamma_{j-1},\gamma_j),\qquad\gamma_0=\gamma_{N_{\mathrm B}}=\varnothing,
\label{eq:sm-mpo-tensors}
\end{align}
with maximum block Hilbert-space dimension at most $q=d^{2\ell}$ and bond dimension $D\le\exp(\mathcal O(M+K+R))$. With the truncation parameters chosen in Eq.~\eqref{eq:sm-mpo-cutoffs}, both dimensions satisfy
\begin{align}
D,q\le e^{\mathcal O(b)}\left(\frac{w}{\tau}\right)^{\mathcal O(1)}.
\label{eq:sm-mpo-bond}
\end{align}
\end{proposition}

\begin{proof}
Each interaction across a cut acts on two neighboring grouped sites. Expanding it in matrix units gives $V_i=\sum_{\mu=1}^{q_0}A_{i,\mu}\otimes B_{i,\mu}$ with $q_0\le d^4$. Commuting this $V_i$ with $H_i$ acts only on the left tensor factor, while commuting it with $H_{i+1}$ acts only on the right, so these operations can be applied in either order. Therefore,
\begin{align}
\frac{\operatorname{ad}_{H_0}^{a}(V_i)}{a!}
&=\frac{1}{a!}\sum_{\mu=1}^{q_0}\sum_{u+v=a}
\binom{a}{u}
\operatorname{ad}_{H_i}^{u}(A_{i,\mu})
\otimes \operatorname{ad}_{H_{i+1}}^{v}(B_{i,\mu})
\nonumber \\
&=\sum_{\mu=1}^{q_0}\sum_{u+v=a}
\frac{\operatorname{ad}_{H_i}^{u}(A_{i,\mu})}{u!}
\otimes \frac{\operatorname{ad}_{H_{i+1}}^{v}(B_{i,\mu})}{v!}.
\label{eq:sm-mpo-divided}
\end{align}

%For each boundary $i$, let us define a history $\gamma_i$ that records the insertion count $k_i\le K$ and, for each insertion $\nu=1,\ldots,k_i$, its bin $m_{i,\nu}$, product label $\mu_{i,\nu}$, and left and right derivative orders $u_{i,\nu},v_{i,\nu}$. For fixed $k_i\ge1$, the nondecreasing bin labels have $\binom{M+k_i-1}{k_i}$ possible assignments, while the product labels have $q_0^{k_i}$ choices. The derivative orders are nonnegative and satisfy $\sum_{\nu=1}^{k_i}(u_{i,\nu}+v_{i,\nu})\le R$, giving $\binom{R+2k_i}{2k_i}$ allocations. Multiplying these counts, summing over $k_i=1,\ldots,K$, and including the empty history $k_i=0$ gives the bound on $D$ in Eq.~\eqref{eq:sm-mpo-bond}, with the exponential estimate following from $\binom{n}{j}\le2^n$.

We first count the boundary histories, which will serve as the bond indices in the MPO construction below. For each boundary $i$, a history $\gamma_i$ records the insertion count $k_i\le K$ and, for each insertion $\nu=1,\ldots,k_i$, its bin $m_{i,\nu}$, product label $\mu_{i,\nu}$, and left and right derivative orders $u_{i,\nu},v_{i,\nu}$. For fixed $k_i\ge1$, the nondecreasing bin labels have $\binom{M+k_i-1}{k_i}$ possible assignments, while the product labels have $q_0^{k_i}$ choices. The nonnegative derivative orders satisfy $\sum_{\nu=1}^{k_i}(u_{i,\nu}+v_{i,\nu})\le R$, giving $\binom{R+2k_i}{2k_i}$ allocations. Thus, the number $N_i$ of possible histories at boundary $i$ satisfies
\begin{align}
N_i
&\le 1+\sum_{k_i=1}^{K}
q_0^{k_i}
\binom{M+k_i-1}{k_i}
\binom{R+2k_i}{2k_i} \nonumber\\
&\le 2^{M+R}\sum_{k_i=0}^{K}(8q_0)^{k_i}
&& \text{($\binom{n}{j}\le2^n$)} \nonumber\\
&\le \frac{2^{M+R}(8q_0)^{K+1}}{8q_0-1} \nonumber\\
&\le \exp\bigl(\mathcal O(M+K+R)\bigr)
&& \text{($q_0=\mathcal O(1)$)} \nonumber\\
&\le e^{\mathcal O(b)}\left(\frac{w}{\tau}\right)^{\mathcal O(1)}.
&& \text{(Eq.~\eqref{eq:sm-mpo-cutoffs})}
\end{align}
%Here, $p$ and $r$ are fixed.

%where the initial $1$ accounts for the empty history, and we used $\binom{n}{j}\le2^n$ and $q_0=\mathcal O(1)$.

We next construct the MPO tensors from these histories. After the Taylor expansion, all operator coefficients are evaluated at bin centers, and the remaining time dependence consists only of scalar monomials. For each history $\gamma_i$, set $a_{i,\nu}=u_{i,\nu}+v_{i,\nu}$ and define its weight by
\begin{align}
\omega(\gamma_i) = (-1)^{k_i} \int_{\mathrm{cell}(\gamma_i)}
\prod_{\nu=1}^{k_i} (t_{i,\nu}-c_{m_{i,\nu}})^{a_{i,\nu}} d\mathbf t_i,
\end{align}
where $\mathrm{cell}(\gamma_i)$ consists of ordered times
$0\le t_{i,1}\le\cdots\le t_{i,k_i}\le\beta$ with each $t_{i,\nu}$ lying in bin $m_{i,\nu}$. We set $\omega(\varnothing)=1$. The factorials in the Taylor coefficients are already included in the divided commutators in Eq.~\eqref{eq:sm-mpo-divided}. Each weight is an ordered integral of a polynomial and can be evaluated by repeated polynomial integration.

Within each bin, successive polynomial integrations have degree at most $k_i+\sum_{\nu}a_{i,\nu}\le K+R$, so the weights can be evaluated using polynomially many arithmetic operations in $M+K+R$.

We now assemble the local operator factors. Order all insertions by their bin centers, fixing a common ordering for coincident centers that preserves the insertion order within each boundary. The commutation identities established in Lemma~\ref{lem:sm-mpo-error} ensure that the result is independent of the ordering chosen between distinct boundaries at coincident centers.

Expand each differentiated boundary interaction using Eq.~\eqref{eq:sm-mpo-divided}. Since propagation under $H_0=\sum_jH_j$ factorizes across blocks, each resulting operator product is a tensor product of block operators. The operator on block $j$ depends only on the adjacent histories $\gamma_{j-1}$ and $\gamma_j$: the former supplies the right factors of the left boundary interaction, and the latter supplies the left factors of the right boundary interaction.

More explicitly, let $O_{j,1},\ldots,O_{j,n_j}$ be these local factors, including the divided-commutator factorials, at ordered centers $\sigma_1\le\cdots\le\sigma_{n_j}$. Define the block word
\begin{align}
\mathcal W_j(\gamma_{j-1},\gamma_j)
&= e^{-(\beta-\sigma_{n_j})H_j} O_{j,n_j} e^{-(\sigma_{n_j}-\sigma_{n_j-1})H_j} \cdots O_{j,1}e^{-\sigma_1H_j},
\end{align}
with $\mathcal W_j=e^{-\beta H_j}$ when $n_j=0$.
Assigning each boundary weight to the block on its left, define
\begin{align}
T_j(\gamma_{j-1},\gamma_j) = \omega(\gamma_j) \mathcal W_j(\gamma_{j-1},\gamma_j),
\end{align}
where $\gamma_0=\gamma_{N_{\mathrm B}}=\varnothing$ and
$\omega(\varnothing)=1$. Summing over all boundary histories then gives
\begin{align}
G_W &= \sum_{\gamma_1,\ldots,\gamma_{N_{\mathrm B}-1}} \left(\prod_{i=1}^{N_{\mathrm B}-1}\omega(\gamma_i)\right) \bigotimes_{j=1}^{N_{\mathrm B}} \mathcal W_j(\gamma_{j-1},\gamma_j) \nonumber\\
&= \sum_{\gamma_1,\ldots,\gamma_{N_{\mathrm B}-1}} \bigotimes_{j=1}^{N_{\mathrm B}} T_j(\gamma_{j-1},\gamma_j),
\end{align}
which establishes Eq.~\eqref{eq:sm-mpo-tensors}.

Each block contains at most $2\ell$ grouped sites, so its physical dimension is at most $q=d^{2\ell}$. At boundary $i$, the bond index $\gamma_i$ takes at most $N_i$ values. Hence the history count above yields
\begin{align}
D \le \max_{i\in\mathcal I}N_i
\le \exp \bigl(\mathcal O(M+K+R)\bigr) \le e^{\mathcal O(b)} \left(\frac{w}{\tau}\right)^{\mathcal O(1)},
\end{align}
with $p$ and $r$ fixed. This proves the claimed bond-dimension bound and completes the construction.
\end{proof}

Taking the trace of each tensor gives a transfer matrix $E_j(\gamma_{j-1},\gamma_j)=\tr T_j(\gamma_{j-1},\gamma_j)$. For an operator $A$ on block $j$, define the modified transfer matrix $E_j^A(\gamma_{j-1},\gamma_j)=\tr[A\,T_j(\gamma_{j-1},\gamma_j)]$. Compute the shared left and right environments $\mathsf L_{j-1}=E_1\cdots E_{j-1}$ and $\mathsf R_{j+1}=E_{j+1}\cdots E_{N_{\mathrm B}}$, with scalar boundary environments. The denominator is $\tr G_W=E_1\cdots E_{N_{\mathrm B}}$.

For an observable supported within block $j$, its numerator is $\tr(P_aG_W)=\mathsf L_{j-1}E_j^{P_a}\mathsf R_{j+1}$. If $P_a$ meets blocks $j,j+1$, let $P_a=\sum_\lambda c_\lambda A_\lambda\otimes B_\lambda$. Its numerator is $\tr(P_aG_W)=\sum_\lambda c_\lambda\mathsf L_{j-1}E_j^{A_\lambda}E_{j+1}^{B_\lambda}\mathsf R_{j+2}$. The product decomposition has constant size because $P_a$ has bounded support. These expressions are evaluated by matrix-vector contractions, without forming products of dense transfer matrices. Thus all $\mathcal O(w)$ local numerators share the same environments. 

Algorithm~\ref{alg:local-expectations} summarizes the classical procedure for computing all local Gibbs expectations using the MPO construction developed above.

\begin{algorithm}[H]
\caption{Classical computation of local Gibbs expectations (Theorem~\ref{thm:local-expectations})}
\label{alg:local-expectations}
\begin{algorithmic}[1]
\Require Hamiltonian $H_\theta=\sum_{a=1}^{m}\theta_aP_a$, inverse temperature $\beta>0$, target accuracy $\zeta\in(0,1/2)$, and fixed exponent $p>0$.
\Ensure Estimates $\widetilde\mu(\theta)$ satisfying $\|\widetilde\mu(\theta)-\mu(\theta)\|_{\ell_\infty}\le\zeta$.

\State Set $\tau\gets\zeta/32$, $b\gets\max\{1,\beta\}$, and $L\gets\log(2/\zeta)$.
\State Choose $t_0$ according to Sec.~\ref{sec:sm-mpo-cost}.
\State Construct local windows and assign observables according to Lemma~\ref{lem:sm-mpo-windows}.

\For{each window $W$}
    \State Group sites to obtain a nearest-neighbor Hamiltonian $H_{\theta,W}$.
    \State Choose the truncation parameters $M,K,R$ from Eq.~\eqref{eq:sm-mpo-cutoffs} and the working precision $P_{\rm num}$ from Eq.~\eqref{eq:sm-mpo-working-precision}.
    \State Partition $W$ into spatial blocks and decompose $H_{\theta,W}=H_0+\sum_{i\in\mathcal I}V_i$ as in Eq.~\eqref{eq:sm-H0-Vi}.
    \State Precompute the required block propagators.

    \For{each boundary $i\in\mathcal I$}
        \State Decompose $V_i=\sum_\mu A_{i,\mu}\otimes B_{i,\mu}$.
        \State Precompute the divided commutators in Eq.~\eqref{eq:sm-mpo-divided}.
        \State Enumerate all admissible boundary histories $\gamma_i$.
        \State Compute the scalar weights $\omega(\gamma_i)$ by repeated polynomial integration.
    \EndFor

    \State Set $\gamma_0=\gamma_{N_{\mathrm B}}=\varnothing$ and $\omega(\varnothing)=1$.

    \For{each block $j=1,\ldots,N_{\mathrm B}$}
        \For{each neighboring history pair $(\gamma_{j-1},\gamma_j)$}
            \State Construct the block word $\mathcal W_j(\gamma_{j-1},\gamma_j)$ by ordering the local operator factors according to their bin centers.
            \State Set $T_j(\gamma_{j-1},\gamma_j)\gets\omega(\gamma_j)\mathcal W_j(\gamma_{j-1},\gamma_j)$.
        \EndFor
    \EndFor

    \State Hermitize the resulting MPO to obtain $\widetilde G_W$.
    \State Compute $\hat Z_W=\tr(\widetilde G_W)$ and the shared left and right contraction environments.

    \For{each observable $P_a$ assigned to $W$}
        \State Compute $\hat N_a=\tr(P_a\widetilde G_W)$ using the shared environments.
        \State Set $\widetilde\mu_a(\theta)\gets\hat N_a/\hat Z_W$, rounded to accuracy $\tau$.
    \EndFor
\EndFor
\State \Return $\widetilde\mu(\theta)$.
\end{algorithmic}
\end{algorithm}

\subsubsection{Proof of Theorem~\ref{thm:local-expectations}}
\label{sec:sm-mpo-cost}

We now establish the accuracy and runtime guarantees of Algorithm~\ref{alg:local-expectations}, thereby proving Theorem~\ref{thm:local-expectations}.

\begin{proof}[Proof of Theorem~\ref{thm:local-expectations}]
Fix $p>0$. We first control the numerical errors in constructing the MPO on a single window $W$, and then bound the total cost of computing all local expectation values.

Put $\mathcal B=1+b+Q$. By Eq.~\eqref{eq:sm-mpo-cutoffs}, we have $M,K,R,\ell=\mathcal O_{t_0}(\mathcal B)$ and $\log D+\log q=\mathcal O_{t_0}(\mathcal B)$. Each block Hamiltonian satisfies $\|H_j\|\le J_0|B_j|=\mathcal O(\ell)$, so the norms of the matrix exponentials, divided commutators, and scalar weights appearing in the MPO construction are bounded by $\exp(C_{t_0}\mathcal B^2)$. Since each block word contains $\mathcal O(K+1)$ operator factors, its norm is bounded by $\exp(C_{t_0}\mathcal B^3)$.

We approximate the constituent matrices and scalar weights to absolute precision $2^{-P_{\rm num}}$ and construct the block tensors using dyadic arithmetic. By telescoping the products within each block word and expanding the MPO over its boundary histories, the resulting trace-norm error is bounded by $2^{-P_{\rm num}}\exp(C_{t_0}w\mathcal B^3)$. Here the factors arising from the number of boundary histories and the physical dimension of the window are absorbed into the exponential bound. Since $Z_W\ge e^{-J_0\beta w}$, choosing working precision
\begin{align}
P_{\rm num}=\left\lceil C'_{t_0}w\mathcal B^4\right\rceil
\label{eq:sm-mpo-working-precision}
\end{align}
with a sufficiently large constant ensures that the numerically constructed MPO $G_W^{\rm num}$ satisfies $\|G_W^{\rm num}-G_W\|_1\le\tau Z_W/4$. The required matrix exponentials can be computed to this precision using matrix Taylor polynomials of degree $\mathcal O_{t_0}(\mathcal B^2+P_{\rm num})$.

Define the Hermitian part $\widetilde G_W=(G_W^{\rm num}+(G_W^{\rm num})^\dagger)/2$. Hermitization at most doubles the bond dimension and does not increase the trace-norm error relative to the Hermitian Gibbs operator. Combining the numerical error with the truncation error, we obtain
\begin{align}
\|\widetilde G_W-e^{-\beta H_{\theta,W}}\|_1
&\le \|G_W^{\rm num}-G_W\|_1+\|G_W-e^{-\beta H_{\theta,W}}\|_1 \nonumber\\
&\le \frac{\tau}{2}Z_W.
&& \text{(Eq.~\eqref{eq:sm-mpo-truncation-budget})}
\label{eq:sm-mpo-operator-budget}
\end{align}

Let $\hat Z_W=\tr(\widetilde G_W)$ and $\hat N_a=\tr(P_a\widetilde G_W)$, which can be evaluated by the contractions described above. Since the tensors have dyadic entries and $P_a$ is a Pauli string, these contractions can be performed exactly with polynomial bit complexity. Denoting $N_a=\tr(P_ae^{-\beta H_{\theta,W}})$, Eq.~\eqref{eq:sm-mpo-operator-budget} gives $|\hat Z_W-Z_W|\le\tau Z_W/2$ and $|\hat N_a-N_a|\le\tau Z_W/2$. In particular, $\hat Z_W>0$. Using $|N_a|\le Z_W$, we obtain
\begin{align}
\left|\frac{\hat N_a}{\hat Z_W}-\mu_a^W(\theta)\right|
&\le \frac{|\hat N_a-N_a|}{\hat Z_W}
+\frac{|N_a||Z_W-\hat Z_W|}{Z_W\hat Z_W} \nonumber\\
&\le \frac{\tau}{1-\tau/2}
\le 2\tau.
\label{eq:sm-mpo-normalization}
\end{align}
No positivity assumption on $\widetilde G_W$ is required. Rounding the resulting ratio to accuracy $\tau$, if necessary, gives an estimate of $\mu_a^W(\theta)$ with error at most $3\tau$.

We next bound the runtime. Each block has at most $D^2$ neighboring-history pairs, and constructing the corresponding tensor entry requires evaluating a scalar polynomial moment, computing divided commutators and matrix exponentials, and multiplying $\mathcal O(K+1)$ matrices of dimension at most $q$. These operations can be performed in time polynomial in $\mathcal B$, $q$, and $P_{\rm num}$. The boundary histories can also be enumerated in time polynomial in $D$ and $\mathcal B$. Once the tensors are constructed, each entry of a transfer matrix is obtained by taking the trace of a product of two matrices of dimension at most $q$. Computing the shared contraction environments and all $\mathcal O(w)$ local numerators then requires $\mathcal O(wD^2)$ matrix-vector arithmetic operations. The bit lengths of the intermediate quantities in the exact contractions grow at most polynomially in $w$, $\mathcal B$, and $P_{\rm num}$.

Consequently, including the tensor construction, numerical precision, and contractions, the total runtime on a window of length $w$ satisfies
\begin{align}
T_W\le C_{t_0}w^c\mathcal B^c(Dq)^c,
\end{align}
for some fixed constant $c\ge1$ independent of $t_0$ and $p$. Importantly, the polynomial degree does not depend on the choice of truncation parameters.

By the history count in Proposition~\ref{prop:sm-mpo-representation} and the physical block dimension $q=d^{2\ell}$, we have
\begin{align}
\log(Dq)
&\le (M+R)\log 2+(K+1)\log(8q_0)+2\ell\log d \nonumber\\
&\le C_{t_0}b+\frac{A_0}{\log t_0}Q,
&& \text{(Eq.~\eqref{eq:sm-mpo-cutoffs})}
\end{align}
where $A_0>0$ depends only on the local dimension $d$. It follows that
\begin{align}
T_W\le C_{t_0}w^c\mathcal B^c
\exp\left(C_{t_0}b+\vartheta Q\right),
\label{eq:sm-mpo-window-cost}
\end{align}
where $\vartheta=cA_0/\log t_0$. Choosing $t_0>1$ sufficiently large that $\log t_0\ge 2cA_0/p$ ensures $\vartheta\le p/2$. This choice depends only on $p$ and the interaction range.

Recall that $Q=\log(16w/\tau)$, $\tau=\zeta/32$, and $L=\log(2/\zeta)$. By Lemma~\ref{lem:sm-mpo-windows}, each window satisfies $\mathcal B\le C(b+L)$, while the total length of the windows is $\mathcal O(n)$. Therefore,
\begin{align}
\sum_W T_W
&\le C_p e^{C_pb}\zeta^{-\vartheta}(b+L)^c
\sum_W|W|^{c+\vartheta} \nonumber\\
&\le C_p e^{C_pb}\zeta^{-\vartheta}(b+L)^c
\left(\max_W|W|\right)^{c+\vartheta-1}\sum_W|W| \nonumber\\
&\le C_p n e^{C_p\beta}\zeta^{-\vartheta}
(b+L)^{3c+2\vartheta-2}
&& \text{(Lemma~\ref{lem:sm-mpo-windows})} \nonumber\\
&\le C_p n e^{C_p\beta}\zeta^{-p}.
\label{eq:sm-mpo-total-cost}
\end{align}
The last inequality follows by absorbing the fixed polynomial dependence on $b$ into $e^{C_p\beta}$ and that on $L=\log(2/\zeta)$ into $\zeta^{-(p-\vartheta)}$, using $p-\vartheta\ge p/2$.

Finally, the window-boundary error is at most $\zeta/2$ by Lemma~\ref{lem:sm-mpo-windows}, and the error in evaluating each window expectation is at most $3\tau<\zeta/2$. Thus all local expectation values are estimated to accuracy $\zeta$ in total time $\mathcal O(ne^{\mathcal O(\beta)}\zeta^{-p})$, as claimed.
\end{proof}

\section{Proof of Theorem~\ref{thm:full-gibbs}}
\label{sec:sm-full-gibbs-proof}

Here we prove Theorem~\ref{thm:full-gibbs}. To construct a positive and normalized approximation to the Gibbs state, we apply our MPO construction to $e^{-\beta H/2}$ rather than $e^{-\beta H}$. For this purpose, we first extend the truncation error bound in Lemma~\ref{lem:sm-mpo-error} to the Hilbert--Schmidt norm $\|A\|_2=(\tr A^\dagger A)^{1/2}$. For an imaginary-time parameter $t>0$, let $G_W(t)$ denote the construction in Definition~\ref{def:sm-mpo-finite} with $\beta$ replaced by $t$, and denote $Z_B(u)=\tr(e^{-uB})$.

\begin{lemma}[Relative Schatten-2 truncation error]
\label{lem:sm-mpo-error-hs}
Under the assumptions of Lemma~\ref{lem:sm-mpo-error}, with $\beta$ replaced by $t$, the operator $G_W(t)$ satisfies
\begin{align}
\frac{\|G_W(t)-e^{-tH}\|_2}{Z_H(2t)^{1/2}}
\le \prod_{i\in\mathcal I}(1+e_i)-1,
\label{eq:sm-mpo-error-hs}
\end{align}
where $H$ is the Hamiltonian restricted to $W$, and the boundary errors $e_i$ are those in Lemma~\ref{lem:sm-mpo-error} with $\beta$ replaced by $t$.
\end{lemma}

\begin{proof}
The decomposition into boundary errors, Dyson resummation over complementary boundaries, and mixed Taylor remainder formulas in the proof of Lemma~\ref{lem:sm-mpo-error} are independent of the choice of Schatten norm. The only modifications concern the norm bound on the differentiated integrands and the partition-function comparison.

For an error subset $S$, consider the resummed background Hamiltonian $B_S$ defined in Eq.~\eqref{eq:bs-def-sm}. Let $\tau_0,\ldots,\tau_k\ge0$ be the propagation intervals of a chronological product, with $\sum_{\ell=0}^k\tau_\ell=t$. Applying H\"older's inequality with exponents $p_\ell=2t/\tau_\ell$ for the propagators (with $p_\ell=\infty$ when $\tau_\ell=0$) and the operator norm for the differentiated insertions, we obtain
\begin{align}
\|\partial^\alpha F_{B_S,S,\mathbf k}(\mathbf t)\|_2
&\le
\left(\prod_{\ell=0}^k\|e^{-\tau_\ell B_S}\|_{p_\ell}\right)
\prod_{i\in S}\prod_{\nu=1}^{k_i}
\|\operatorname{ad}_{B_S}^{\alpha_{i,\nu}}(V_i)\|
\nonumber\\
&\le
Z_{B_S}(2t)^{1/2}C_0^{|\alpha|}
\prod_{i\in S}v_i^{k_i}\alpha_i!.
&& \text{(Eq.~\eqref{eq:sm-mpo-commutator-bound})}
\label{eq:sm-mpo-derivatives-hs}
\end{align}
Here we used $\sum_\ell1/p_\ell=1/2$ and $\|e^{-\tau_\ell B_S}\|_{p_\ell}=Z_{B_S}(2t)^{\tau_\ell/(2t)}$.

Applying the mixed Taylor remainder estimate and summing over the insertion counts as in the proof of Lemma~\ref{lem:sm-mpo-error}, we obtain
\begin{align}
\|\mathcal R_S\|_2
\le Z_{B_S}(2t)^{1/2}
\prod_{i\in S}\left[
\mathsf T_K(x_i)
+\left(\frac{C_0h}{2}\right)^s
\mathsf S_{s,K}(x_i)
\right],
\end{align}
where $x_i=tv_i$ and $h=t/M$. The same partition-function comparison used in Lemma~\ref{lem:sm-mpo-error}, now at inverse temperature $2t$, gives
\begin{align}
\left[\frac{Z_{B_S}(2t)}{Z_H(2t)}\right]^{1/2}
\le e^{t\|H-B_S\|}
\le \prod_{i\in S}e^{x_i}.
\end{align}
Consequently, $\|\mathcal R_S\|_2/Z_H(2t)^{1/2}\le\prod_{i\in S}e_i$. Summing over all nonempty error subsets yields
\begin{align}
\frac{\|G_W(t)-e^{-tH}\|_2}{Z_H(2t)^{1/2}}
&\le \sum_{\varnothing\ne S\subseteq\mathcal I}
\frac{\|\mathcal R_S\|_2}{Z_H(2t)^{1/2}} \nonumber\\
&\le \sum_{\varnothing\ne S\subseteq\mathcal I}
\prod_{i\in S}e_i \nonumber\\
&=\prod_{i\in\mathcal I}(1+e_i)-1.
\end{align}
This proves Eq.~\eqref{eq:sm-mpo-error-hs}.
\end{proof}

We now use Lemma~\ref{lem:sm-mpo-error-hs} to construct an MPO approximation to the Gibbs state on the full chain.

\begin{proof}[Proof of Theorem~\ref{thm:full-gibbs}]
Use the full chain as a single window, whose length after grouping is $w=\mathcal O(n)$. Set
\begin{align}
t=\frac{\beta}{2},
\qquad
Q=\log\frac{128w}{\varepsilon},
\label{eq:sm-full-gibbs-cutoffs}
\end{align}
and choose the truncation parameters according to Eq.~\eqref{eq:sm-mpo-cutoffs} with $t_0=2$ and inverse temperature $t$ in place of $\beta$. The cutoff analysis in Sec.~\ref{sec:sm-mpo-cutoffs} gives $e_i\le2e^{-Q}$ for every boundary. Since there are at most $w$ boundaries,
\begin{align}
\prod_{i\in\mathcal I}(1+e_i)-1
\le\exp\left(\sum_{i\in\mathcal I}e_i\right)-1 \le e^{\varepsilon/64}-1
\le\frac{\varepsilon}{32}.
\end{align}
Denoting $B=e^{-\beta H/2}$ and $Z=\tr(e^{-\beta H})$, Lemma~\ref{lem:sm-mpo-error-hs} therefore gives
\begin{align}
\|G_W(t)-B\|_2\le\frac{\varepsilon}{32}\sqrt Z.
\label{eq:sm-full-gibbs-truncation}
\end{align}

To account for numerical errors, we use the same finite-precision construction as in Sec.~\ref{sec:sm-mpo-cost}. Since $\|B\|_2=\sqrt Z\ge e^{-J_0tw}$ and $\|\cdot\|_2\le\|\cdot\|_1$, the working precision in Eq.~\eqref{eq:sm-mpo-working-precision}, with a sufficiently large constant, suffices to construct an MPO $A$ with dyadic entries satisfying $\|A-G_W(t)\|_2\le\varepsilon\sqrt Z/32$. Combining this with Eq.~\eqref{eq:sm-full-gibbs-truncation}, we obtain
\begin{align}
\eta:=\frac{\|A-B\|_2}{\|B\|_2}
\le\frac{\varepsilon}{16}.
\label{eq:sm-full-gibbs-relative-hs}
\end{align}

We construct a positive and normalized approximation to the Gibbs state by setting
\begin{align}
\hat\rho_\beta=\frac{AA^\dagger}{\tr(AA^\dagger)}.
\end{align}
To bound its trace-norm error, consider the normalized vectorizations
\begin{align}
|\psi_A\rangle=\frac{\operatorname{vec}A}{\|A\|_2},
\qquad
|\psi_B\rangle=\frac{\operatorname{vec}B}{\|B\|_2}.
\end{align}
Since vectorization preserves the Hilbert--Schmidt norm, we have
\begin{align}
\bigl\||\psi_A\rangle-|\psi_B\rangle\bigr\|_{\ell_2}
&\le
\frac{|\|A\|_2-\|B\|_2|}{\|B\|_2}
+\frac{\|A-B\|_2}{\|B\|_2} \le 2\eta.
\end{align}
The reduced states of $|\psi_A\rangle$ and $|\psi_B\rangle$ on the original system are $\hat\rho_\beta$ and $\rho_\beta$, respectively. Thus,
\begin{align}
\|\hat\rho_\beta-\rho_\beta\|_1
&\le \bigl\||\psi_A\rangle\langle\psi_A|
-|\psi_B\rangle\langle\psi_B|\bigr\|_1 \nonumber\\
&\le 2\bigl\||\psi_A\rangle-|\psi_B\rangle\bigr\|_{\ell_2}
\nonumber\\
&\le 4\eta
\le\varepsilon.
\label{eq:sm-full-gibbs-trace-error}
\end{align}

It remains to bound the runtime. The chosen truncation parameters satisfy $M,K,R,\ell=\mathcal O(\beta+\log(n/\varepsilon))$. Hence, by Proposition~\ref{prop:sm-mpo-representation}, both the bond dimension $D$ and the maximum block physical dimension $q$ satisfy
\begin{align}
D,q\le e^{\mathcal O(\beta)}(n/\varepsilon)^{\mathcal O(1)}.
\end{align}
As established in Sec.~\ref{sec:sm-mpo-cost}, the finite-precision construction of the MPO requires time polynomial in $w$, $1+\max\{1,t\}+Q$, $D$, and $q$. Substituting the above bounds gives a construction time of $e^{\mathcal O(\beta)}\operatorname{poly}(n,1/\varepsilon)$.

Forming $AA^\dagger$ increases the bond dimension to at most $D^2$, and its trace can be evaluated exactly by contracting the dyadic tensors. Absorbing the reciprocal of this trace into one tensor gives an exactly normalized MPO for $\hat\rho_\beta$. Both operations require only polynomial overhead in the tensor dimensions and their bit lengths. If a sitewise MPO is desired, the block tensors can be split into site tensors with polynomial overhead in $D$ and $q$.

Finally, vectorizing the block tensors of $A$ gives an MPS with bond dimension $D$ and block physical dimension at most $q^2$. Its normalized vector $|\psi_A\rangle$ provides an efficiently constructible purification of $\hat\rho_\beta$.

\end{proof}

Algorithm~\ref{alg:full-gibbs} summarizes the classical procedure for constructing a global Gibbs-state MPO. Unlike Algorithm~\ref{alg:local-expectations}, which computes local Gibbs expectations on overlapping windows, Algorithm~\ref{alg:full-gibbs} applies the MPO construction to the full chain at imaginary-time parameter $\beta/2$ to approximate the full Gibbs state.

\begin{algorithm}[H]
\caption{Classical algorithm for 1D Gibbs states preparation (Theorem~\ref{thm:full-gibbs})}
\label{alg:full-gibbs}
\begin{algorithmic}[1]
\Require A finite-range 1D Hamiltonian $H$ with bounded local interaction strength, inverse temperature $\beta>0$, and target accuracy $\varepsilon\in(0,1)$.
\Ensure An MPO representation of $\hat\rho_\beta$ satisfying $\|\hat\rho_\beta-\rho_\beta\|_1\le\varepsilon$.

\State Group sites so that $H$ is nearest-neighbor, and let $w$ denote the number of grouped sites.
\State Set $t\gets\beta/2$, $b\gets\max\{1,t\}$, $t_0\gets2$, and $Q\gets\log(128w/\varepsilon)$.
\State Choose the truncation parameters $M,K,R$ from Eq.~\eqref{eq:sm-mpo-cutoffs}, with $\beta$ replaced by $t$.
\State Choose the working precision $P_{\rm num}$ according to Eq.~\eqref{eq:sm-mpo-working-precision}.
\State Partition the full chain into spatial blocks and decompose $H=H_0+\sum_{i\in\mathcal I}V_i$.
\State Precompute the required block propagators at imaginary-time parameter $t$.

\For{each boundary $i\in\mathcal I$}
    \State Decompose $V_i=\sum_\mu A_{i,\mu}\otimes B_{i,\mu}$.
    \State Precompute the divided commutators in Eq.~\eqref{eq:sm-mpo-divided}.
    \State Enumerate all admissible boundary histories $\gamma_i$.
    \State Compute the scalar weights $\omega(\gamma_i)$ by repeated polynomial integration.
\EndFor

\State Set $\gamma_0=\gamma_{N_{\mathrm B}}=\varnothing$ and $\omega(\varnothing)=1$.

\For{each block $j=1,\ldots,N_{\mathrm B}$}
    \For{each neighboring history pair $(\gamma_{j-1},\gamma_j)$}
        \State Construct the block word $\mathcal W_j(\gamma_{j-1},\gamma_j)$.
        \State Set $T_j(\gamma_{j-1},\gamma_j)\gets\omega(\gamma_j)\mathcal W_j(\gamma_{j-1},\gamma_j)$.
    \EndFor
\EndFor

\State Let $A$ be the MPO represented by the numerically constructed tensors.
\State Construct the MPO $AA^\dagger$ by local tensor multiplication.
\State Compute $Z_A\gets\tr(AA^\dagger)$ by exact MPO contraction.
\State Normalize the MPO by absorbing $Z_A^{-1}$ into one block tensor.
\State \Return $\hat\rho_\beta=AA^\dagger/Z_A$.
\end{algorithmic}
\end{algorithm}

\section{Optimal learning in the $\ell_2$ norm}
\label{sec:sm-l2-learning}
Using the results established above, we also obtain optimal sample and time complexities for learning in the $\ell_2$ norm.

\begin{corollary}
\label{cor:sm-l2-learning}
Under the assumptions of Theorem~\ref{thm:main}, for any $\beta>0$ and $\varepsilon\in(0,1)$, our learning algorithm achieves $\Pr[\|\hat\theta-\theta^\star\|_{\ell_2}\le\varepsilon]\ge 2/3$ with sample and time complexities
\begin{align}
N=\mathcal O\left(\frac{ne^{\mathcal O(\beta)}}{\beta^2\varepsilon^2}\right), \qquad
T=\mathcal O\left(\frac{n^2e^{\mathcal O(\beta)}}{\beta^2\varepsilon^2}\right).
\end{align}
These complexities match the corresponding lower bounds~\cite[Theorem~5.5]{haah2024learning} up to the constant multiplying $\beta$ in the exponent.
\end{corollary}

\begin{proof}
Let $\theta^{\rm opt}$ minimize Eq.~\eqref{eq:loss} over $\Theta$. By the spectral lower bound in Eq.~\eqref{eq:hessian-lb} and the first-order optimality condition for $\theta^{\rm opt}$, we obtain
\begin{align}
\|\theta^{\rm opt}-\theta^\star\|_{\ell_2}
\le\frac{1}{\beta\gamma_\beta}
\|\hat\mu-\mu(\theta^\star)\|_{\ell_2}.
\end{align}
Indeed, writing $\Delta=\theta^{\rm opt}-\theta^\star$, we have
\begin{align}
\beta^2\gamma_\beta\|\Delta\|_{\ell_2}^2
&\le\Delta^\top\left(\nabla\mathcal L(\theta^{\rm opt})
-\nabla\mathcal L(\theta^\star)\right)\nonumber\\
&\le-\beta\Delta^\top(\hat\mu-\mu(\theta^\star))\nonumber\\
&\le\beta\|\Delta\|_{\ell_2}
\|\hat\mu-\mu(\theta^\star)\|_{\ell_2}.
\end{align}

Using the same measurement scheme as above with $N_0$ copies per measurement setting, each empirical expectation satisfies $\mathbb E[|\hat\mu_a-\mu_a(\theta^\star)|^2]\le 1/N_0$. Thus,
\begin{align}
\mathbb E\|\hat\mu-\mu(\theta^\star)\|_{\ell_2}^2
\le\frac{m}{N_0}.
\end{align}
By Markov's inequality,
\begin{align}
\Pr\left[\|\theta^{\rm opt}-\theta^\star\|_{\ell_2}>
\frac{\varepsilon}{2}\right]
\le\frac{4m}{N_0\beta^2\gamma_\beta^2\varepsilon^2}.
\end{align}
Choosing $N_0=\lceil12m/(\beta^2\gamma_\beta^2\varepsilon^2)\rceil$ makes this probability at most $1/3$. Since $m=\mathcal O(n)$ and $\gamma_\beta^{-1}\le e^{\mathcal O(\beta)}$, this yields the desired sample complexity.

For the optimization error, it suffices to ensure $\|\hat\theta-\theta^{\rm opt}\|_{\ell_\infty}\le\varepsilon/(2\sqrt m)$, which implies $\|\hat\theta-\theta^{\rm opt}\|_{\ell_2}\le\varepsilon/2$. Applying the stability guarantee of approximate projected gradient descent (Lemma~\ref{lem:sm-inexact-gd}) with target accuracy $\varepsilon/\sqrt m$, it suffices to compute the local expectations to accuracy $\zeta=c\beta\varepsilon e^{-C\beta}/\sqrt m$ for suitable constants $c,C>0$. Taking $p=1$ in Theorem~\ref{thm:local-expectations}, the total optimization time is
\begin{align}
N_{\rm GD}T_{\rm exp}
&=\mathcal O\left(
\frac{n^{3/2}e^{\mathcal O(\beta)}}{\beta\varepsilon}
\log\frac{2n}{\varepsilon}\right)\nonumber\\
&=\mathcal O\left(\frac{n^2e^{\mathcal O(\beta)}}{\beta^2\varepsilon^2}\right).
\end{align}
Including the $\mathcal O(nN)$ cost of measurements and data processing yields the stated runtime.

These complexities match the $\ell_2$ sample-complexity lower bound of Ref.~\cite[Theorem~5.5]{haah2024learning} and the corresponding runtime lower bound under the same input-size convention as in the main text, up to the constant multiplying $\beta$ in the exponent.
\end{proof}

\end{document}